\documentclass[trackchanges,twocolumn]{aastex701}

\usepackage{graphicx}
\usepackage{xspace}
\usepackage{subcaption}

\newcommand{\change}[1]{{#1}} % highlight the changes in bold

\begin{document}

\title{Long-term Soft X-ray Timing Analysis of Bright Sources in the Large Magellanic Cloud}

%% the bottom left of the first page like the output from \email. 

\correspondingauthor{Haonan Yang}

\author[orcid=0000-0002-7680-2056,sname=Yang]{Haonan Yang}
% \altaffiliation{TBD}
\affiliation{National Astronomical Observatories, Chinese Academy of Sciences, 20A Datun Road, Beijing 100101, China}
\email[show]{hnyang@nao.cas.cn} 

\author[orcid=0000-0003-1702-4917]{Wenda Zhang}
\affiliation{National Astronomical Observatories, Chinese Academy of Sciences, 20A Datun Road, Beijing 100101, China}
\affiliation{School of Astronomy and Space Science, University of Chinese Academy of Sciences, Beijing 100049, China}
\email{wdzhang@nao.cas.cn} 

\author[orcid=0000-0002-2006-1615]{Chichuan Jin}
\affiliation{National Astronomical Observatories, Chinese Academy of Sciences, 20A Datun Road, Beijing 100101, China}
\affiliation{School of Astronomy and Space Science, University of Chinese Academy of Sciences, Beijing 100049, China}
\email{ccjin@bao.ac.cn}

\author[orcid=0000-0002-0766-7313]{Chandreyee Maitra}
\affiliation{Inter-University Centre for Astronomy and Astrophysics (IUCAA), Ganeshkhind, Pune 411007, India}
\affiliation{Max-Planck-Institut f\"{u}r extraterrestrische Physik, Gie\ss{}enbachstra\ss{}e 1, D-85748 Garching bei M\"{u}nchen, Germany}
\email{chandreyee.maitra@iucaa.in} 

\author[orcid=0000-0002-0107-5237]{Frank Haberl}
\affiliation{Max-Planck-Institut f\"{u}r extraterrestrische Physik, Gie\ss{}enbachstra\ss{}e 1, D-85748 Garching bei M\"{u}nchen, Germany}
\email{fwh@mpe.mpg.de} 

\author[orcid=0000-0001-5207-5619]{Andrzej Udalski}
\affiliation{Astronomical Observatory, University of Warsaw, Al. Ujazdowskie 4, 00-478 Warszawa, Poland}
\email{udalski@astrouw.edu.pl} 

\author[]{Chen Zhang}
\affiliation{National Astronomical Observatories, Chinese Academy of Sciences, 20A Datun Road, Beijing 100101, China}
\affiliation{School of Astronomy and Space Science, University of Chinese Academy of Sciences, Beijing 100049, China}
\email{chzhang@bao.ac.cn} 

\author[]{Zhixing Ling}
\affiliation{National Astronomical Observatories, Chinese Academy of Sciences, 20A Datun Road, Beijing 100101, China}
\affiliation{School of Astronomy and Space Science, University of Chinese Academy of Sciences, Beijing 100049, China}
\email{lingzhixing@nao.cas.cn} 

\author[]{Yuan Liu}
\affiliation{National Astronomical Observatories, Chinese Academy of Sciences, 20A Datun Road, Beijing 100101, China}
\affiliation{School of Astronomy and Space Science, University of Chinese Academy of Sciences, Beijing 100049, China}
\email{liuyuan@bao.ac.cn} 

\author[]{Haiwu Pan}
\affiliation{National Astronomical Observatories, Chinese Academy of Sciences, 20A Datun Road, Beijing 100101, China}
\affiliation{School of Astronomy and Space Science, University of Chinese Academy of Sciences, Beijing 100049, China}
\email{panhaiwu@bao.ac.cn} 

\author[orcid=0000-0002-2412-5751]{He-Yang Liu}
\affiliation{National Astronomical Observatories, Chinese Academy of Sciences, 20A Datun Road, Beijing 100101, China}
\email{liuheyang@nao.cas.cn}

\author[0000-0003-4200-9954]{Huaqing Cheng}
\affiliation{National Astronomical Observatories, Chinese Academy of Sciences, 20A Datun Road, Beijing 100101, China}
\email{hqcheng@nao.cas.cn}

\author[]{Weimin Yuan}
\affiliation{National Astronomical Observatories, Chinese Academy of Sciences, 20A Datun Road, Beijing 100101, China}
\affiliation{School of Astronomy and Space Science, University of Chinese Academy of Sciences, Beijing 100049, China}
\email{wmy@nao.cas.cn} 

\begin{abstract}
We present long-term soft X-ray monitoring of LMC X-1, LMC X-2, LMC X-3, and LMC X-4 using 0.5--4.0\,keV observations from the Lobster Eye Imager for Astronomy (LEIA) and the Einstein Probe Wide-field X-ray Telescope (EP/WXT) through 2025 December 31. We combine these data with \textit{MAXI}, \textit{Swift}/BAT, archival \textit{RXTE}/ASM, and optical monitoring. LMC X-1 is dominated by the accretion disk while its soft X-ray flux varies with only a weak temperature--flux correlation. \change{Its timing behaviour evolves from a transient broad candidate modulation spanning approximately 72--120\,d with its strongest power at $\sim$89\,d to a detectable 3.91-day orbital modulation.} LMC X-3 shows correlated accretion disk temperature and flux, broad power structures near 35 and 100--110 days, and intervals of optical--X-ray decoupling. After MJD 60500, the optical variations lead the X-rays by \change{$12.96^{+1.90}_{-1.31}$} days. LMC X-4 displays its 30-day superorbital modulation, with the LEIA+WXT peak occurring $0.81^{+0.23}_{-0.29}$ days after the \textit{MAXI} and $0.78^{+0.28}_{-0.24}$ days after the \textit{Swift}/BAT peak. LMC X-2 varies rapidly on timescales of days to weeks without dynamic features which are globally significant. Wide-field soft X-ray monitoring reveals evolving energy-dependent variability. Continued monitoring is needed to determine the nature of the variability and the details of its origin.

\end{abstract}

\keywords{\uat{Large Magellanic Cloud}{903} --- \uat{X-ray binary stars}{1811} --- \uat{X-ray astronomy}{1810} --- \uat{Time domain astronomy}{2109}}


\section{Introduction} \label{sec:intro}

The Magellanic Clouds were among the first external galaxies in which discrete X-ray sources were identified, and the early \textit{Uhuru} observations already showed that a small number of luminous systems dominate the X-ray output of the Large Magellanic Cloud (LMC) \citep{1971ApJ...170L..67L, 1972ApJ...178..281G}. The accurately determined LMC distance of $49.59\pm0.09\,(\mathrm{stat})\pm0.54\,(\mathrm{syst})$ kpc \citep{2019Natur.567..200P} places its binaries on a common luminosity scale and makes the galaxy an ideal laboratory for studying accretion flows. The LMC hosts a rich population of classical bright X-ray binary (XRB) systems, including black-hole and neutron-star accretors \change{in systems with different donor types and mass-transfer modes \citep{2016MNRAS.459..528A, 2026A&A...707A.225K}}.

LMC X-1 is a wind-fed black hole X-ray binary (BHXRB) with an O-star donor and a precisely measured 3.90917-day orbit \citep{2009ApJ...697..573O}.  It is persistently dominated by a thermal accretion disk spectrum, while its orbital modulation and short-term variability are affected by the structured stellar wind \citep{2001MNRAS.320..316N, 2010A&A...509L...8H}.  LMC X-3 is also a BHXRB, but with a B-type donor in a 1.7-day orbit \citep{1983ApJ...272..118C}. In contrast to LMC X-1, it undergoes large-amplitude changes between disk-dominated and harder states and shows evolving long-term variability rather than a stable superorbital modulation \citep{1991ApJ...381..526C, 2000ApJ...528..410P, 2012ApJ...756..146S}. Optical variability can precede the X-ray response by days to weeks, providing a direct probe of the propagation of accretion rate fluctuations through the disk \citep{2001MNRAS.328..139B, 2014ApJ...783..101S}.

LMC X-4 is an eclipsing X-ray pulsar with a spin period of 13.5 s and orbital period of 1.4 d \citep{1978Natur.271...38W, 1983ApJ...264..568K}. Its $\simeq30.5$-day superorbital modulation was also discovered afterwards \citep{1981ApJ...246L..21L} and is interpreted as changing obscuration by a warped precessing accretion disk \citep{2010ApJ...720.1202H, 2022MNRAS.512.3422A}. In contrast, LMC X-2 is a luminous low-mass X-ray binary and the first extragalactic Z source to be discovered \citep{2000ApJ...528..702S}. 

Together, the four sources provide a comparative sample in which intrinsic accretion changes, orbital effects, and superorbital geometry can be separated. Long and well-sampled baselines are important for that separation. 
However, the available monitoring has been strongly energy dependent. The \textit{RXTE}/All-Sky Monitor (ASM; 1.5--12\,keV), \textit{MAXI}/Gas Slit Camera (GSC; starting near 2\,keV), and \textit{Swift}/Burst Alert Telescope (BAT; 15--50\,keV for the transient-monitor products) provided valuable multi-year records \citep{1996ApJ...469L..33L, 2006ApJS..163..372W, 2009PASJ...61..999M, 2011PASJ...63S.623M, 2013ApJS..209...14K}. These records are less sensitive to the soft thermal and absorption-dependent variability that dominates many black hole soft states, and can also reveal the accretion disk reprocessing in neutron star systems. \textit{ROSAT} and eROSITA provide sensitive soft X-ray imaging surveys \citep{1999A&A...349..389V, 2021A&A...647A...1P}. Owing to the proximity of the LMC to the South Ecliptic Pole, eROSITA revisited the field approximately every four hours for several weeks \citep{2024A&A...683A..21M}. However, these observations were concentrated in discrete survey epochs separated by about six months. Pointed soft X-ray observations can provide spectral detail. The observational gap was the lack of sustained high-cadence soft X-ray coverage over a long baseline to follow both day-scale and superorbital evolution.

The \textit{Einstein Probe} \citep[EP;][]{2022hxga.book...86Y, 2025SCPMA..6839501Y}, with its lobster-eye Wide-field X-ray Telescope \citep[WXT,][]{2025ChengWXTgroundcalib, 2026ChengWXTinorbitcalib} combining the 0.5--4\,keV soft band coverage with a large field of view of approximately 3600 deg$^2$, provides a survey cadence that was not available to previous focusing soft X-ray missions. The Lobster Eye Imager for Astronomy (LEIA) pathfinder used the same optical technology in orbit before the EP launch \citep{LingLEIA,2022ApJ...941L...2Z, 2024ChengLEIAgroundcalib, 2026ChengLEIAinorbitcalib}. Both instruments can fully cover the entire LMC in a single pointing, allowing a high-cadence, long-term monitoring of the region. This capability turns the LMC into a natural test field for sustained soft X-ray population studies.

In this paper, we use LEIA and EP/WXT observations through 2025 December 31 to study the long-term variability of LMC X-1, LMC X-2, LMC X-3, and LMC X-4. 
\change{We selected these systems because each provides a long and well-sampled series of detections from both LEIA and EP/WXT, allowing us to apply long-term timing and spectral analyses. Other transient XRBs such as 1A~0538-66 \citep[e.g.][]{2022A&A...661A..22D} and RX~J0520.5-6932 \citep[e.g.][]{2025MNRAS.536.1357Y} were detected only sparsely or in short intervals in LEIA and WXT data.}
We combine the 0.5--4\,keV measurements with \textit{MAXI}, \textit{Swift}/BAT, and archival \textit{RXTE}/ASM monitoring, and with ATLAS, ASAS-SN, and OGLE optical data. Our goals are to characterize the soft X-ray variability of each system.  Section~\ref{sec:data} describes the observations and reduction. In Section~\ref{sec:results}, we present the timing and spectral results. Then in Section~\ref{sec:discussion}, we discuss their physical implications. Section~\ref{sec:conclusion} summarizes the conclusions of this work.

\section{Observations and data reduction} \label{sec:data}

\begin{figure*}[t!]

\centering
\begin{subfigure}[t]{0.485\textwidth}
    \centering
    \includegraphics[width=\linewidth]
    {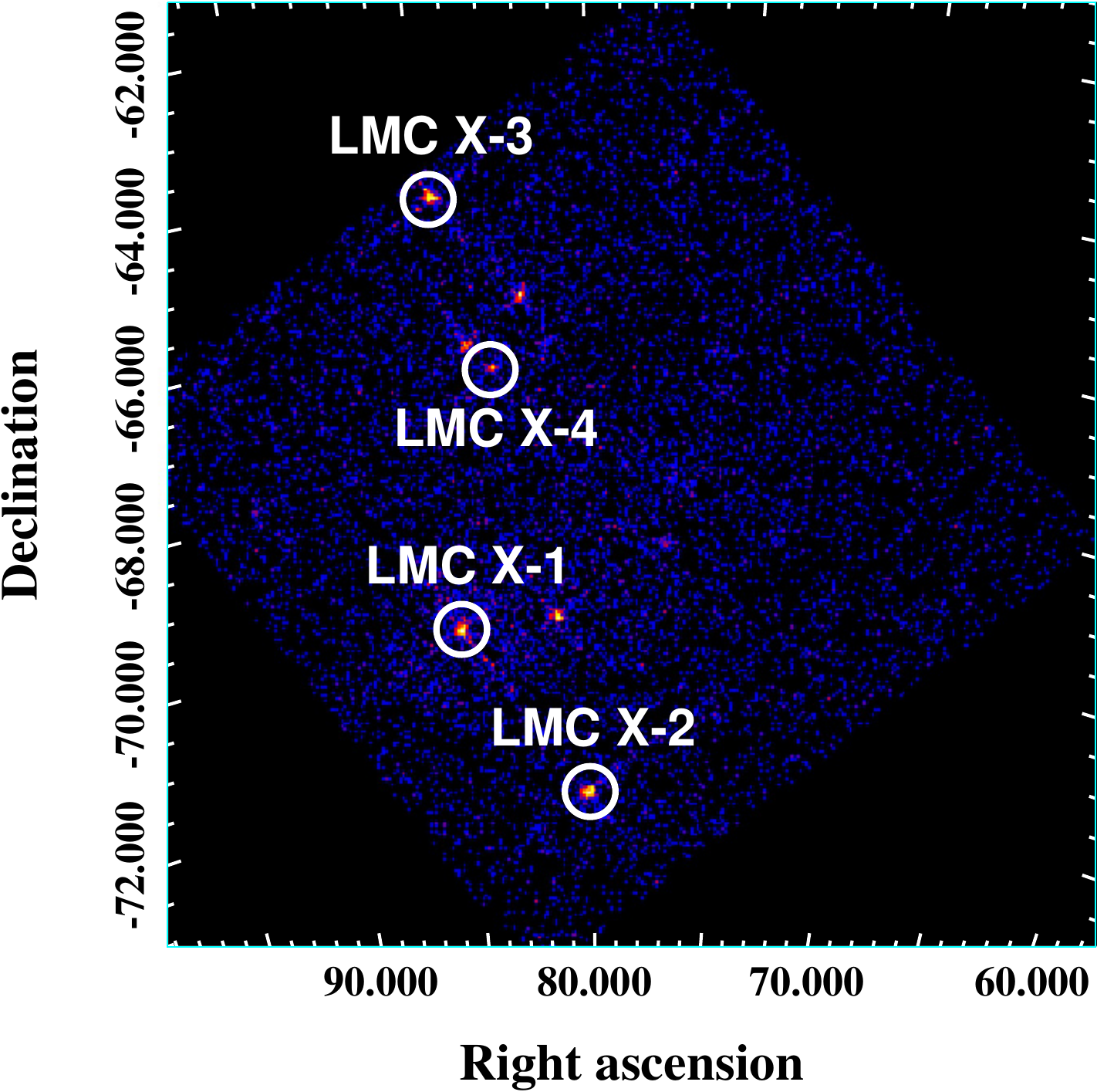}
\end{subfigure}
\hfill
\begin{subfigure}[t]{0.485\textwidth}
    \centering
    \includegraphics[width=\linewidth]
    {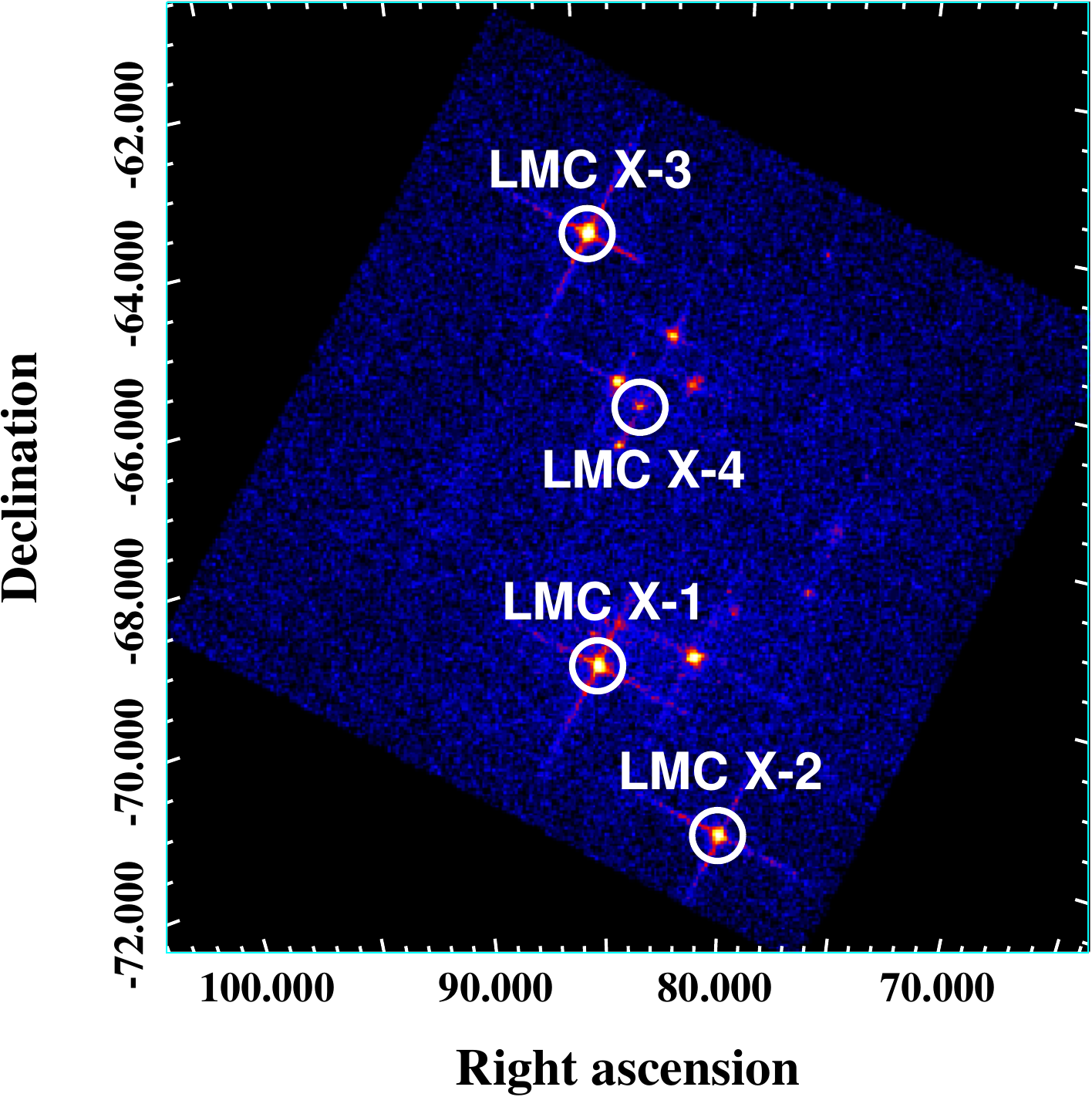}
\end{subfigure}

\caption{The left and right panels show a LEIA and WXT image of the LMC, respectively. The exposure time is 636~s for the LEIA observation and 5144~s for the WXT observation. The X-ray binaries analyzed in this work are marked by white open circles with solid outlines. 
% The field also contains SNRs, foreground stars, and transient XRBs outside the scope of this work, which are marked by yellow open circles with dashed outlines, green open squares with solid outlines, and cyan open squares with dashed outlines, respectively. 
\label{fig:img_leia_wxt}}
\end{figure*}

\subsection{LEIA and EP/WXT}

As the pathfinder of EP/WXT, LEIA comprises a single lobster-eye telescope module with four CMOS detectors, providing a combined field of view (FoV) of $18.6^{\circ}\times18.6^{\circ}$. EP/WXT consists of 12 similar modules, including a total of 48 detectors covering an FoV of $\gtrsim3600$\,deg$^2$ \citep{2022hxga.book...86Y,2022ApJ...941L...2Z}. The FoV of a single CMOS detector is sufficient to cover the entire LMC region within a single exposure, which makes them well suited for the efficient, high-cadence monitoring of the bright X-ray sources in this region. The left and right panels of Figure~\ref{fig:img_leia_wxt} show images of the LMC obtained by LEIA and EP/WXT with one pointing, respectively.

% Although the images contain several bright objects, this work focuses on LMC X-1, LMC X-2, LMC X-3, and LMC X-4, because these XRBs are repeatedly detected over the LEIA and WXT monitoring baseline and provide sufficient coverage and photon statistics for the long-term variability analyses. The labeled supernova remnants (SNRs) and foreground stars belong to different source classes, whereas the transient XRBs are detected in too few epochs to support a comparable analysis.
\change{To quantify the source selection, we counted the independent observations in which each source was detected and examined how the detections were distributed over the monitoring interval. The numbers of detections with LEIA and EP/WXT are 989+405, 985+362, 403+250, and 179+125 for LMC X-1 to X-4, respectively. We required detections from each of LEIA and EP/WXT to span more than 600~d and occupy at least 15 distinct 30-d intervals. All four selected sources satisfy these requirements. In comparison, the well known LMC XRB 1A~0538-66 with high variability was detected in only 10 and 47 observations within 6 and 8 30-d intervals, while the transient system RX~J0520.5-6932 was detected in 37 and 3 observations within 2 and 1 30-d intervals, respectively. So this work focuses on LMC X-1, LMC X-2, LMC X-3, and LMC X-4, for which both instruments provide repeated detections over most of the monitoring baseline.}

We performed the data reduction using the standard EP/WXT data processing pipeline and CALDB \citep{2026ChengCALDB}. Source positions were taken from the source detection results of each observation. For every source, we defined a circular source region of radius 69\,pixels which corresponds to $\approx 9.14'$, and an annular background region with inner and outer radii of 134 and 268\,pixels ($\approx 18.29'$ and $\approx 36.57'$), respectively. For LMC X-4, the regions from neighboring detections in the background annulus were excluded to avoid contamination from the nearby bright sources. Source products were extracted with \texttt{wxtproducts} version 0.1.0. For each source, we excluded the observations in which the source was located at a position within $\lesssim 200$\,pixels from the CMOS edge, as the source and background region definition could be affected. We also excluded the observations with an effective exposure time shorter than 200\,s to make sure enough photons for data analysis were available. 
% The initial data set comprised 1198 LEIA and 581 EP/WXT observations.
After applying the screening criteria, 1084 LEIA and 513 EP/WXT observations contributed at least one spectrum for one or more of the four targets. The retained LEIA observations span from 2022 September 23 to 2024 October 9 (MJD 59845--60592), whereas the WXT observations span from 2024 March 22 to 2025 December 29 (MJD 60391--61038). The median interval between independent observations ranges from 0.32 to 0.98\,d for LEIA and from 0.60 to 1.00\,d for WXT. The median effective exposure is 0.60\,ks for LEIA and 1.25\,ks for WXT. The total effective exposures are 767.8 and 1662.6\,ks for LEIA and WXT, respectively.

\begin{figure*}[t!]
\includegraphics[width=1.0\linewidth]{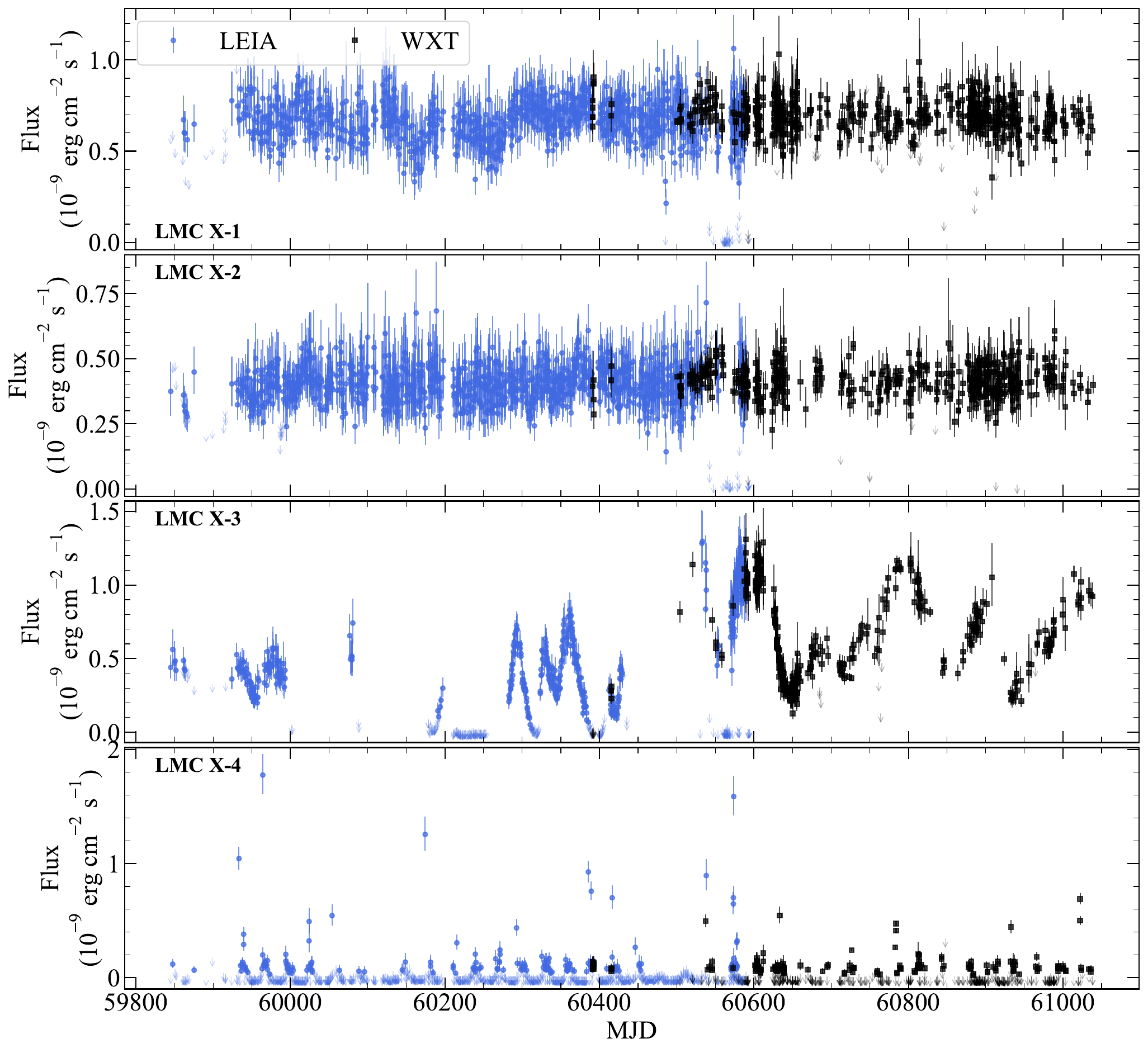}
\caption{\change{Long-term absorption-corrected 0.5--4.0 keV flux light curves of the four bright XRBs in LMC, measured with LEIA (blue circles) and EP/WXT (black squares).} 
\label{fig:lc_lmc}}
\end{figure*}

The extracted spectra were analyzed with \texttt{XSPEC} (version 12.10.1; \citealt{1996ASPC..101...17A}). \change{We rebinned the spectra using \texttt{ftgrouppha} with at least one background count in each grouped background bin. This avoids empty grouped background bins in the fits \citep{2023hxga.book..150B, 2023hxga.book..148D}}. C-statistic was used to evaluate the fit. Abundances from \citet{2000ApJ...542..914W} and cross-sections from \citet{1996ApJ...465..487V} were adopted. For each source we adopted the model and parameters based on previous studies and our new data. 
Figure~\ref{fig:lc_lmc} presents the long-term light curves of the four well-known bright LMC X-ray binaries, including LMC~X-1, LMC~X-2, LMC~X-3, and LMC~X-4. \change{Count rate upper limits were converted to approximate flux limits using median conversion factors measured from detections of the same source.}

\subsection{MAXI/GSC and Swift/BAT monitoring}

We used public one-day light curves from the GSC aboard the \textit{MAXI} (\citealt{2009PASJ...61..999M, 2011PASJ...63S.623M}) and from the \textit{Swift}/BAT hard-X-ray transient monitor \citep{2013ApJS..209...14K} \change{for LMC~X-1, LMC~X-3 and LMC~X-4}. \change{The standard \textit{MAXI}/GSC light curve products provide photon fluxes and their uncertainties in the 2--20, 2--4, 4--10, and 10--20\,keV bands, which are derived from the measured count rates assuming a Crab-like spectrum \citep{2011PASJ...63S.635S}.} Our analysis used the 2--20\,keV photon flux and uncertainty supplied in the downloaded files. \change{The \textit{Swift}/BAT products provide the weighted mean 15--50\,keV count rate. We used the total uncertainty including the statistical and systematic errors \citep{2013ApJS..209...14K}.} For analyses contemporaneous with the LEIA and EP/WXT monitoring, both the \textit{MAXI}/GSC and \textit{Swift}/BAT light curves were restricted to MJD~59861--61039. Longer archival baselines were used only for analyses in which they are stated. We retained only finite measurements with positive uncertainties and required \texttt{DATA\_FLAG}=0 for BAT. \change{Because both products are based on background-subtracted measurements, the values of photon flux or count rate can be negative within their uncertainties.} Measurements from the different instruments were not converted into a common flux scale. Each band was normalized or modelled separately in the timing analysis.

\subsection{Archival RXTE/ASM monitoring}

We used the archival \textit{RXTE}/ASM summed-band light curve \citep{1996ApJ...469L..33L, 2006ApJS..163..372W} \change{of LMC X-1} to check long-term variability before the LEIA and EP epoch. The ASM summed band covers 1.5--12\,keV. Times were reconstructed from the FITS reference epoch and time column. We selected records labeled \texttt{SUM}, required finite rates and positive rate errors, and retained measurements with $0<\mathtt{RDCHI\_SQ}<10$. The accepted measurements were combined into one-day bins. To avoid underestimating the error when measurements within a day were more dispersed than expected, the uncertainty of each bin was taken as the larger of the formal weighted-mean error and the weighted scatter on the mean. The resulting light curve spans MJD 50087--55917.

\subsection{Optical monitoring}

\change{We used the available ATLAS light curves for LMC~X-1 and LMC~X-3.} ATLAS is a high-cadence optical survey using broad cyan ($c$) and orange ($o$) filters \citep{2018PASP..130f4505T, 2020PASP..132h5002S}. We obtained forced photometry at the source coordinates from the ATLAS service. We required finite fluxes and uncertainties, positive flux and uncertainty, \texttt{quality}=0, and a magnitude error $0<\mathtt{dm}<0.2$ mag. For the dynamic-period and lag calculations, isolated outliers beyond six median absolute deviations from the local robust center were excluded.

We also supplemented ATLAS with public All-Sky Automated Survey for Supernovae (ASAS-SN; \citealt{2017PASP..129j4502K}) $g$-band photometry and Optical Gravitational Lensing Experiment (OGLE; \citealt{2015AcA....65....1U}) $I$-band photometry \change{for LMC X-1}. For ASAS-SN we selected entries with \texttt{Quality=G} and retained finite positive flux uncertainties. As for OGLE data, we required finite magnitudes and positive magnitude errors.

\section{Analysis and Results} \label{sec:results}

\subsection{LMC X-1} \label{sec:lmc_x1_results}

LMC X-1 is historically characterized as a persistently bright, soft-state source \citep[e.g.,][]{2001MNRAS.320..316N}. In our monitoring, the 0.5--4.0\,keV spectra are well described by an absorbed multi-temperature blackbody model, \texttt{tbabs*cflux*diskbb}. To better constrain the parameters, we fixed the hydrogen column density at $N_{\rm H}=0.5\times10^{22}\,\mathrm{cm^{-2}}$. This value was adopted as an effective column density for the solar abundance pattern assumed by \texttt{tbabs}. Given the sub-solar metallicity of the LMC ($Z\simeq 0.5\,Z_\odot$), it corresponds to an intrinsic column density of $\sim 1.0\times10^{22}\,\mathrm{cm^{-2}}$, consistent with previous studies \citep{2010A&A...509L...8H}. We included the \texttt{cflux} component to measure the absorption-corrected flux in the 0.5--4.0\,keV band. The flux value and the \texttt{diskbb} temperature were allowed to vary independently between observations. As a result, the 0.5--4.0\,keV flux varies in the range of $2.1\times10^{-10}$ to $1.1\times10^{-9}\,\mathrm{erg\,s^{-1}\,cm^{-2}}$. The fitted \texttt{diskbb} temperature shows a weak positive correlation with flux, with a Spearman correlation $\rho=0.34$. However, the relation has substantial scatter, as shown in Figure~\ref{fig:lmc_x1_flux_tin}. 

However, the timing analysis of LMC X-1 shows more complex and interesting behavior. We calculated the Lomb-Scargle (LS) periodogram \citep{1976Ap&SS..39..447L, 1982ApJ...263..835S} using the fitted flux values and their uncertainties\footnote{In the LEIA and EP/WXT observations the source detection may fall at different positions on different CMOS. Choosing flux instead of count rate can minimize the small systematic errors introduced by tiny differences in calibration or PSF.}.
The LS periodogram contains significant peaks near 89\,d, which was never reported previously. In addition, a peak at $\sim 3.91$\,days is also detected, corresponding to the known orbital period of the binary system, while detecting the orbital modulation in X-ray was expected to require stacking much longer data sets \citep[e.g.,][]{2001MNRAS.320..316N}.

\begin{figure}[t!]
\includegraphics[width=1.0\columnwidth]{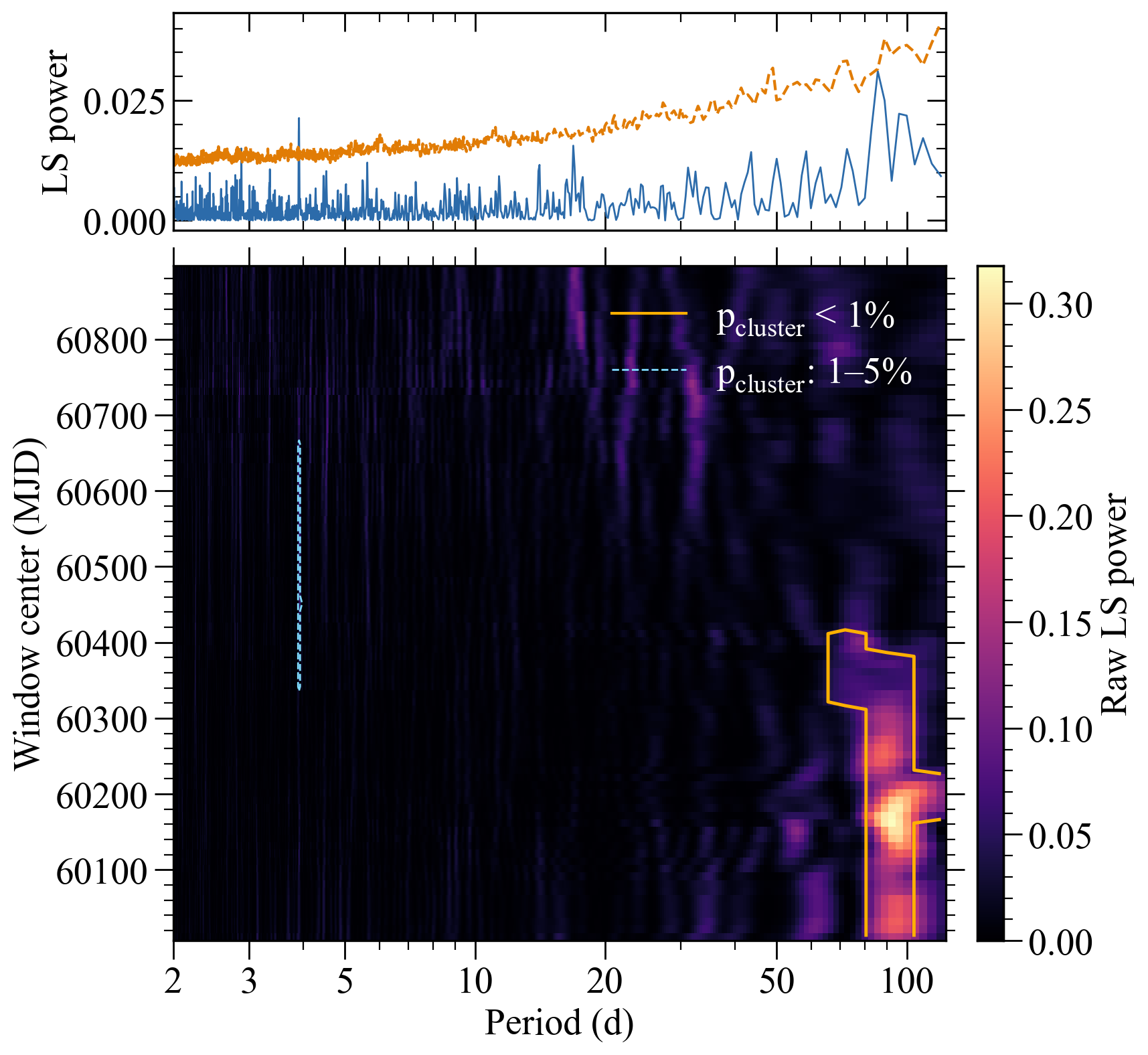}
\caption{LS analysis of LEIA and WXT data of LMC X-1. The upper panel shows the full-span LS periodogram. The dashed curve marks the 99.73\% reference at each period obtained from the 5000 simulations. The lower panel shows the dynamic LS PSD in 300-d windows stepped by 10\,d. Solid and dashed contours mark time-period clusters with $p_{\rm cluster}<0.01$ and $0.01\leq p_{\rm cluster}<0.05$, respectively. The probability was calculated from the maximum cluster mass in independent 5000 simulations under the null model. 
\label{fig:psd_lmc_x1}}
\end{figure}

\change{
Dynamic LS spectra have previously been used to examine the long-term evolution of periodic and quasi-periodic variability in XRBs \citep{2012MNRAS.420.1575K}. As shown in Figure~\ref{fig:psd_lmc_x1}, the dynamic LS power spectrum reveals an evolution of the periodic signals. A broad long-period structure is present over window centers MJD\,60012--60412 and extends from approximately 72\,d to the upper boundary of the searched range at 120\,d, with its strongest power concentrated near 89\,d. Within this interval, the temperature shows a more moderate positive relation with flux with a Spearman $\rho=0.45$, compared with $\rho=0.26$ outside the interval and $\rho=0.34$ for the full dataset. A second structure is located at the known 3.91-d orbital period over window centers MJD 60342--60662.
}

BHXRBs usually show broad-band aperiodic variability whose power spectra are not flat and may contain a power-law continuum with one or more breaks, or several broad Lorentzian components, depending on source state and frequency range \citep{1999ApJ...514..939W, 2002ApJ...572..392B, 2014SSRv..183...43B}.
The continuum of the LMC X-1 periodogram also rises towards low frequencies as expected from above. Therefore, we did not calculate the confidence levels from a white-noise model. Instead, we constructed a model without periodic component (hereafter the null model), which consisted of a power-law red noise and a measurement component. Then we generated simulated light curves using the null model, sampled them at actual observation times, and analyzed them with exactly the same method as the observed light curve \citep{1995A&A...300..707T, 2002MNRAS.332..231U}. The construction of this null model is described in Appendix~\ref{app:lmc_x1_mc_method}.

For the full-span periodogram, the period-dependent 99.73\% reference curve was obtained from 5000 simulated light curves by calculating the 99.73\% percentile of the simulated LS powers separately at each period. We also calculated the dynamic LS power spectrum density (PSD) using a sliding window of 300\,days with a step of 10\,days. 
The light curves simulated from the null model were analyzed using the same sliding windows. Candidate time-period clusters were first identified whose observed powers exceeded the corresponding 99\% thresholds from the simulations. 
Then their probabilities were evaluated using the largest cluster obtained from each of an independent set of 5000 simulated dynamic PSDs, thereby accounting for the search over the complete time-period range.
Further details of the thresholds and cluster calculation are given in Appendix~\ref{app:lmc_x1_mc_method}.

\change{Under the adopted null model, the broad long-period cluster has $p_{\rm cluster}=1/(5000+1)=0.00020$, while the cluster corresponding to the orbital period has $p_{\rm cluster}=0.0492$. These probabilities indicate that both structures are unlikely to arise under the adopted null model, although the orbital-period structure is marginal at the 5\% global level. The full-span periodogram can also contain isolated peaks such as the peak at about 2.88 d that slightly exceeds the reference curve. However, simulations show that peaks of comparable strength occur in 29.8\% of them when searching periods between 2 and 3 d. The feature does not form a significant or persistent structure in the dynamic periodogram, and the sampling window shows no enhanced response at this period, suggesting that it is consistent with a chance fluctuation.}

According to these results, we divided the light curve into three evolving stages approximately bounded by MJD\,60400 and MJD\,60700. In the first stage, the broad $\sim 89$-day period is highly significant, although it overlaps the onset of the orbital period. In the second stage, the $\sim 89$-day structure disappears while the 3.91-day orbital period becomes significant. Then in the third stage after MJD\,60700, neither period forms a globally significant cluster. 

\begin{figure}[t!]
\includegraphics[width=1.0\linewidth]{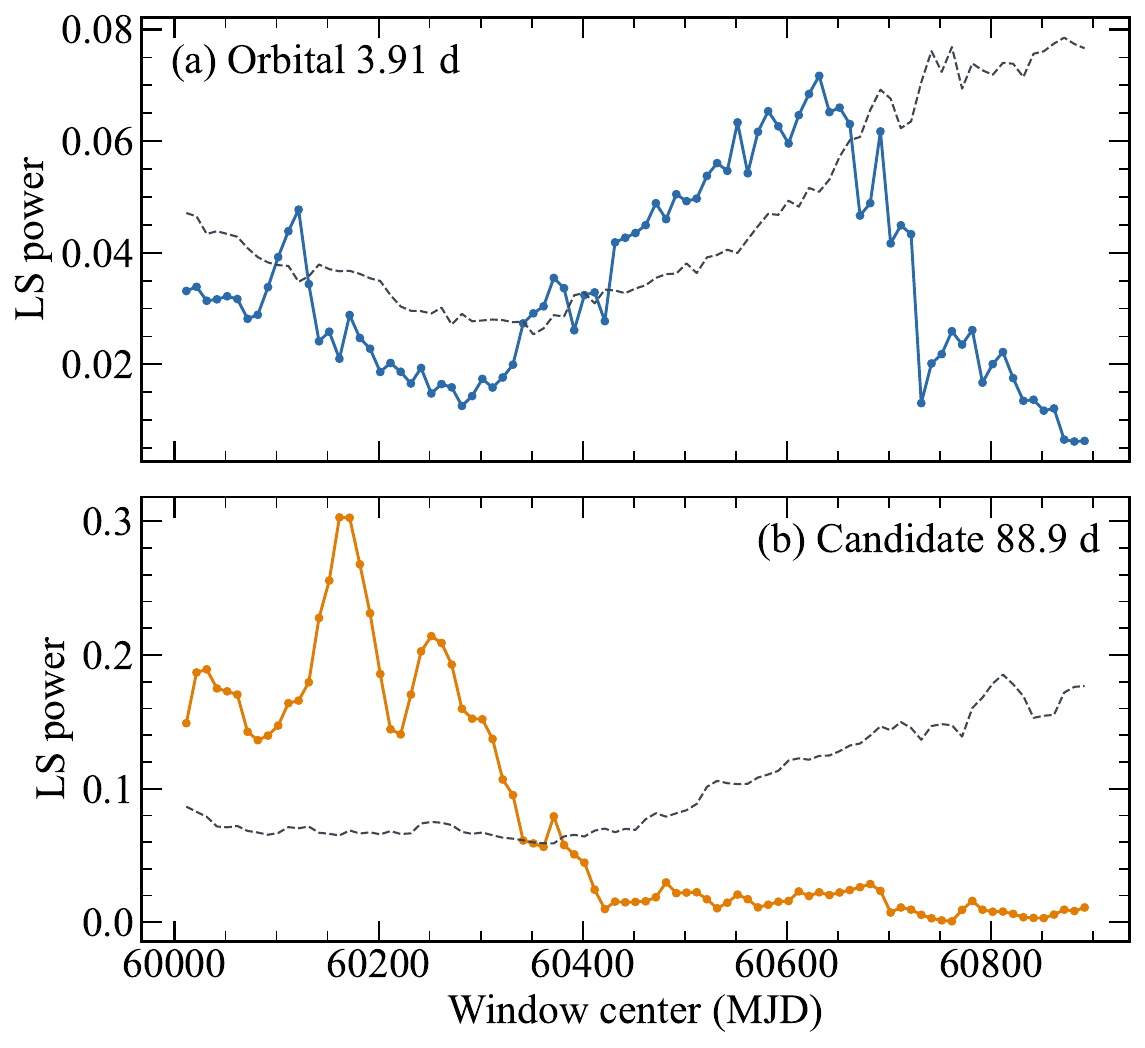}
\caption{Power evolution of two specific periods for LMC X-1. The dashed curve in each panel is the 99.73\% null threshold calculated separately for each window at that fixed period, derived from 5000 simulations. Power above the dashed curve means that the observed power is larger than 99.73\% of the simulated powers for that window and fixed period.
\label{fig:power_lc_lmc_x1}}
\end{figure}

The evolution of the power at these two target periods with time is shown in Figure~\ref{fig:power_lc_lmc_x1}. For every window and target period, we calculated a 99.73\% reference level from the corresponding distribution of the 5000 simulated LS powers. Each simulated light curve was analyzed using the same sliding windows as the observed data. At a given window center, 99.73\% of the powers generated under the adopted null model fall below the dashed reference curve at the specified period. These reference levels show when the power at a selected period is unusually high within an individual window.

\begin{figure}[t!]
\includegraphics[width=1.0\columnwidth]{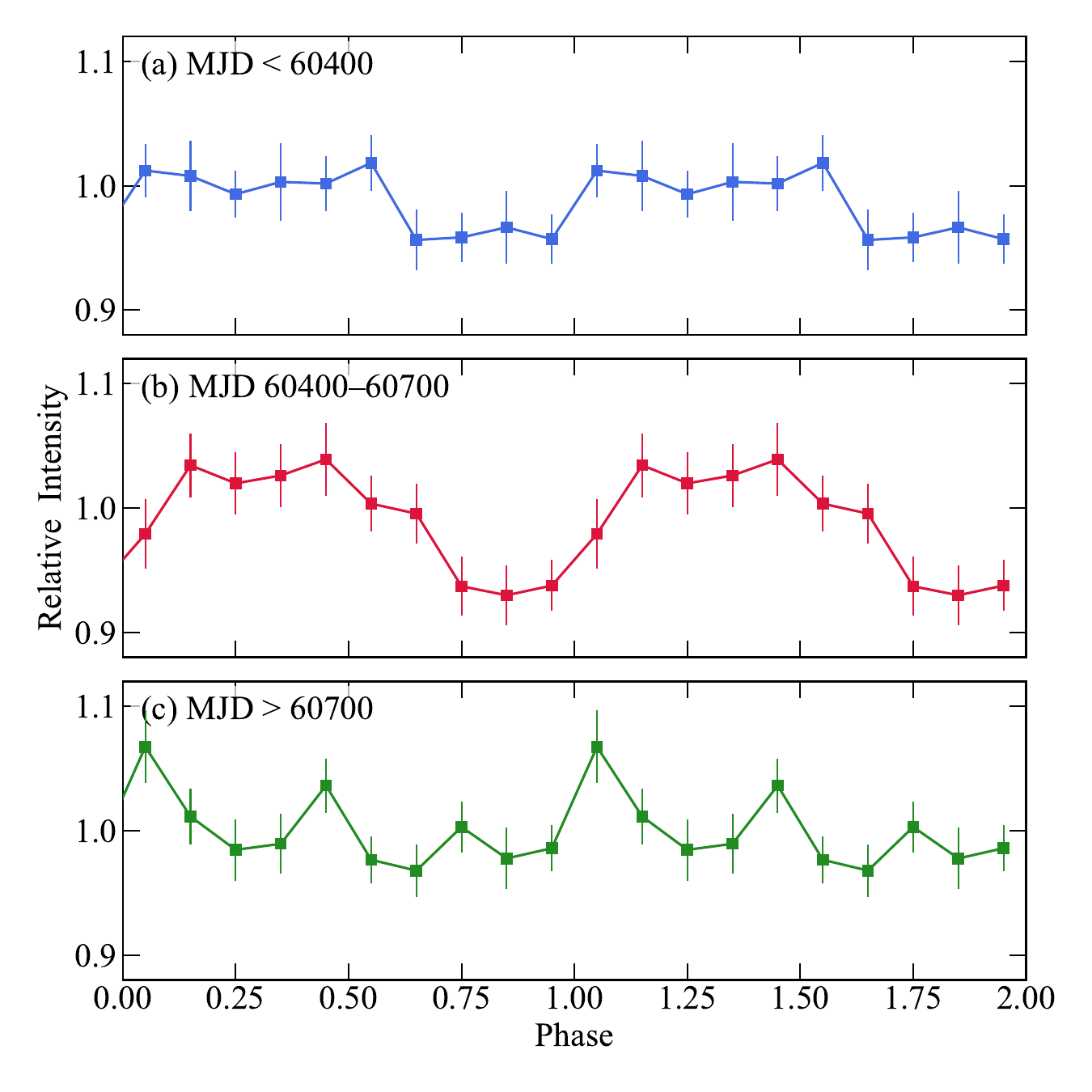}
\caption{The orbital phase profiles of LMC X-1 during three evolving stages with the relative intensities which were obtained by dividing the fluxes by a 15-d sliding median before folding at 3.91\,d. 
\label{fig:orbit_fold_lmc_x1}}
\end{figure}

To verify the detectability of the orbital period in our monitoring, we folded the light curves in three different evolving phases with the orbital period of 3.91 days with a start epoch of MJD 59864.82. Before folding, we computed a relative intensity of each data point by dividing the observed flux by the median flux within a 15-day sliding window, which can suppress the influence from the longer variations of LMC X-1. As shown in Figure~\ref{fig:orbit_fold_lmc_x1}, the folded profiles differ between evolving stages. In the first evolving stage, the profile shows only weak modulation. In the second stage, it exhibits a more significant single-peak structure. But in the third evolving stage, the flux shows no clear dependence on orbital phase. This behavior is consistent with the dynamic LS PSD.

\begin{figure}[t!]
\includegraphics[width=1.0\columnwidth]{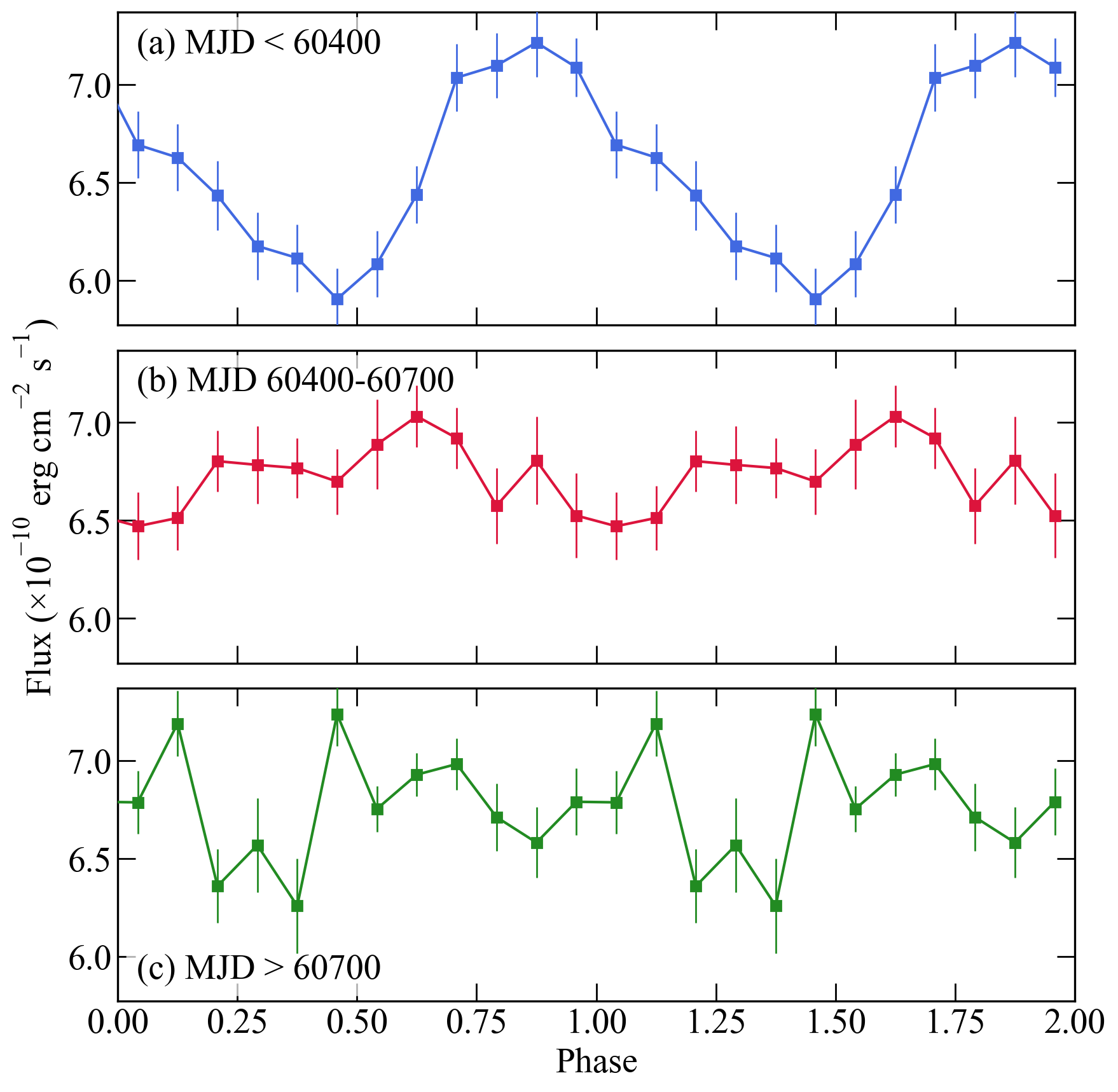}
\caption{The phase profiles of LMC X-1 during three evolving stages folded at the candidate period of 89\,d. 
\label{fig:candidate_fold_lmc_x1}}
\end{figure}

We also folded the 0.5--4\,keV fluxes at the candidate period of 89\,d with a start epoch of MJD\,59861.0. The observed fluxes were used in this case. As shown in Figure~\ref{fig:candidate_fold_lmc_x1}, the data before MJD\,60400 display a broad single-peak modulation. No comparable structure is apparent during the next two stages. This result is consistent with the concentration of the long-period cluster in the early part of the dynamic PSD.

We searched for corresponding signals in independent X-ray and optical monitoring data using the same general simulation method, with the window length and period range adjusted to the sampling of each data set. Among the data sets covering the LEIA and WXT monitoring interval, a cluster near 89\,d that reaches our significance threshold for the dynamic PSD is found only in the LEIA and WXT data.
The \textit{MAXI}/GSC 2--20\,keV dynamic spectrum contains a weak power excess near 89\,d around MJD\,60200. But this feature does not form a significant cluster. The only \textit{MAXI} cluster with $p_{\rm cluster}<0.05$ is located at approximately 71--76\,d, consistent with the $\sim72$-d modulation of the \textit{MAXI} observing window induced by the precession of the ISS orbit \citep{2009PASJ...61..999M, 2021ApJ...920..121Y}.
No significant cluster near either 3.91 or 89\,d is detected in the \textit{Swift}/BAT 15--50\,keV data.

In the optical band, the OGLE $I$-band data show no significant cluster with either 3.909\,d or 89\,d. 
The ATLAS and ASAS-SN light curves remain insufficient for a comparably sensitive test.

The archival \textit{RXTE}/ASM 1.5--12\,keV data cover a much earlier interval, MJD\,50087--55917, and cannot test whether the \change{$\sim$89-d} modulation seen by LEIA and WXT was present at the same epoch directly. 
The ASM dynamic PSD computed using its historical data contains prominent structures near 3.91\,d, 44--47\,d, and 303--377\,d. The latter two period ranges coincide with known systematic features of the \textit{RXTE}/ASM data \citep{2006ApJS..163..372W}.

\subsection{LMC X-3}\label{sec:lmc_x3_results}

\begin{figure}[t!]
\includegraphics[width=1.0\columnwidth]{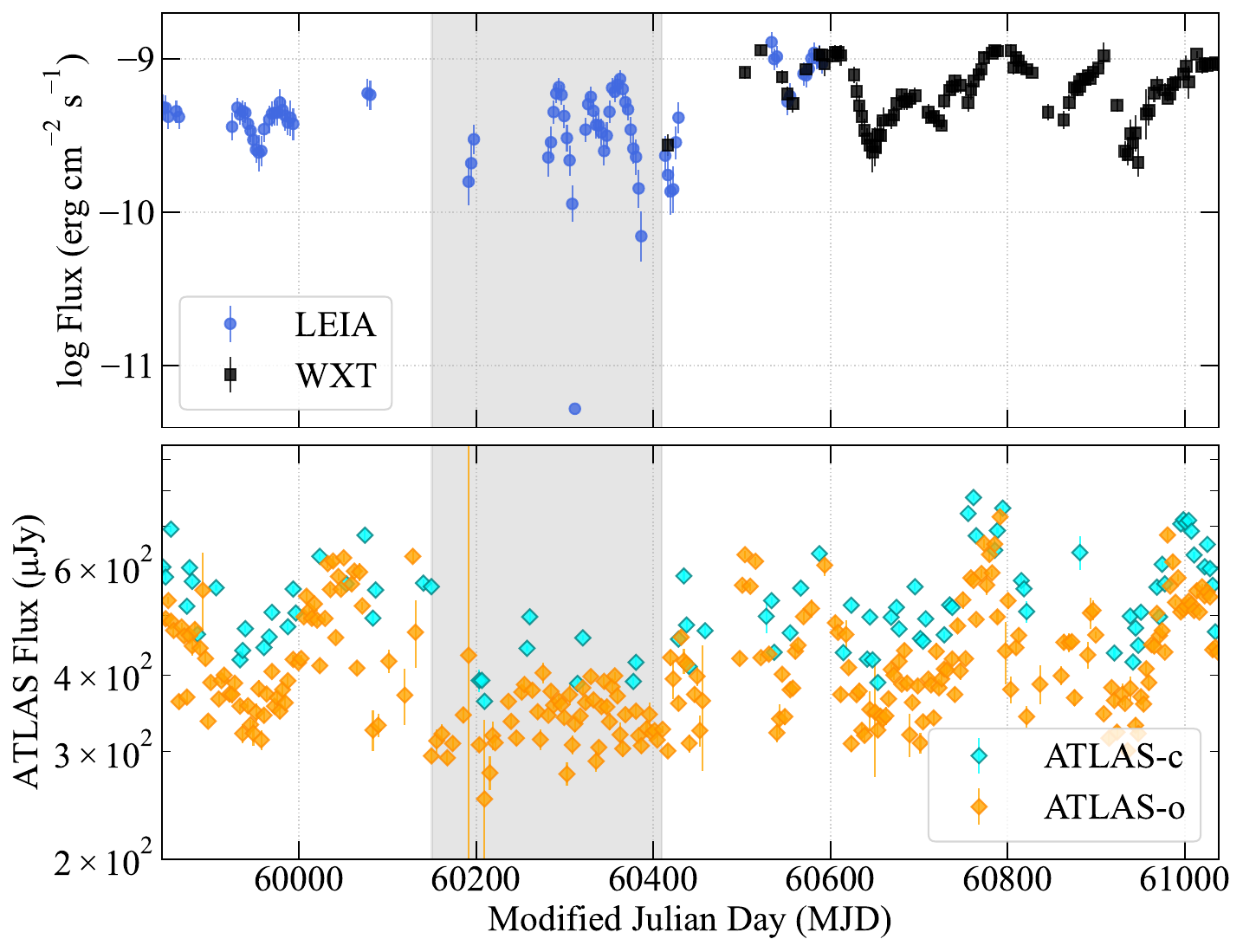}
\caption{Long-term light curves of LMC X-3. The upper panel shows the absorption-corrected 0.5--4.0\,keV flux measured by LEIA and EP/WXT, and the lower panel shows the contemporaneous ATLAS $c$-band and $o$-band monitoring. The data are rebinned to 3\,d for display.
\label{fig:lc_lmc_x3}}
\end{figure}

\begin{figure}[ht!]
\includegraphics[width=1.0\columnwidth]{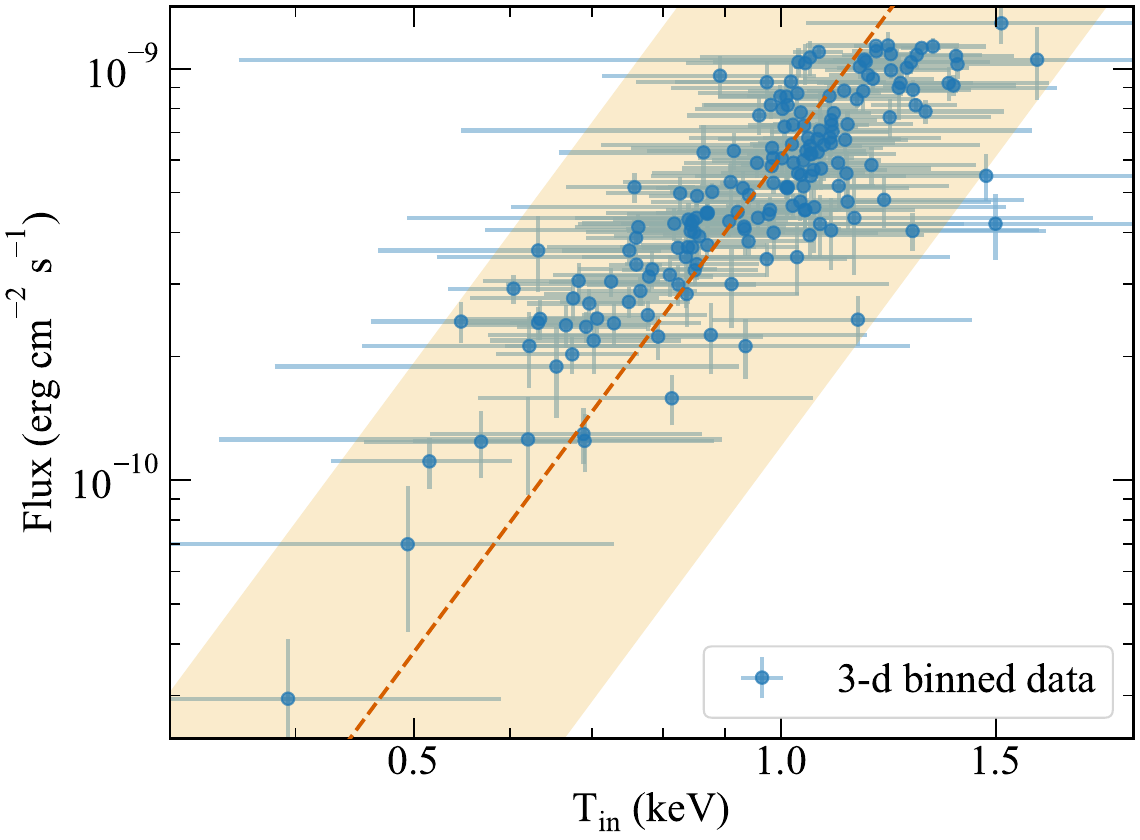}
\caption{The 0.5--4.0\,keV flux as a function of the disk temperature for LMC X-3. The data are binned with a length of 3 days. The dashed line shows the constrained $F\propto T_{\rm in}^{4}$ relation, and the shaded region is its $\pm3\sigma$ prediction band.
\label{fig:f_t_x3}}
\end{figure}

LMC X-3 is a source that exhibits significant long-term variability in both the optical and X-ray bands. Its 0.5--4.0\,keV spectra are well fitted by an absorbed multi-color blackbody model, \texttt{tbabs*cflux*diskbb}. The column density ($N_{\rm H}$) was fixed at $5.9 \times 10^{20}\ \text{cm}^{-2}$, derived from the $N_{\rm H}$ calculator using the \citet{1990ARA&A..28..215D} H~I map, to which we applied an additional correction factor of 1.25 to account for the molecular hydrogen column following \citet{2013MNRAS.431..394W}.
The absorption-corrected X-ray flux and the ATLAS optical light curve are shown in Figure~\ref{fig:lc_lmc_x3}. The LEIA coverage of LMC X-3 contains substantial gaps, whereas the EP/WXT sampling is more continuous. 
The disk temperature and 0.5--4.0\,keV flux are positively correlated with a Spearman correlation \change{$\rho=0.80$}, as shown in Figure~\ref{fig:f_t_x3}. 

\begin{figure}[t!] 
\includegraphics[width=1.0\columnwidth]{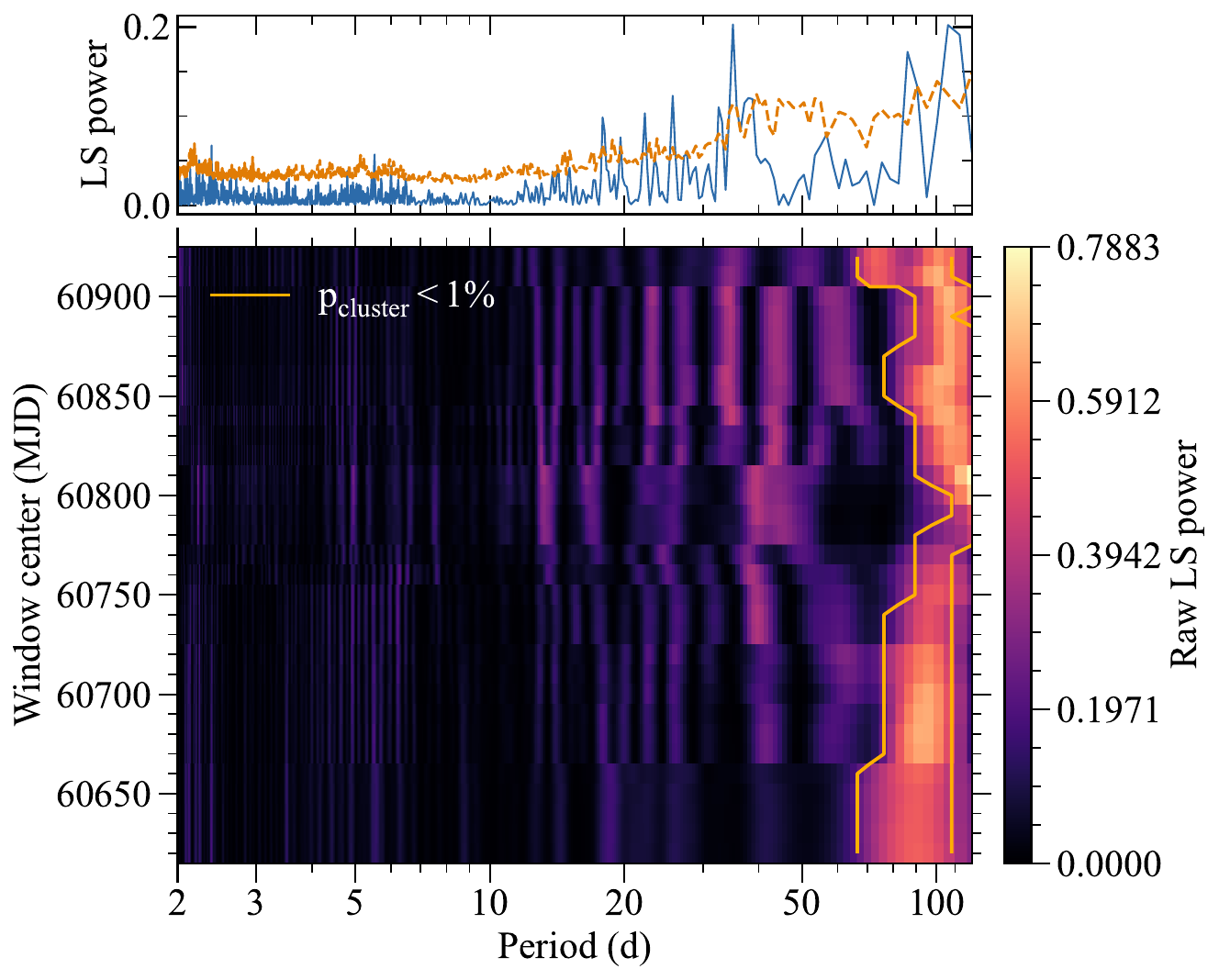} 
\caption{The upper panel shows the observed full-span LS periodogram of combined LEIA and WXT light curve of LMC X-3. The solid curve is the observed power. The dashed curve is the 99.73\% threshold from 5000 simulations. \change{The lower panel shows the dynamic LS PSD in 240-d windows stepped by 10 d. Solid contours mark clusters with $p_{\mathrm{cluster}}<0.01$.}
\label{fig:ls_psd_combined_lmc_x3}} 
\end{figure}

We searched the LEIA and EP/WXT light curves for long-term variability using the same LS periodogram calculation and simulation method described for LMC X-1 in Section~\ref{sec:lmc_x1_results}. The dashed curve in the upper panel of Figure~\ref{fig:ls_psd_combined_lmc_x3} is the 99.73\% threshold obtained from the 5000 null simulations. 
The LS periodogram is more complex than a pair of isolated narrow peaks, but it shows two principal power enhancements near $\sim$35\,d and $\sim$110\,d. The highest peak is at 109.6\,d, consistent with the variable long timescales previously reported for LMC X-3 \citep[e.g.,][]{1991ApJ...381..526C, 1992ApJ...400..330S, 2001MNRAS.328..139B}. \change{For the enhancement at shorter timescale near $\sim$35\,d,} the local probability is $3.3\times10^{-4}$ and the probability after scanning the full 2--120\,d period range is 0.0010. Therefore, the 35-d feature is unusual relative to the local red-noise continuum. It also appears as several peaks in the light curve near MJD\,60350.
\change{We calculated a dynamic LS periodogram for the more continuously sampled interval after MJD 60500. A globally significant connected structure extends around 71--120 d with its strongest power near 110\,d. In contrast, there are no significant structures in this interval near 35\,d.}

We checked the other X-ray light curves. However, neither the full \textit{MAXI} nor \textit{Swift}/BAT searches provide similar features. \textit{MAXI} only contains a marginal historical 35.5--37.5\,d cluster at MJD\,58095--59375 ($p_{\rm cluster}=0.037$) before the present LEIA and WXT interval. 
Then we searched the optical monitoring for corresponding timescales. The ATLAS dynamic spectrum contains a broad, globally significant cluster spanning approximately 73--180\,d over window centers MJD\,59928--60688 ($p_{\rm cluster}=3.3\times10^{-4}$), whereas its cluster intersecting 35--37\,d is not globally significant. The ASAS-SN $g$-band data contain an earlier 87--135\,d cluster over MJD\,59179--59904 but no significant 35-d structure. The optical data support evolving long-term variability, but do not show a significant counterpart to the 35-d X-ray feature.

The light curves also show intervals in which optical and X-ray bands are not well represented by a single shifted and rescaled curve. As shown in Figure~\ref{fig:lc_lmc_x3}, there are fluctuations during MJD\,60150--60410 in the X-ray light curve while the optical flux remains at a relatively stable and low level. Over the same interval the X-ray detections also show a lower average flux level than the other epochs.

\begin{figure}[t!]
\includegraphics[width=1.0\columnwidth]{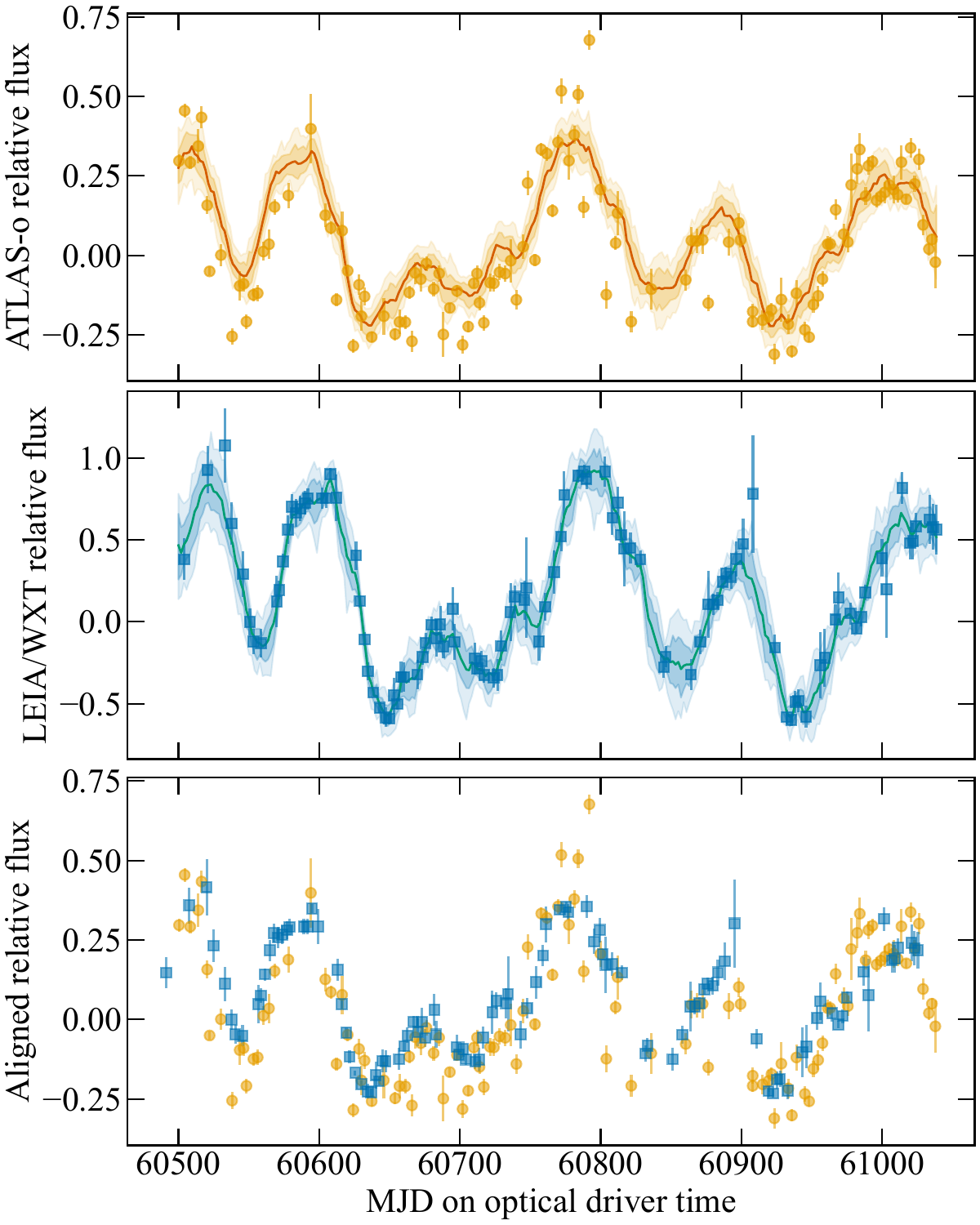}
\caption{Joint optical and X-ray lag fit results for the data of LMC X-3 after MJD\,60500. The upper and middle panels show the optical and X-ray data with the posterior median curves and their 68\% and 95\% confidence intervals. The lower panel compares the optical data with the X-ray data shifted earlier by the posterior median lag and rescaled to the optical amplitude. 
\label{fig:lag_lmc_x3}}
\end{figure}

After MJD\,60500, the optical and X-ray variations track one another much more closely. To quantify this correlation and measure their delay, we used a model which is similar to \texttt{JAVELIN} \citep{2011ApJ...735...80Z, 2013ApJ...765..106Z}. We assume that the ATLAS $o$-band optical light curve is a damped-random-walk (DRW) process. The X-ray light curve is a delayed and rescaled copy. The main fit uses 3-d bins and covers MJD\,60500--61038.5. Positive lag is defined as the X-rays following the optical emission.
The model has five free parameters: the logarithms of the DRW amplitude and timescale, the X-ray lag, the logarithm of the X-ray-to-optical scale factor, and the logarithm of the optical jitter that accounts for instrumental uncertainties or unresolved high-frequency variability.
The Gaussian process likelihood was evaluated at the irregular observation times. The posterior distribution was sampled with the Markov Chain Monte Carlo (MCMC) ensemble sampler \texttt{emcee} \citep{2013PASP..125..306F}. We ran three independent MCMC ensembles. In each ensemble, 36 walkers were initialized and evolved for 1000 burn-in steps, which were discarded. We then retained 3000 production steps per walker to map the posterior distributions. The joint light curve model is shown in Figure~\ref{fig:lag_lmc_x3}. The marginalized posterior distributions and parameter covariances are shown in the corner plot in Figure~\ref{fig:corner_lmc_x3} of the Appendix.

The posterior median lag is \change{$12.96^{+1.90}_{-1.31}\ \mathrm{d}$}, where the uncertainties are obtained from 68\% of the marginalized posterior. 
An optical lead of approximately two weeks is consistent with previous long-term monitoring of LMC X-3 \citep{2001MNRAS.328..139B,2014ApJ...783..101S}. This X-ray lag supports the interpretation that the multi-wavelength variability is driven primarily by fluctuations in the mass accretion rate, which propagate inward on a viscous timescale from the outer disk to the inner region.

\subsection{LMC X-4}

Previous broad-band studies of LMC X-4 identified a soft thermal component and interpreted it as emission reprocessed by the inner accretion disk \citep{2004ApJ...614..881H, 2010ApJ...720.1202H}. The high-state \textit{Suzaku} spectrum was fitted with a blackbody temperature of $kT_{\rm BB}\simeq0.18$\,keV \citep{2010ApJ...720.1202H}, while a later broad-band study reported a cooler disk component with $kT_{\rm in}\simeq0.065$\,keV \citep{2022MNRAS.512.3422A}. Although the high-energy tail of the former can extend above 0.5\,keV, the latter is concentrated near or below the lower boundary of the LEIA and WXT band. In our analysis, the LEIA and WXT spectra can be described by a single power-law model within 0.5--4\,keV. However, the limited bandpass and counting statistics do not allow us to test the soft thermal component separately.

LMC X-4 shows a $\sim30.5$-d superorbital modulation that is commonly attributed to changing obscuration by a warped, precessing accretion disk \citep{1981ApJ...246L..21L, 2001MNRAS.320..485O, 2022MNRAS.512.3422A}. We used the period of 30.3187~d reported by \citet{2026ApJ..1000...23C} as a reference clock for checking the profile and comparing data from different instruments.

\begin{figure}[t!]
\centering
\includegraphics[width=1.0\columnwidth]{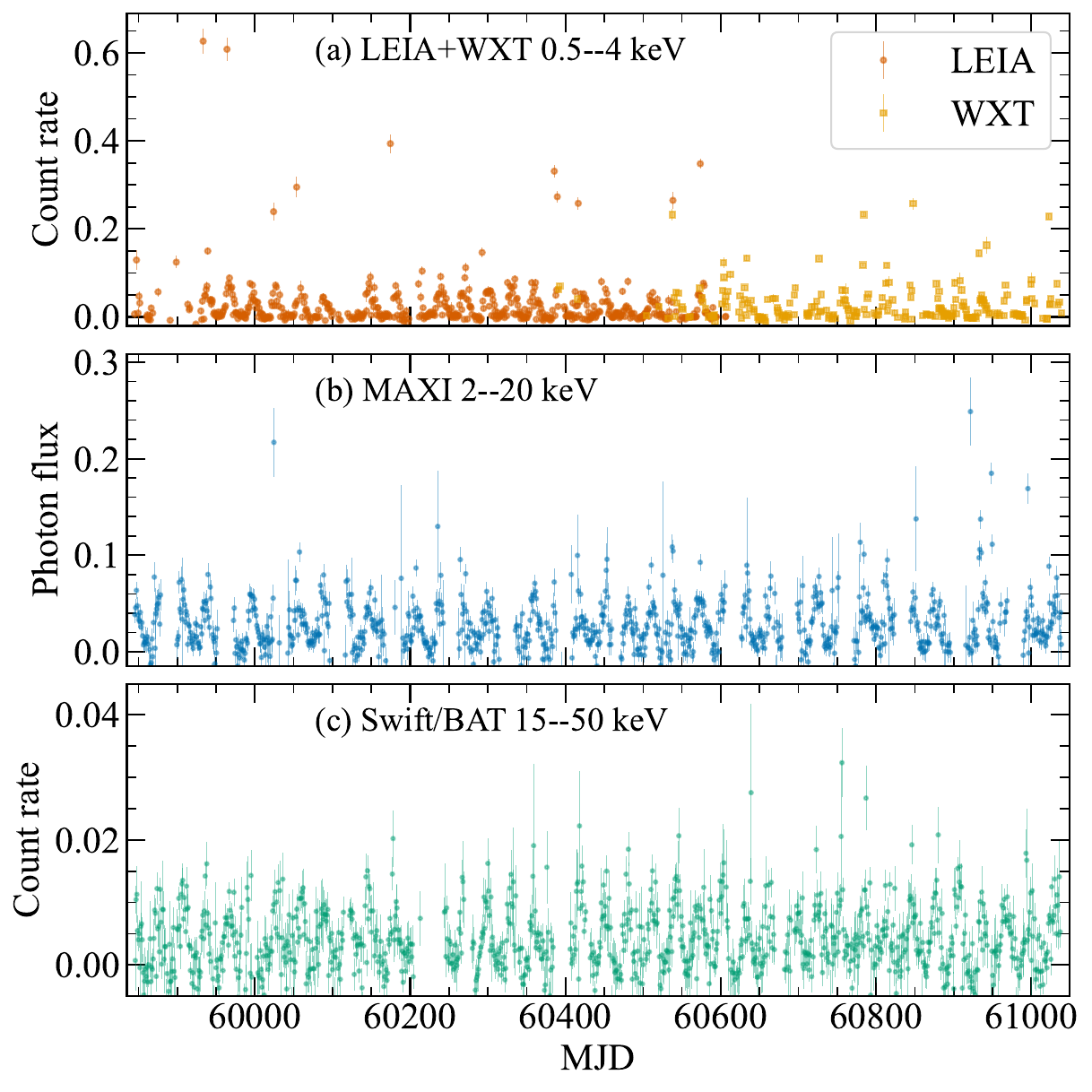}
\caption{Daily light curves of LMC X-4 from (a) LEIA and WXT at 0.5--4\,keV, (b) \textit{MAXI} at 2--20\,keV, and (c) \textit{Swift}/BAT at 15--50\,keV.}
\label{fig:lc_lmc_x4}
\end{figure}

\change{
Figure~\ref{fig:lc_lmc_x4} shows the daily background-subtracted measurements. Unlike Figure~\ref{fig:lc_lmc} which includes flux estimation based on spectral fits, the LEIA and WXT data in this plot are the forced photometry net count rates. 
The \textit{MAXI} points are public 2--20 keV photon fluxes derived from measured count rates assuming a Crab-like spectrum, while the \textit{Swift}/BAT points are public weighted mean 15--50 keV count rates. Negative values can occur when the source is weak and are statistically consistent with zero within their uncertainties. They were retained to avoid a detection-selected superorbital profile.
}

In addition to the recurrent superorbital high states, the three light curves contain several isolated flares. Short super-Eddington flares have been reported from LMC X-4 \citep{2003ApJ...586.1280M}. 
Most LEIA and WXT observations which indicated flares showed narrow peaks with timescales of several hundred seconds. Based on the spectrum of each observation, the peak count rates can be converted into 0.5--4 keV luminosities of $(0.5$--$1.6)\times10^{39}$\,erg\,s$^{-1}$, consistent with super-Eddington flares, although \change{the power-law fits and hardness ratio checks show} no common hardening or softening trends in these 0.5--4 keV flaring data. A systematic study of the short-term flares is beyond the scope of this work.
Because of the small samples and different observing cadences, we do not compare their phase distributions quantitatively. To prevent these flares from biasing the folded profiles, we excluded measurements lying more than $3\sigma$ above a periodic model. The measurements within the predicted orbital eclipse were also excluded using the updated orbital ephemeris of \citet{2024MNRAS.529.4056J}. 

\begin{figure}[t!] 
\includegraphics[width=1.0\columnwidth]{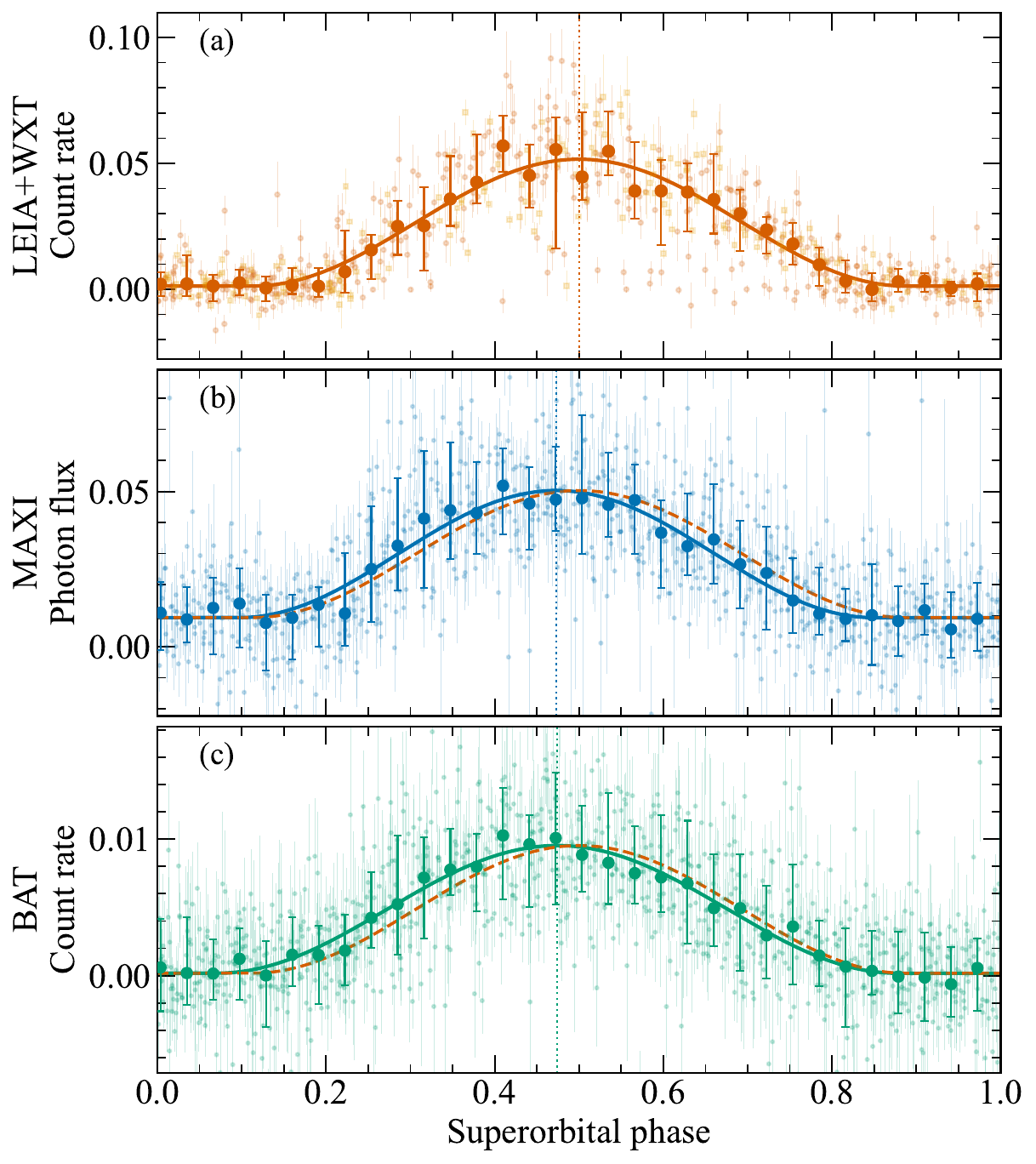} 
\caption{Superorbital profiles of LMC X-4 folded with $P=30.3187$~d. Panel (a) shows the combined LEIA+WXT 0.5--4\,keV count rate profile. \change{Panels (b) and (c) show the \textit{MAXI} 2--20\,keV photon flux profile and \textit{Swift}/BAT 15--50\,keV count rate profile, respectively}. Faint points represent individual measurements and large points show phase-bin medians with 68\% ranges. Solid curves show the constant plus cosine fits used to determine the peak phases. The dashed curves in panels (b) and (c) show the LEIA+WXT profile rescaled to the center and amplitude of the corresponding monitor curve. Dotted lines mark the peak phases.}
\label{fig:profile_lmc_x4}
\end{figure}

The folded profiles are shown in Figure~\ref{fig:profile_lmc_x4}. The measurements of LEIA and WXT were combined as a single 0.5--4\,keV count rate profile. All three bands were folded into 32 bins. We fitted a constant plus a cosine-shaped peak profile in all three bands. 
We used the peak of the fitted profiles to search for possible timing offsets between different energy bands. The offset was defined as the peak time of LEIA and WXT minus the peak time of another instrument. The uncertainties of the offset were estimated from 10000 block-bootstrap simulations following the block bootstrap framework for correlated data \citep{Kunsch1989}. 
As a result, the offset between 0.5--4\,keV and \textit{MAXI} 2--20\,keV is $\Delta t_{\mathrm{LEIA\&WXT}-\mathrm{MAXI}}= +0.81^{+0.23}_{-0.29}\ \mathrm{d}$, and the offset between 0.5--4\,keV and \textit{Swift}/BAT 15--50\,keV is $\Delta t_{\mathrm{LEIA\&WXT}-\mathrm{BAT}} = +0.78^{+0.28}_{-0.24}\ \mathrm{d}$, with errors showing 68\% uncertainties. According to the values, the LEIA+WXT superorbital peak occurs later than \textit{MAXI} and BAT.

\subsection{LMC X-2}

The individual 0.5--4.0\,keV spectra of LMC X-2 generally lack sufficient statistical quality and energy coverage to constrain a multi-component continuum model. We adopted a simple \texttt{powerlaw} model and used the corresponding \texttt{cflux} measurements to check the soft X-ray flux history. Although there is rapid variability, dividing the light curves into the 0.5--2.0 and 2.0--4.0\,keV bands does not reveal an evolution feature in the hardness--intensity or band--band diagrams. The limited photon counts in the sub-band and the narrow spectral range probably make it hard to show the short-timescale motion along the Z track.

\begin{figure}[t!]
\includegraphics[width=1.0\columnwidth]{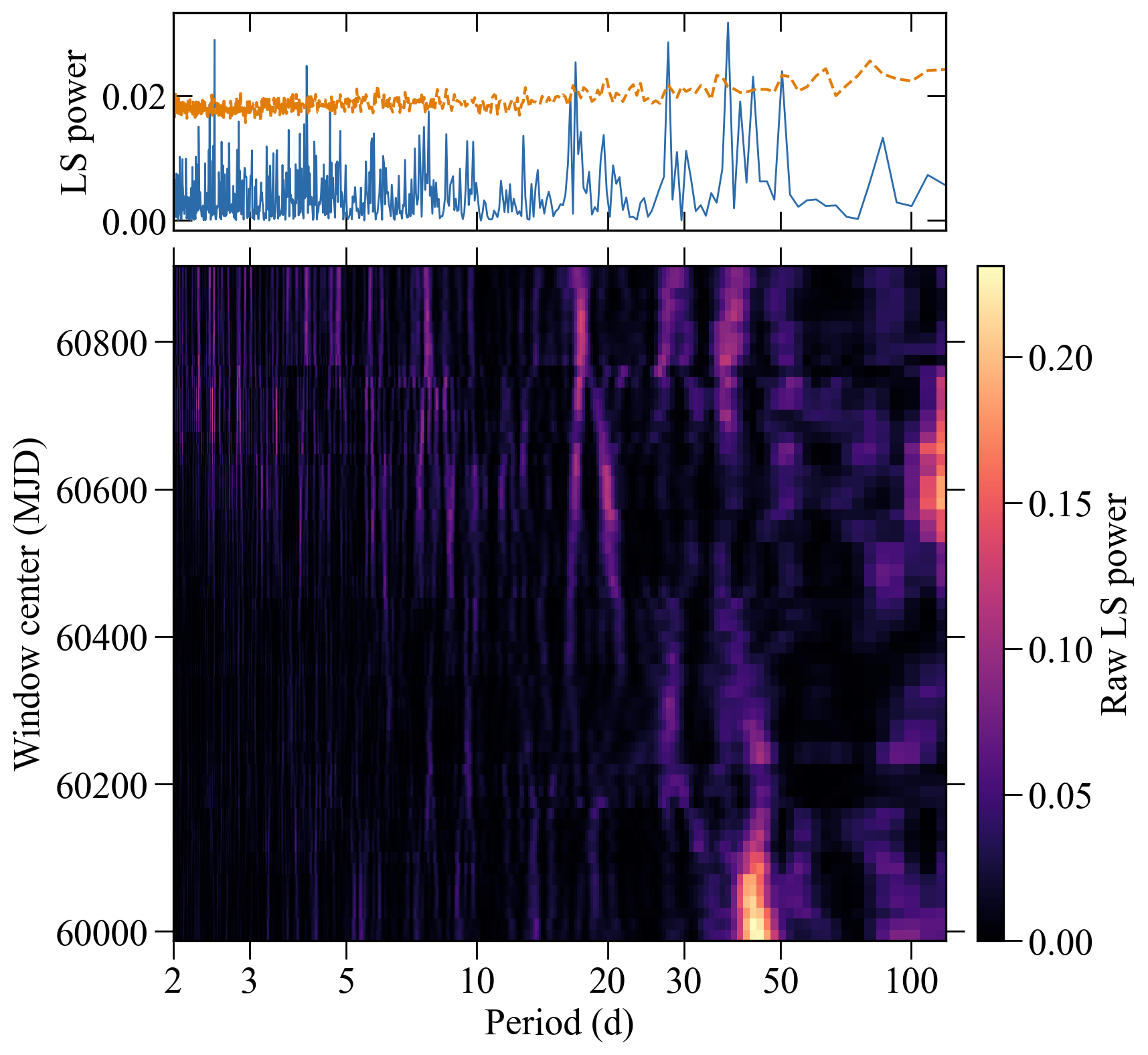}
\caption{LS analysis of LEIA and WXT data of LMC X-2. The upper panel shows the full-span LS periodogram. The dashed curve marks the 99.73\% reference at each period obtained from the 5000 simulations. The lower panel shows the dynamic LS PSD in 300-d windows stepped by 10\,d.
\label{fig:psd_lmc_x2}}
\end{figure}

We searched for long-timescale variability using the 0.5--4.0\,keV fluxes. We applied the same LS method, null model simulations, and cluster mass calculation as used for LMC X-1. As shown in Figure~\ref{fig:psd_lmc_x2}, the full-span LS spectrum has its highest peak near 37.9\,d, while the strongest connected structure in the dynamic spectrum spans approximately 40.2--48.2\,d over \change{MJD~59995--60115}. However, this component is not significant with \change{$p_{\rm cluster}=0.072$}, and no globally significant cluster is detected.

% A nominally significant cluster appears only when the sliding-window length is shortened to 240\,d. The feature is not stable against changes in window length, time binning, detector-module normalization, or the use of independent LEIA and WXT subsets. Its period range also coincides with a prominent sampling-window feature near 44.9\,d. We find no robust evidence for a persistent or transient long-period modulation in LMC X-2. The ATLAS measurements likewise show no clear one-to-one correspondence with the X-ray variations; this absence of correlation alone, however, is insufficient to distinguish between different origins of the optical emission.

\section{Discussion} \label{sec:discussion}

\subsection{Transient orbital and superorbital variability of LMC X-1}
\label{sec:lmc_x1_periodicity_discussion}

The main timing result is not merely the presence of peaks near 3.91 and $\sim$89\,d in the full-span periodogram, but the limited intervals over which the corresponding modulations remain detectable. 
In the dynamic power spectrum, the cluster near 89\,d extends over window centers \change{MJD\,60012--60412} with a probability of $p_{\rm cluster}=0.0002$, whereas the cluster at the orbital period extends over \change{MJD\,60342--60662 and is marginal at the 5\% global level with $p_{\rm cluster}=0.0492$}. The folded profiles also show the modulation at $\sim$89\,d is concentrated before MJD\,60400, while the 3.91-d modulation is most significant during MJD\,60400--60700. These results show that both signals are time-dependent.

The optical ephemeris gives $P_{\rm orb}=3.90917\pm0.00005$\,d, and a modulation at the same period was previously recovered from more than a decade of \textit{RXTE}/ASM observations \citep{2009ApJ...697..573O}. The earlier X-ray modulation was attributed to scattering and absorption in the O-star wind. In particular, orbital changes in the absorbing column measured from soft X-ray spectra can account for much of the observed modulation \citep{2010A&A...509L...8H}. Therefore, the reduced detectability of the 3.91-d peak outside the second stage may come from a change of the amplitude of the X-ray response to orbital phase. Variations in the density, ionization state, or asymmetry of the stellar wind provide possible \change{explanations} for the change. 
Energy-resolved orbital profiles and phase-resolved measurements of the absorbing column are required to distinguish a change in wind absorption, which is hard to do with LEIA and EP/WXT data.

If the candidate $\sim$89-d signal is physical, the timescale means it can be discussed as a superorbital modulation. Its broad and transient appearance is more consistent with a quasi-periodic timescale. Such behavior is not unusual among XRBs. Although dynamic power spectra show that some superorbital modulations remain coherent for many years, some others can change period or disappear for extended intervals \citep{2012MNRAS.420.1575K}. A tilted or warped accretion disk undergoing precession is a plausible interpretation. Radiation-driven warping can produce either stable precession near a restricted stability range or more complex quasi-periodic behavior away from that range \citep{2001MNRAS.320..485O}. Long modulations have been found in other wind-accreting supergiant systems similar to LMC X-1, showing that changes in a structured wind or in wind-disk coupling provide more possibilities \citep[e.g.][]{2013ApJ...778...45C}. The present data do not select between these mechanisms.

\change{
As shown in Figure~\ref{fig:lmc_x1_flux_tin}, changes in the disk temperature alone do not provide a tight description of the observed flux variability. The flux--temperature correlation is stronger during the interval where the long-period cluster is detected (Spearman $\rho=0.45$) than outside that interval ($\rho=0.26$) and the full monitoring interval ($\rho=0.34$). However, the bootstrap confidence ranges overlap. So we do not suggest that the underlying relations are significantly different between the intervals. Changes in wind absorption, projected disk area, or coronal covering can add scatter and prevent a simple $F\propto T_{\mathrm{in}}^4$ relation \citep{2001MNRAS.320..485O, 2010A&A...509L...8H, 2011ApJ...742...75R}. 
Moreover, when dividing the $\sim$89-d active interval data into different phase bins, the flux--temperature relation does not show significant phase dependence. Therefore, we regard the larger coefficient as a tentative trend rather than independent evidence for the origin of the $\sim$89\,d modulation.
}

Previous \textit{RXTE} work also found that the spectral variability of LMC X-1 does not follow a simple disk temperature--luminosity relation and suggested variable coronal covering as one possible explanation \citep{2011ApJ...742...75R}. However, the changes in accretion rate can not be ruled out, as the LEIA and WXT spectra only cover a limited energy range. 
On the other hand, the low binary inclination of $i\simeq36^{\circ}$ \citep{2009ApJ...697..573O} makes complete occultation of the inner disk by an outer disk less possible than in eclipsing systems. However, it does not exclude a precessing warp that changes the projected disk area, partially covers the emitting region, or changes the path through the disk atmosphere and stellar wind. 

The stages with different timing features from the $\sim$89-d modulation to the orbital modulation could indicate an evolving accretion or wind geometry. For example, a tilted disk could affect both the projected thermal emission and the line of sight through the focused wind, which can change the visibility of the orbital modulation as the disk structure evolves. However, the present power tracks can only suggest probable coupling between the two signals. Neighboring points in each track are strongly correlated because of the overlapping windows. The long-period cluster overlaps the start of the orbital-period cluster rather than ending at an independently measured change point.

\begin{figure*}[t!]
\centering
\includegraphics[width=1.0\textwidth]{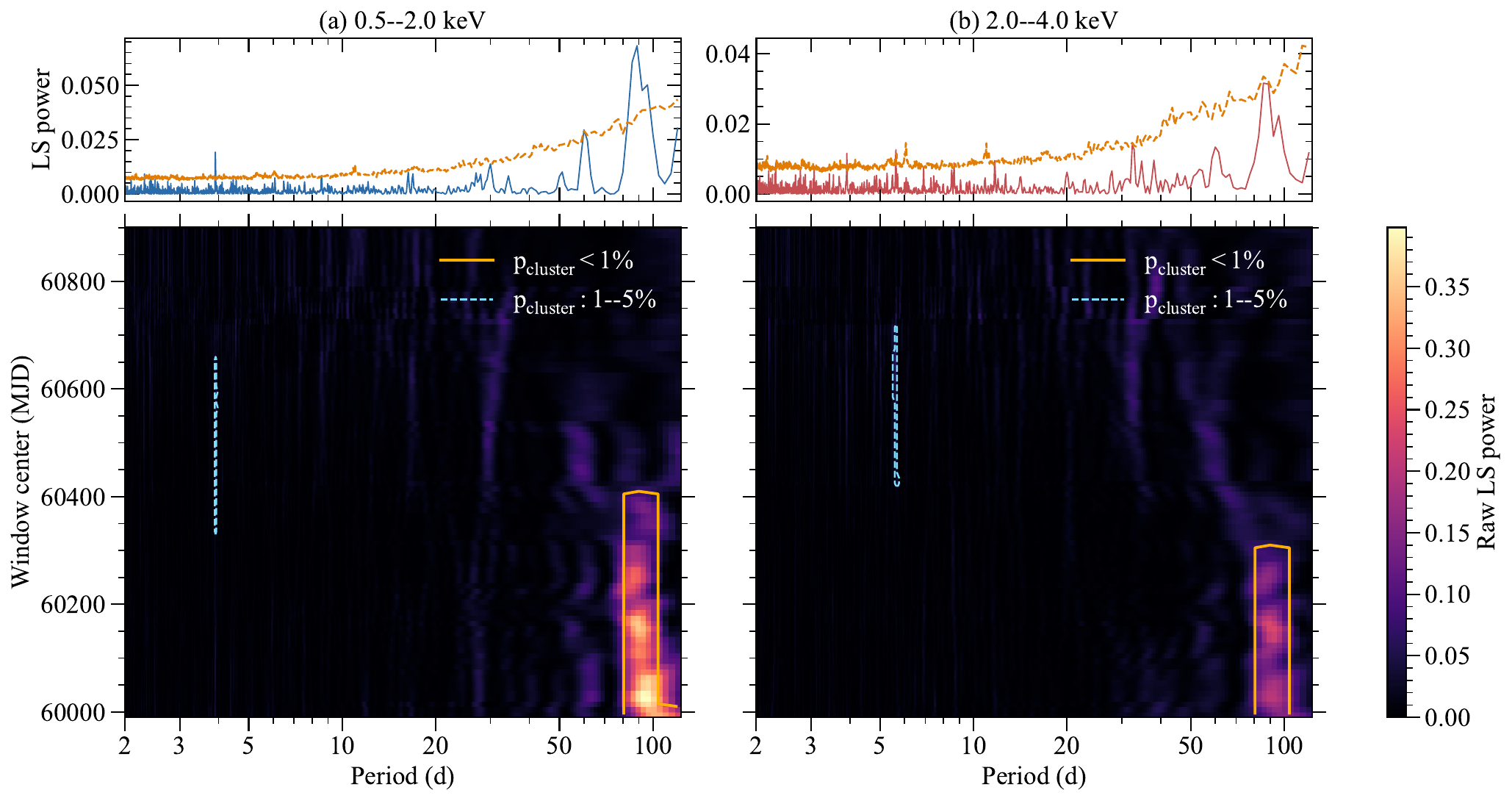}
\caption{Energy-resolved analysis of LMC X-1 in the 0.5--2.0\,keV (left) and 2.0--4.0\,keV (right) bands. The upper panels show the full-span LS periodograms, with the observed power plotted by the solid curves and the 99.73\% reference from 5000 simulations plotted by the dashed curves. The lower panels show the corresponding dynamic LS PSDs. The two dynamic spectra use the same color scale.}
\label{fig:lmc_x1_subband_dynamic}
\end{figure*}

It is noted that a significant cluster at $\sim$89~d is found only in the 0.5--4.0\,keV LEIA and WXT data. We repeated the analysis separately for the 0.5--2.0 and 2.0--4.0\,keV count rate light curves. As shown in Figure~\ref{fig:lmc_x1_subband_dynamic}, the candidate is detected in both sub-bands, with a higher LS power and a longer interval in the softer band. 
A comparable feature near this period is not commonly present in the light curves of other sources monitored by LEIA and WXT, which argues against a common instrumental or sampling origin for the feature. 
Because the soft X-ray spectrum of LMC X-1 is dominated by thermal disk emission, this energy dependence is consistent with the modulation being associated with material located close to the disk, although no conclusions can be drawn given the different statistical sensitivities of the two sub-bands.

\textit{MAXI} shows weak excess power near the same period and epoch, but it does not form a significant cluster. Its significant 71--76-d feature is consistent with the approximately 72-d precession of the ISS orbit \citep{2009PASJ...61..999M, 2021ApJ...920..121Y}. \textit{Swift}/BAT and OGLE provide no significant counterpart at $\sim$89\,d. These non-detections suggest either a process which only occurs in the soft band, such as variable absorption or modulation of the thermal disk component, or a signal whose amplitude is below the sensitivity of the hard band and optical data.
On the other hand, given that no significant cluster near 3.91 d is obtained from the \textit{MAXI} or \textit{Swift}/BAT light curves, the recovery of the orbital modulation in the LEIA and WXT data indicates that the LEIA and WXT monitoring is more sensitive to the weak periodic variability of LMC X-1.

The much earlier \textit{RXTE}/ASM light curve cannot test the contemporaneous behavior of the $\sim$89-d feature. Although there are structures at 44--47 and 303--377\,d, the latter range overlaps the well-known annual feature in ASM data, while the 44--47-d signal lies within the broad frequency interval associated with the approximately 53-d precession of the \textit{RXTE} orbit, considering that sampling aliases and spectral leakage can also redistribute power into nearby frequencies \citep{2005PASA...22..267F, 2006ApJS..163..372W, 2018ApJS..236...16V}. Besides, the two clusters are related in the dynamic analysis, which suggests that the two features may be produced by a common sampling or instrumental effect or by related aliases.

In general, the observations support a transient soft X-ray modulation near $\sim$89\,d and a variable X-ray detection of the orbital period. A temporarily precessing or evolving disk-wind geometry is consistent with the observed behaviors, including a quasi-periodic long timescale variability, a changing orbital modulation, and the absence of a simple temperature--flux relation. The confirmation of the feature needs further continued monitoring in soft X-ray and other bands, which will offer opportunities to check if the feature reappears, drifts in period, or appears only during particular spectral or wind conditions.

\subsection{Optical/X-ray coupling and transient decoupling in LMC X-3}
\label{sec:lmc_x3_optical_xray_discussion}

The X-ray delay measured using the data after MJD\,60500 provides evidence that the long-term optical and X-ray variability are related. Our posterior median of \change{$t_{\rm X}-t_{\rm opt}=12.96^{+1.90}_{-1.31}\,\mathrm{d}$} is consistent with the approximately two-week X-ray delay found in earlier studies \citep{2001MNRAS.328..139B, 2014ApJ...783..101S}. The X-ray delay indicates that accretion fluctuations first appear in the outer disk where optical radiation dominates and then reach the inner region where X-ray photons are mainly produced on a viscous timescale. This interpretation is also consistent with the absence of a stable optical long period reported by \citet{2001MNRAS.328..139B}. 

However, our model assumes that the delay and scaling between the two bands remain constant. The fit results after MJD\,60500 in Figure~\ref{fig:lag_lmc_x3} show the characteristic delay during this interval, but do not imply that the same relation applies throughout the full light curve.
During MJD\,60150--60410, the optical flux stays relatively low and weakly variable, while the 0.5--4\,keV X-ray light curve shows significant variability with a lower flux and disk temperature than at most other epochs. Such behavior suggests that the optical radiation is not just from the outer disk. It also contains contributions from the donor star and X-ray reprocessing by the star and disk. In the model of \citet{2014ApJ...783..101S}, the photons from the companion star can make the observed optical variations weaker. \citet{2017ApJ...849...32T} also found that the UV emission during an anomalous low state was fainter and less variable than in a normal low state, with the X-ray rise following the UV by about 8\,d. Therefore, the mismatch between optical and X-ray bands in our data may be caused by changes in the outer disk or in X-ray heating. The present data cannot distinguish between them.

The LS periodogram shows two broad power structures near 35\,d and 100--110\,d. The longer timescale is consistent with the known variable long-term modulation reported for LMC X-3 \citep{1991ApJ...381..526C, 2000ApJ...528..410P, 2001MNRAS.320..327W, 2012ApJ...756..146S}. The broad and complex profile also suggests that it is not stable. A disk-wind limit cycle has been proposed to explain this long-term variation and the optical lead \citep{1986ApJ...306...90S, 2001MNRAS.328..139B, 2001MNRAS.320..327W}. Although the high-resolution XMM-Newton spectra found no direct wind signature, a highly ionized disk wind could not be excluded \citep{2003MNRAS.345..639P}.
\change{The dynamic PSD provides an additional distinction between the two timescales. After MJD 60500, it contains a globally significant broad structure spanning 71--120\,d, with its strongest power near 110\,d, but no significant cluster near 35\,d. So the $\sim$35-d enhancement in the full-span periodogram is not a persistent feature.}

The 35-d structure requires separate consideration. The earlier long-term studies do not report a comparable timescale for LMC X-3. In our data it is most significant when the optical and X-ray light curves are poorly matched. The other X-ray monitors do not independently confirm it. If the 35-d structure is independent, its lack of an optical counterpart would tentatively associate it with the disk but not with a fluctuation that begins in the outer region where the optical emission dominates.  The lower X-ray flux and $T_{\rm in}$ suggest that the source could be cooler and fainter during this interval. But we cannot determine whether the spectral change and the 35-d structure have the same origin. Longer X-ray monitoring with simultaneous optical data is required to determine whether the feature recurs and whether it changes with spectral state.

\subsection{X-ray phase offsets in LMC X-4}
\label{sec:discussion_lmc_x4_lag}

The folded profiles indicate that the LEIA+WXT peak occurs later than the \textit{MAXI} and \textit{Swift}/BAT peaks by $+0.81^{+0.23}_{-0.29}$~d and $+0.78^{+0.28}_{-0.24}$~d, respectively.

We further checked the phase evolution in four cycle intervals following the approach of \citet{2026ApJ..1000...23C} with the same constant plus peak model used in our analysis. The mean offset between \textit{MAXI} 2--20\,keV and \textit{Swift}/BAT 15--50\,keV is $+0.0038_{-0.0070}^{+0.0071}$ cycles before MJD 57000, and $-0.0102_{-0.0070}^{+0.0068}$ cycles during MJD 57000--60461. Thus, our simple model can recover the absence of a clear offset in the earlier interval and the tendency for the \textit{MAXI} peak to precede the BAT peak after MJD 57000 as reported by \citet{2026ApJ..1000...23C}, although it is smaller than their values obtained from high-order profile fitting. This suggests that the evidence for a soft lead is present in part of the monitor data, while its measured amplitude depends on how the broad and asymmetric superorbital profile is represented.
Based on a similar method, we divided the LEIA and WXT observations into nine intervals, each including four superorbital cycles. We find no significant evidence that the LEIA or WXT peak offset changes systematically during the available monitoring period. The positive LEIA+WXT offsets cannot be explained as a smooth continuation of the phase evolution reported by \citet{2026ApJ..1000...23C}.

The opposite signs of our results and the soft lead reported by \citet{2026ApJ..1000...23C} may arise from different energy coverage as well as disk geometry. 
The LEIA and WXT data in the 0.5--4\,keV band are more sensitive to the absorption and reprocessed emission. 
In the warped disk model, the precessing disk obscures the central X-ray source periodically. The hard emission is mainly produced close to the neutron star, while part of the soft emission may be produced when hard X-rays are reprocessed by the disk \citep{2010ApJ...720.1202H, 2020ApJ...888..125B, 2022MNRAS.512.3422A}. 
Changes in the disk shape can alter the obscuration and the visible reprocessing region at different energies, causing the soft and hard profiles to peak at different phases. 
\citet{2026ApJ..1000...23C} showed that an asymmetric warped disk could explain the shift between different bands. However, their model was developed for a soft lead and does not explain the soft lag here. Whether a different warp geometry can produce a shift in the opposite direction requires further modeling. 
The energy-dependent changes of the 13.5-s pulse profile reported by \citet{2010ApJ...720.1202H} and \citet{2020ApJ...888..125B} support the reprocessing picture, although they concern the neutron star spin pulse rather than the $\sim30$-d superorbital profile. 
It is noted that the absence of a required thermal component in our LEIA and WXT spectra does not rule out reprocessing due to the limited energy coverage and counting statistics.

The main limitation of our measurement is the non-uniform soft X-ray sampling. LEIA and WXT detect LMC X-4 mainly during the superorbital high state. The photometry method reduces the detection selection bias, but cannot provide uniform phase coverage. 
Besides, the model we used does not describe the asymmetric profiles in detail. More uniform simultaneous monitoring below 4\,keV and above 10\,keV is required to determine whether the positive offset persists and whether it varies on a longer timescale.

\section{Conclusion} \label{sec:conclusion}

We have used LEIA and EP/WXT observations to characterize the long-term 0.5--4.0\,keV variability of four bright LMC XRBs. 

LMC X-1 shows time-dependent behavior. \change{A broad 72--120\,d candidate structure with its strongest power near $\sim$89\,d} is the most significant early in the monitoring, while the 3.91-d orbital modulation becomes detectable later. The two structures do not persist throughout the full monitoring span. The lack of a significant hard X-ray or optical counterpart suggests that the \change{broad long-period feature near $\sim$89\,d} may be enhanced in the soft band, although its origin remains uncertain. 

LMC X-3 shows broad signals near $\sim$35 and $\sim$110~d in the LS periodogram. \change{In the dynamic PSD after MJD 60500, only the long-term structure remains globally significant, indicating that the $\sim$35-d feature is not persistent during the later more continuously sampled interval.} After MJD~60500, the optical variations lead the X-rays by \change{$12.96^{+1.90}_{-1.31}$~d}, consistent with the model of inward propagation of accretion rate fluctuations. However, an earlier interval shows decoupling between optical and X-ray radiation. 

LMC X-4 exhibits its 30-day superorbital modulation. The folded profiles show that the LEIA+WXT peak occurs $0.81^{+0.23}_{-0.29}$~d after the \textit{MAXI} peak and $0.78^{+0.28}_{-0.24}$~d after the \textit{Swift}/BAT peak. No significant offset changes are detected during the LEIA and WXT monitoring interval.

LMC X-2 shows variability without a global significant feature in the dynamic spectrum.

These results show that wide-field focusing observations can reveal evolving soft X-ray behavior that is difficult to recover from time-averaged or harder band records. Continued EP monitoring with simultaneous optical and broad-band X-ray coverage will be important for testing the existence, state dependence, and energy dependence of these signals.

%% Please use the acknowledgment and contribution environments. This will 
%% be anonomyized when the "anonymous" style option is used. 
\begin{acknowledgments}
This work is based on data obtained with the Einstein Probe (EP), also known as ``Tianguan''. EP is a space mission supported by the Strategic Priority Program on Space Science of the Chinese Academy of Sciences, in collaboration with the European Space Agency, the Max Planck Institute for Extraterrestrial Physics (Germany), and the Centre National d’Études Spatiales (France). This work is supported by the National Key R\&D Program of China No. 2025YFF0511100.
This work is also based on the data obtained with LEIA, a pathfinder of the Einstein Probe mission, which is supported by the Strategic Priority Program on Space Science of Chinese Academy of Sciences (grants XDA15310000 and XDA15052100).
WZ acknowledges the support by the National Natural Science Foundation of China (grants 12573019, 12333004, 12433005).
The OGLE project has received funding from the Polish National Science Centre grant OPUS-28 2024/55/B/ST9/00447 awarded to AU.
AU acknowledges support from the ``Copernicus 2024 Award" of the Polish FNP and German DFG agencies.

\end{acknowledgments}

% \begin{contribution}
% %%This section gives authors the space to recognize author contributions. The text inside this environment is NOT counted towards the total word quanta. At a minimum, manuscripts are expected to include this text:

% All authors contributed equally to the Terra Mater collaboration.

% %% But authors are expected to provide more specific details, e.g. 
% %%
% %%SC was responsible for writing and submitting the manuscript.
% %%WWM came up with the initial research concept and edited the manuscript.
% %%OTS obtained the funding and edited the manuscript.
% %%EBF provided the formal analysis and validation. He also edited the manuscript.
% %%GEH Supervised the undergraduates, wrote the software and administers the project github and Zenodo repositories.
% %%
% %% Authors can use the Contributor Role Taxonomy (CRediT) at
% %% https://credit.niso.org
% %% for ideas on how write a good statement tailored to their needs.

% \end{contribution}

\facilities{EP (WXT), SATech-01 (LEIA), MAXI, Swift (BAT), RXTE (ASM), ATLAS, ASAS-SN, OGLE}

\software{Astropy \citep{2013A&A...558A..33A, 2018AJ....156..123A, 2022ApJ...935..167A},
          corner \citep{2016JOSS....1...24F},
          emcee (v3.1.6; \citealt{2013PASP..125..306F}),
          HEASoft (\url{https://heasarc.gsfc.nasa.gov/lheasoft/}),
          Jupyter \citep{2016ppap.book...87K},
          Matplotlib \citep{2007CSE.....9...90H},
          NumPy \citep{2020Natur.585..357H},
          pandas \citep{2010scpy.soft.....M},
          Python (\url{https://www.python.org/}),
          SciPy \citep{2020NaMet..17..261V},
          \texttt{wxtproducts} (v0.1.0),
          XSPEC (v12.10.1; \citealt{1996ASPC..101...17A})}


\appendix
\twocolumngrid
\renewcommand\thefigure{A\arabic{figure}} 
\setcounter{figure}{0} 

\section{The null model simulation and the significance assessment of the LMC~X-1 periodograms} \label{app:lmc_x1_mc_method}

The significance calculations for the LMC X-1 periodograms were based on a null model containing power-law red noise and measurement noise, but no periodic component. This choice was motivated by the broad-band aperiodic variability commonly observed in BHXRBs and by the increase in the LMC X-1 periodogram towards low frequencies \citep{1999ApJ...514..939W,2002ApJ...572..392B,2014SSRv..183...43B}. This appendix describes the normalization of the LEIA and WXT measurements, the construction of the null model, the generation of simulated light curves, the reference levels for the full-span periodogram, and the cluster significance assessment of the dynamic PSD shown in Figs.~\ref{fig:psd_lmc_x1} and \ref{fig:power_lc_lmc_x1}.

Before fitting the noise continuum, we placed the LEIA and WXT measurements on separate dimensionless fractional-flux scales. For each instrument, we calculated a mean flux using weights of $1/\sigma_i^2$, so that measurements with smaller statistical uncertainties contributed more strongly. Each measured flux and its uncertainty were then divided by the weighted mean of the corresponding instrument, and one was subtracted from the normalized flux. A fractional flux of 0.1 represents a flux 10\% above the weighted mean of that instrument. The resulting reference mean fluxes were $6.51\times10^{-10}$ and $6.70\times10^{-10}\,\mathrm{erg\,s^{-1}\,cm^{-2}}$ for LEIA and WXT, respectively, corresponding to a difference of only 2.9\%. Because the two instruments did not sample exactly the same epochs, this close agreement should not be interpreted as a direct measurement of their cross-calibration offset.

We calculated a full-span LS periodogram of the fractional fluxes using the \texttt{psd} normalization and fitted its continuum with
\begin{equation}
S(f)=Af^{-\alpha}+C,
\label{eq:lmc_x1_null_psd}
\end{equation}
where the power law describes the red-noise component and $C$ is the high-frequency constant. Because the measurement uncertainties are supplied to the generalized LS calculation, the resulting \texttt{psd}-normalized powers are dimensionless weighted least-squares quantities. Consequently, neither $A$ nor $C$ can be interpreted directly as a variance. The period intervals 3.5--4.3 and 70--105\,d were excluded from the continuum fit to prevent the two features being tested from biasing the fitted continuum.

Following \citet{1995A&A...300..707T}, we generated 5000 light curves with a time grid of 0.25-d over a duration at least six times the observed span, which are normalized to zero mean and unit rms. Then we interpolated them to the actual observing times. This method reduces the red-noise leakage while retaining the real sampling pattern \citep{2002MNRAS.332..231U,2013MNRAS.433..907E}.

We determined the red-noise amplitude by passing a set of simulated red-noise light curves through the actual sampling and the same LS calculation used for the observed data. The parent series of every simulation was normalized to zero mean and unit rms before sampling. We then calculated the median LS periodogram of these simulations, $\widetilde{P}_{\rm unit}(f)$. The calibration was restricted to frequency bins in which the fitted red-noise power, $Af^{-\alpha}$, exceeded the flat noise level, $C$. Because LS power scales with the square of the amplitude of the light curve, the red-noise scale $r$ was taken as the square root of the median ratio of $Af^{-\alpha}$ to $\widetilde{P}_{\rm unit}(f)$ over these bins. This gave $r=0.1139$. Here, $r$ is the amplitude scale associated with the adopted simulation grid, frequency range, and sampling procedure. 
% It is not a model-independent fractional rms integrated over an arbitrary frequency interval.

We calibrated the measurement noise in a similar manner. At each observed epoch, we generated independent Gaussian noise with a standard deviation equal to the corresponding fractional flux uncertainty, $s_i$, and calculated its LS periodogram using the actual observation times and uncertainties. We estimated the reference white-noise level from the median simulated LS power in frequency bins where the fitted red-noise component, $Af^{-\alpha}$, was lower than the constant component, $C$. The simulated measurement noise was then multiplied by a factor $\kappa$ so that its median LS power matched $C$. Because multiplying the simulated noise values by $\kappa$ increases their LS power by $\kappa^2$, $\kappa$ is the square root of the ratio between the fitted and simulated flat noise levels. We obtained $\kappa=0.968$, close to unity.
This calibration assumes that the constant component of the fitted continuum is produced mainly by independent measurement errors. If unresolved short-timescale variability or instrumental effects also contribute to this component, they will also affect the inferred value of $\kappa$. In that case, $\kappa$ should be regarded as an empirical correction to the total flat noise level. 
% A single value of $\kappa$ was used for all sliding windows. Differences in their noise distributions were nevertheless retained because each simulated light curve used the actual observation times, flux uncertainties, and LEIA/WXT composition of the corresponding window.

For each complete simulation, we generated a red-noise light curve with the fitted spectral slope, multiplied its fractional variations by $r$, and expressed it relative to the reference mean flux of the corresponding instrument. Independent measurement noise was then added at every observed epoch, with a standard deviation of $\kappa\sigma_i$, where $\sigma_i$ is the measured flux uncertainty. Each simulated light curve contained both red-noise variability and measurement noise but no periodic component. 
% The 5000 red-noise and measurement-noise components were combined into 5000 complete simulated light curves; they were not treated as two separate sets of 5000 simulations.
We compared the binned LS periodogram of the data with the distribution obtained from the simulations. The median logarithmic ratio of the observed power to the median simulated power was $-0.068$ dex. This agreement indicates that the simulations provide a reasonable description of the observed broad-band noise continuum, although the comparison is a diagnostic rather than a formal goodness-of-fit test. 
% The probabilities reported in this work are conditional on the fitted continuum and its calibrated amplitudes; uncertainty in the fitted continuum parameters is not propagated through the simulations.

We generated 5000 light curves from the null model and calculated their LS periodograms. At every period position, the 99.73\% reference level was defined as the 99.73rd percentile of the 5000 simulated powers at that period. The dashed curve in the upper panel of Figure~\ref{fig:psd_lmc_x1} shows these values. An observed power above this curve is higher than 99.73\% of the powers generated by the adopted null model at the same period.

To investigate the evolution, we further calculated dynamic LS periodograms using a 300-d sliding window stepped by 10\,d. Each of the 5000 complete null-model simulations was analyzed using exactly the same sliding windows as the observed light curve.

At each time-period cell in the dynamic PSD, we calculated the 99th percentile of the 5000 simulated LS powers. The resulting threshold, $Q_{0.99}(t_j,P_k)$, was determined separately for every time window $t_j$ and period $P_k$. Similar simulation-based significance surfaces have also been used by \citet{2023MNRAS.524.1478G}. However, a confidence level calculated for an individual time-period cell does not by itself give the probability of obtaining a fluctuation somewhere in the dynamic spectrum \citep{2016ApJ...825..110A}. We used this 99\% threshold to identify candidate groups of neighboring cells.

Then we checked the cells for which the observed power exceeded the corresponding $Q_{0.99}(t_j,P_k)$ if they could be grouped with their eight neighboring cells. Two cells were considered connected when both of them showed powers higher than the thresholds. For each connected cluster $c$, we calculated the normalized cluster mass
\begin{equation}
M_c=\sum_{(j,k)\in c}\left[\frac{P_{\rm obs}(t_j,P_k)}{Q_{0.99}(t_j,P_k)}-1\right].
\label{eq:lmc_x1_cluster_mass}
\end{equation}
The cluster mass combines both the number of connected cells and the amount by which their observed powers exceed their local 99\% thresholds. The use of a cluster statistic is related to clustering methods developed for searches for unmodelled gravitational-wave transients \citep[e.g.,][]{2002PhRvD..66j2004S,2010NJPh...12e3034S,2024ApJ...966..137A}. Here, we adapted this general approach to an irregularly sampled sliding LS PSD.

To determine whether an observed cluster was unusual, we generated a second, independent set of 5000 full-span light curves from the same null model. Each simulated light curve was processed using the same sliding windows and period grids. From each simulated dynamic PSD, we only recorded the largest cluster mass, $M_{\max}^{(m)}$. If a simulated map contained no cells above the cluster threshold, its maximum cluster mass was set to zero.
For an observed cluster with mass $M_{c,\rm obs}$, its probability was estimated as
\begin{equation}
p_{\rm cluster}=\frac{1+\sum_{m=1}^{N_{\rm cl}}\mathbb{I}\!\left(M_{\max}^{(m)}\geq M_{c,\rm obs}\right)}{N_{\rm cl}+1},
\label{eq:lmc_x1_cluster_p}
\end{equation}
where $\mathbb{I}(\cdot)$ is the indicator function, equal to one when its argument is true and zero otherwise. The sum gives the number of simulated dynamic spectra whose largest cluster mass is at least as large as that of the observed cluster.

Because the comparison uses the largest cluster from each complete simulated dynamic spectrum, $p_{\rm cluster}$ includes the possibility of obtaining such a cluster at any position within the searched time and period ranges. It is different from the probability calculated for an individual time-period cell. 
% The solid orange contours in the lower panel of Figure~\ref{fig:psd_lmc_x1} mark clusters with $p_{\rm cluster}<0.01$. We also use the dashed blue contours to mark $0.01\leq p_{\rm cluster}<0.05$, which is shown in Figure~\ref{fig:lmc_x1_other_dynamic_spectra}.

\renewcommand\thefigure{B\arabic{figure}} 
\setcounter{figure}{0} 

\section{Representative spectra and flux--temperature relation of LMC~X-1}
\label{app:lmc_x1_flux_temperature}

\begin{figure}[t!]
\centering
\includegraphics[width=1.0\columnwidth]{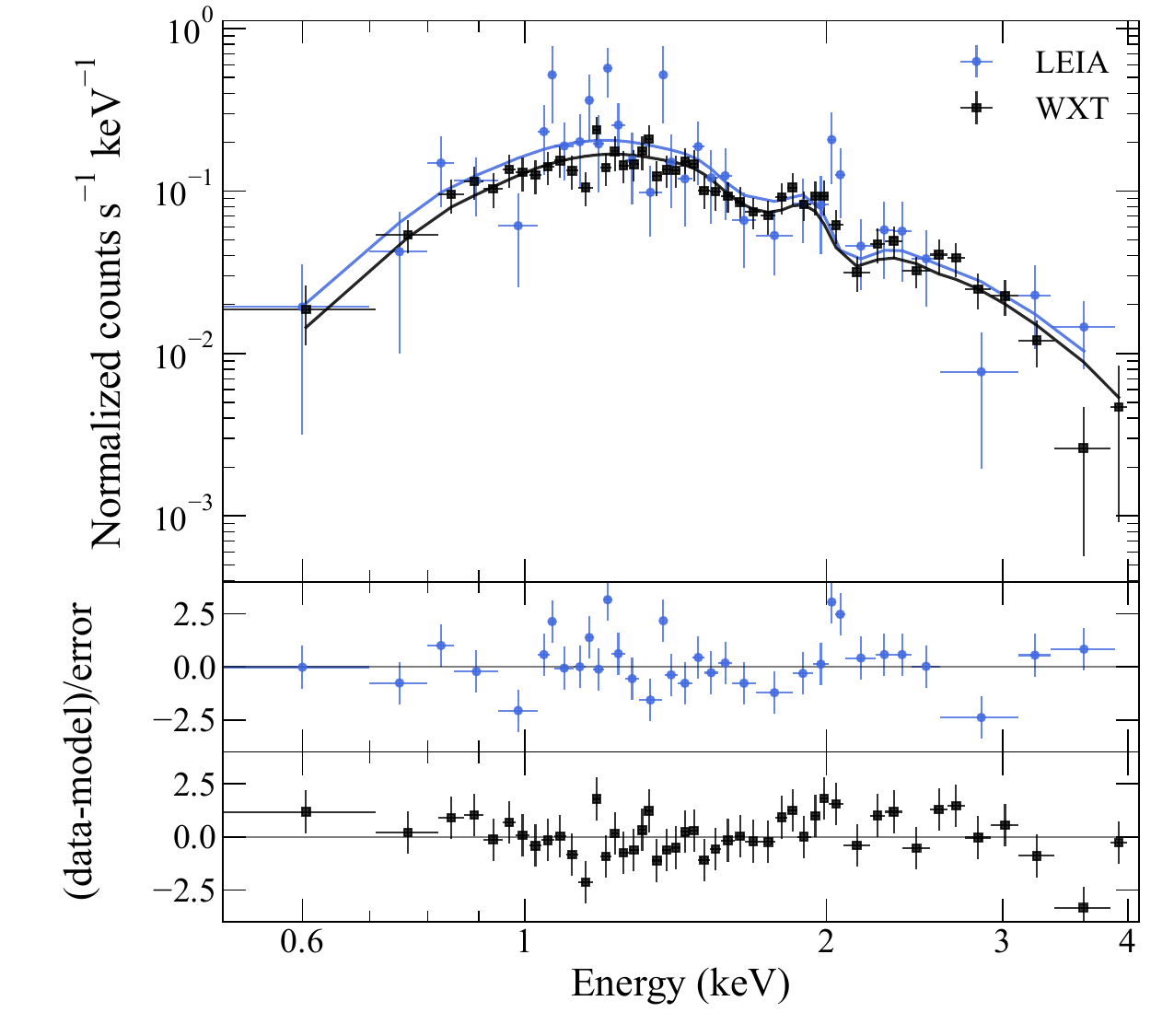}
\caption{\change{The 0.5--4.0\,keV LEIA and EP/WXT spectra of LMC~X-1 near a median flux level.}}
\label{fig:lmc_x1_spectra}
\end{figure}

\change{
Figure~\ref{fig:lmc_x1_spectra} shows representative spectra from one observation near the median flux level for each instrument. Both spectra were grouped with \texttt{ftgrouppha} and fitted with the same \texttt{tbabs*cflux*diskbb} model. The fits give $C/{\mathrm{dof}}=187.53/187$ for the LEIA data and $381.55/347$ for the EP/WXT data, respectively.
}

\begin{figure}[t!]
\centering
\includegraphics[width=1.0\columnwidth]{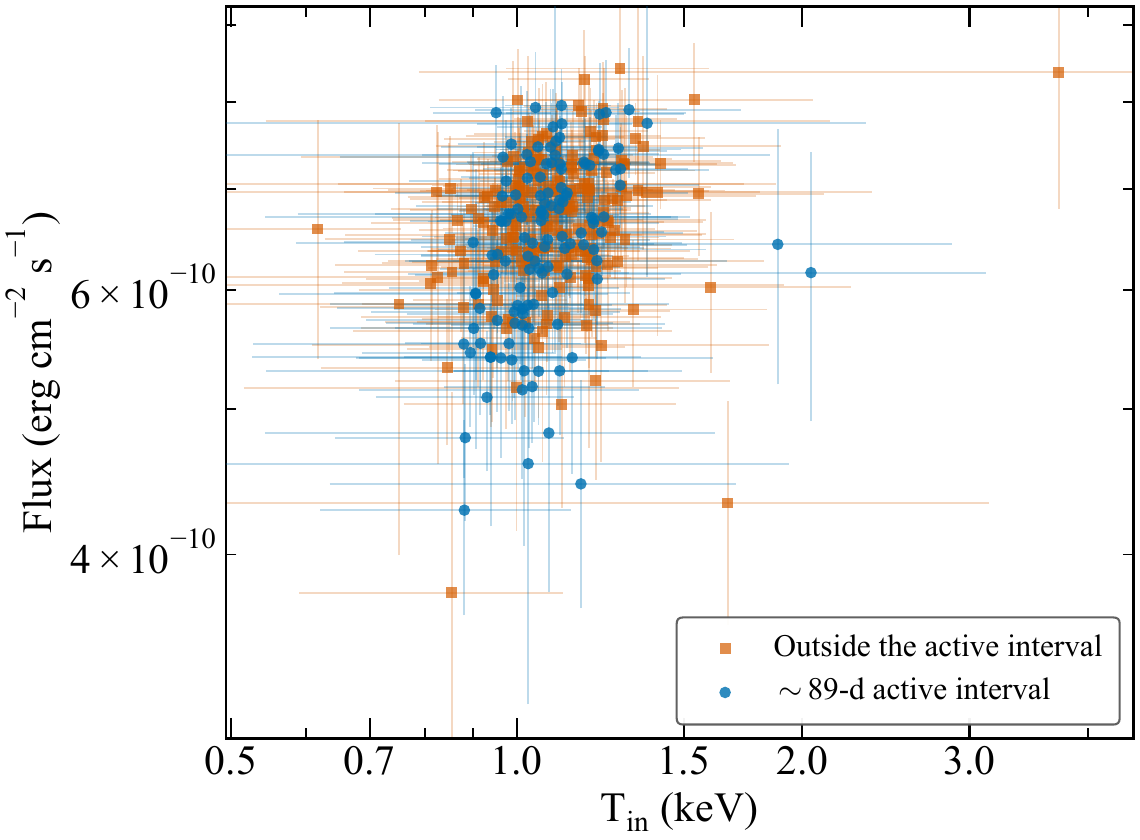}
\caption{The 0.5--4.0\,keV flux as a function of the disk temperature for LMC X-1. The data are binned with a length of 3 days. \change{Blue circles and orange squares show the data within the $\sim$89-d active interval and outside that interval, respectively.}}
\label{fig:lmc_x1_flux_tin}
\end{figure}

To illustrate the relation between the spectral parameters and flux, we binned the LEIA and EP/WXT measurements into 3-d bins \change{for both the full data set and the interval covered by the significant long-term cluster}. As shown in Figure~\ref{fig:lmc_x1_flux_tin}, the fitted \texttt{diskbb} temperature has a weak positive correlation with the absorption-corrected 0.5--4.0\,keV flux \change{over the full monitoring interval}, with a Spearman $\rho=0.34$. The modest correlation coefficient and the broad scatter show that the temperature alone does not provide a tight description of the flux changes. 
\change{Restricting the analysis to the interval where the broad $\sim$89\,d structure is detected gives a relatively higher $\rho=0.45$, while the outside interval gives $\rho=0.26$. However, the substantial scatter remains and the bootstrap confidence ranges overlap. Thus the data do not demonstrate distinct flux--temperature relations between different intervals.}

\renewcommand\thefigure{C\arabic{figure}} 
\setcounter{figure}{0} 

\section{Dynamic power spectra of LMC~X-1 \change{and LMC~X-3} from other data}
\label{app:lmc_x1_other_dynamic_spectra}

To search for counterparts of the $\sim$89\,d periodic features \change{LMC X-1} detected with LEIA and EP/WXT, we performed the same LS and sliding-window analyses on the \textit{MAXI} 2--20\,keV, \textit{Swift}/BAT 15--50\,keV, \textit{RXTE}/ASM 1.5--12\,keV, and contemporaneous OGLE $I$-band light curves. The significance was evaluated using the same method described in Section~\ref{sec:lmc_x1_results}.
The \textit{RXTE}/ASM observations cover a substantially earlier epoch and are included only as an archival comparison.

\begin{figure*}[t!]
\centering

\begin{subfigure}[t]{0.485\textwidth}
    \centering
    \includegraphics[width=\linewidth]
    {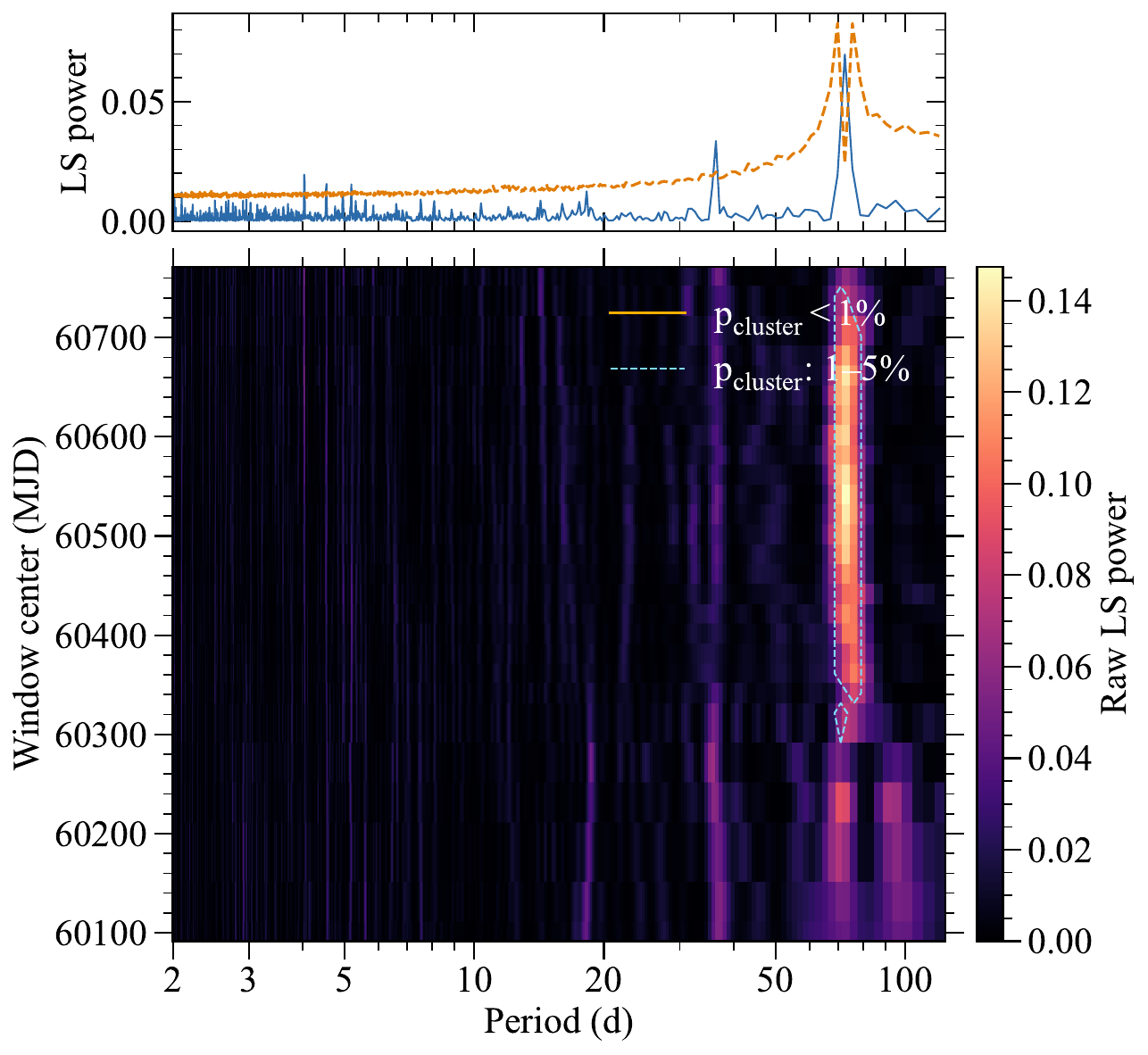}
    \caption{\textit{MAXI} 2--20\,keV}
    \label{fig:lmc_x1_dynamic_maxi}
\end{subfigure}
\hfill
\begin{subfigure}[t]{0.485\textwidth}
    \centering
    \includegraphics[width=\linewidth]
    {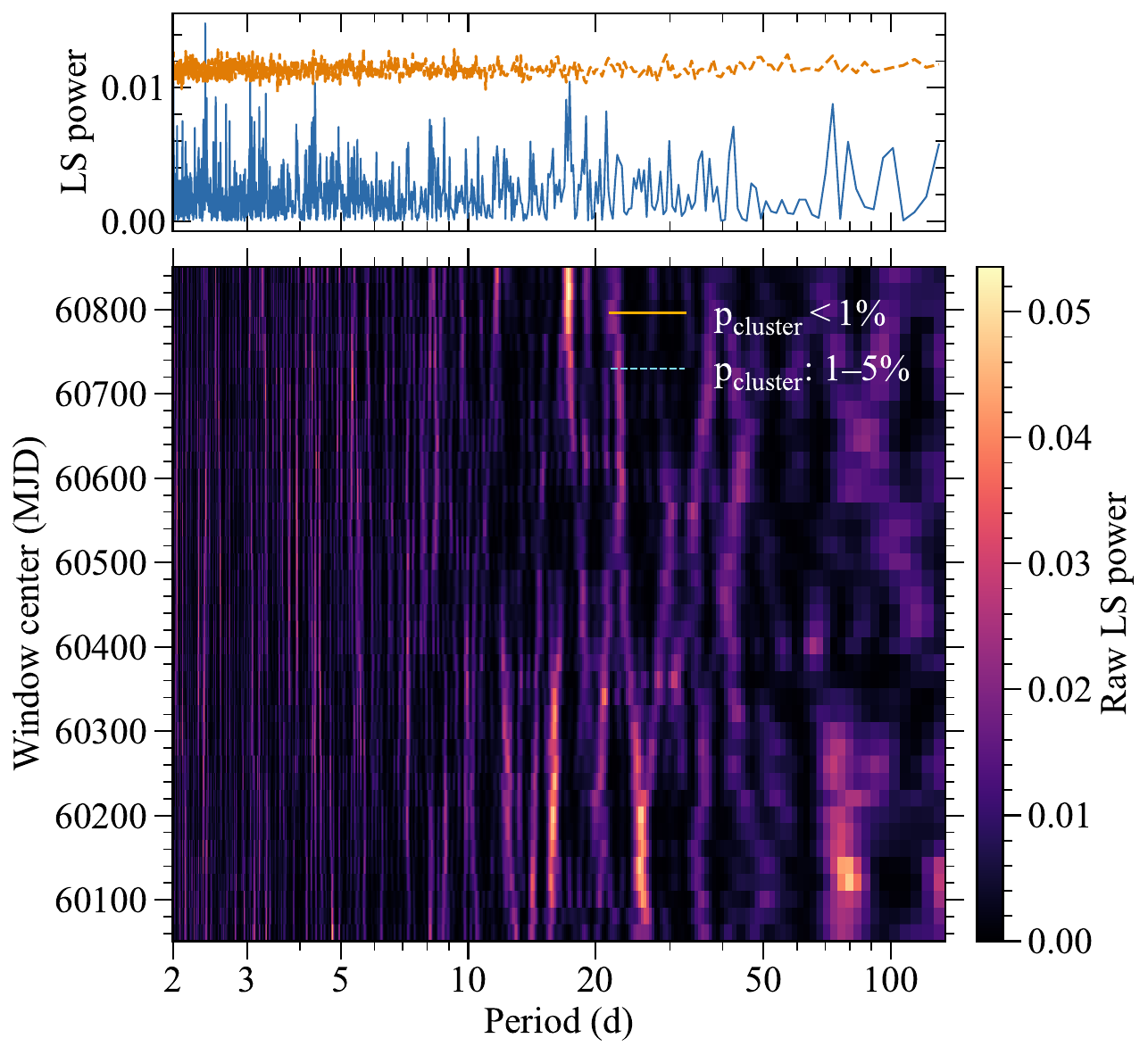}
    \caption{\textit{Swift}/BAT 15--50\,keV}
    \label{fig:lmc_x1_dynamic_bat}
\end{subfigure}

\vspace{0.6em}

\begin{subfigure}[t]{0.485\textwidth}
    \centering
    \includegraphics[width=\linewidth]
    {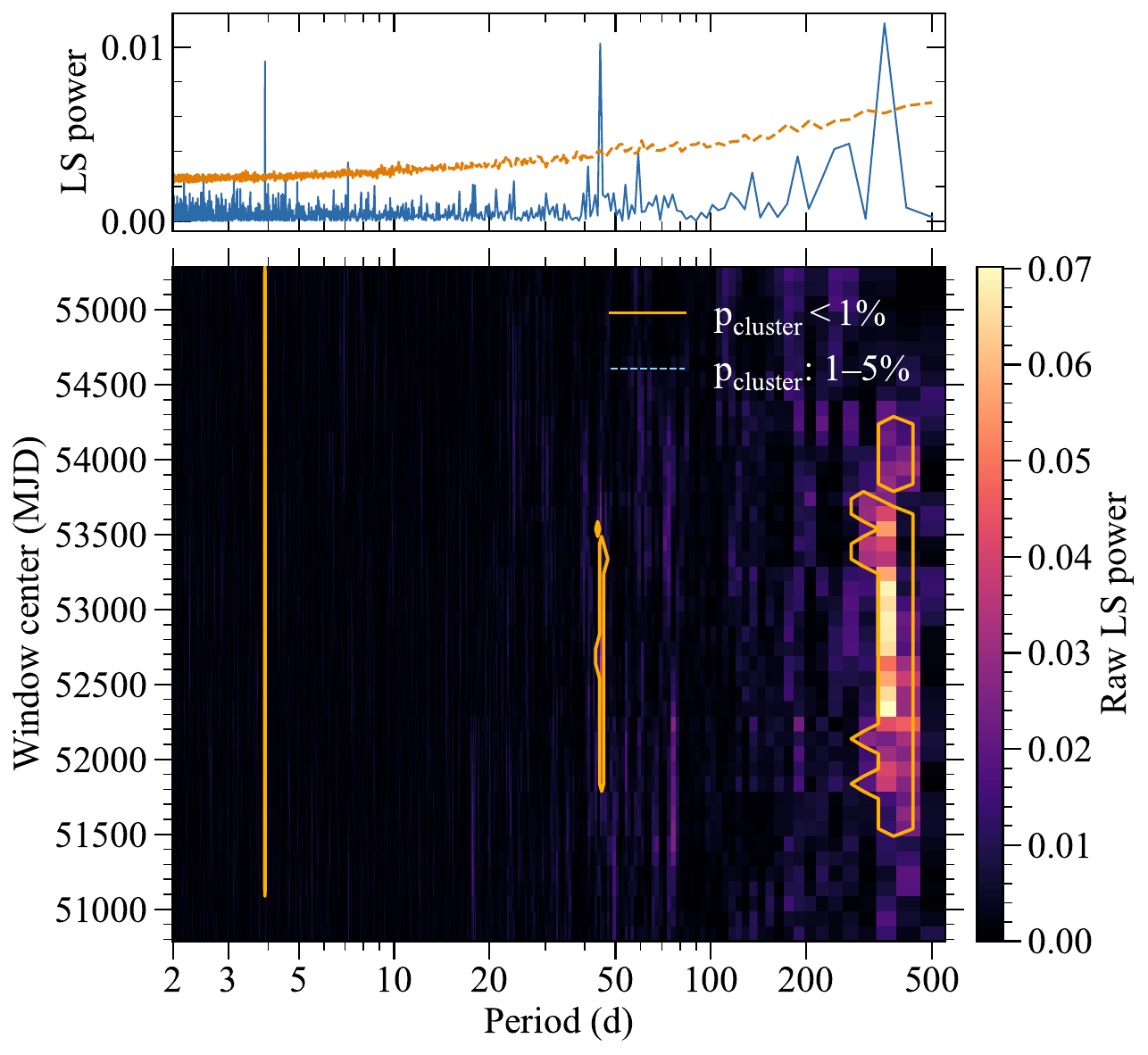}
    \caption{\textit{RXTE}/ASM 1.5--12\,keV}
    \label{fig:lmc_x1_dynamic_asm}
\end{subfigure}
\hfill
\begin{subfigure}[t]{0.485\textwidth}
    \centering
    \includegraphics[width=\linewidth]
    {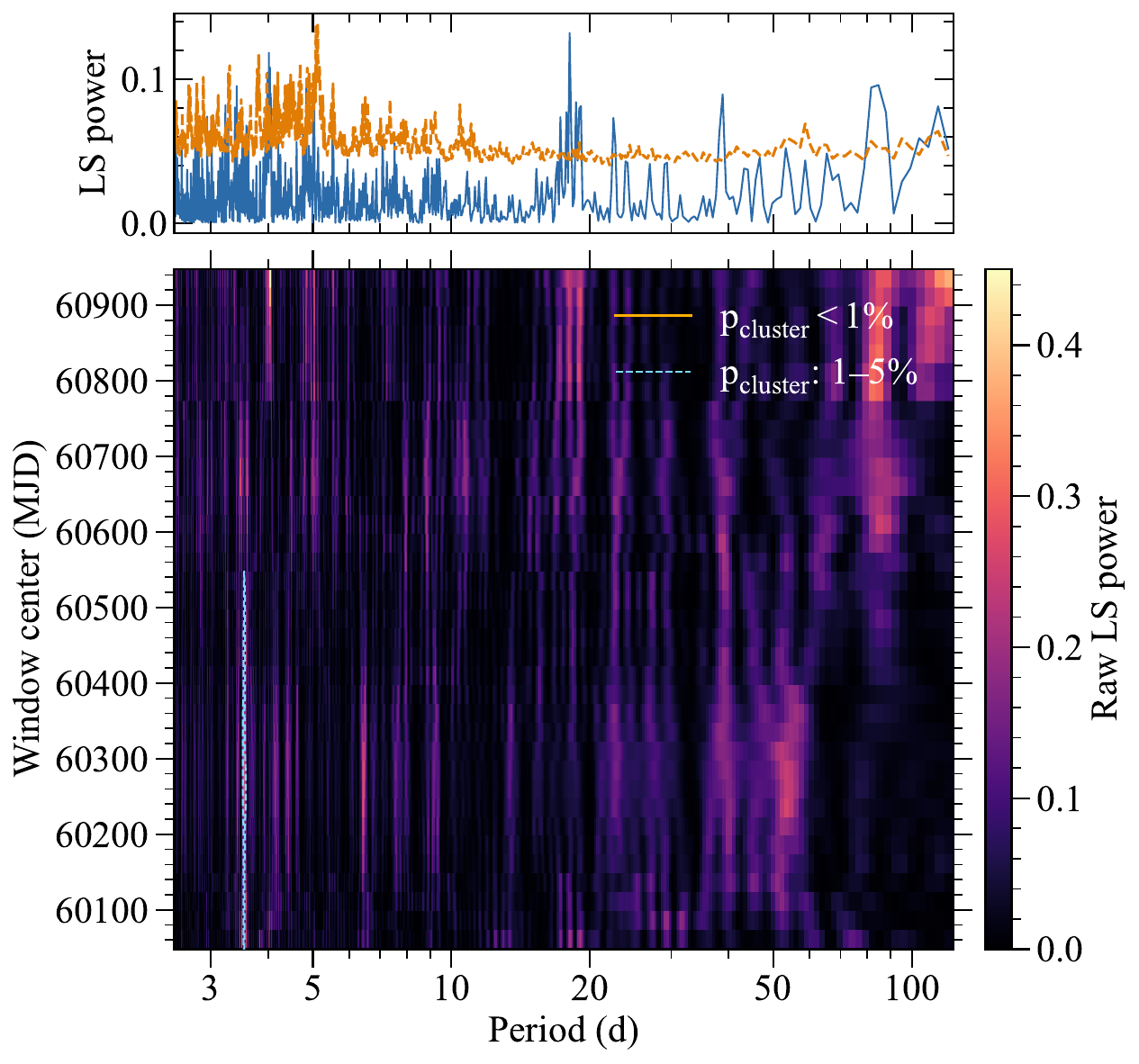}
    \caption{OGLE $I$ band}
    \label{fig:lmc_x1_dynamic_ogle}
\end{subfigure}

\caption{
Full-span and dynamic LS periodograms of LMC X-1 obtained from (a) \textit{MAXI} 2--20\,keV, (b) \textit{Swift}/BAT 15--50\,keV, (c) \textit{RXTE}/ASM 1.5--12\,keV, and (d) the contemporaneous OGLE $I$-band data. In the upper part of each panel, the solid blue curve shows the full-span LS power, while the dashed orange curve gives the 99.73\% reference level derived from 5000 simulated light curves. The lower part of each panel shows the LS power calculated in sliding time windows. Solid orange contours mark clusters with $p_{\rm cluster}<0.01$. Dashed cyan contours mark clusters with $0.01\leq p_{\rm cluster}<0.05$. These cluster probabilities were obtained using an independent set of 5000 simulations and account for the search over the complete time--period plane shown in each panel. No cluster near the $\sim$89-d candidate detected with LEIA and EP/WXT reaches $p_{\rm cluster}<0.05$ in these independent data sets.
}
\label{fig:lmc_x1_other_dynamic_spectra}
\end{figure*}

\begin{figure*}[t!]
\centering

\begin{subfigure}[t]{0.485\textwidth}
    \centering
    \includegraphics[width=\linewidth]
    {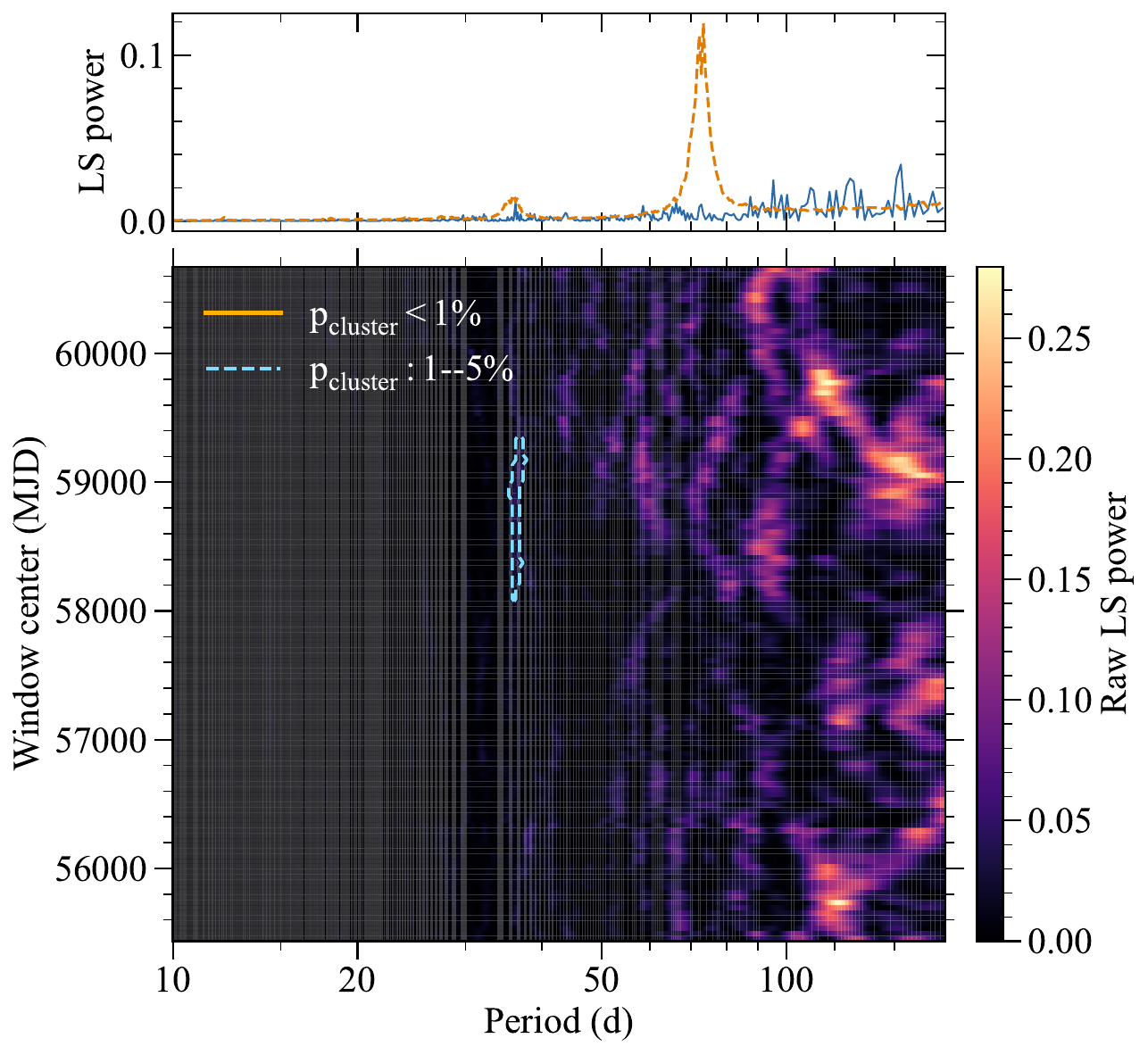}
    \caption{\textit{MAXI} 2--20\,keV}
    \label{fig:lmc_x3_dynamic_maxi}
\end{subfigure}
\hfill
\begin{subfigure}[t]{0.485\textwidth}
    \centering
    \includegraphics[width=\linewidth]
    {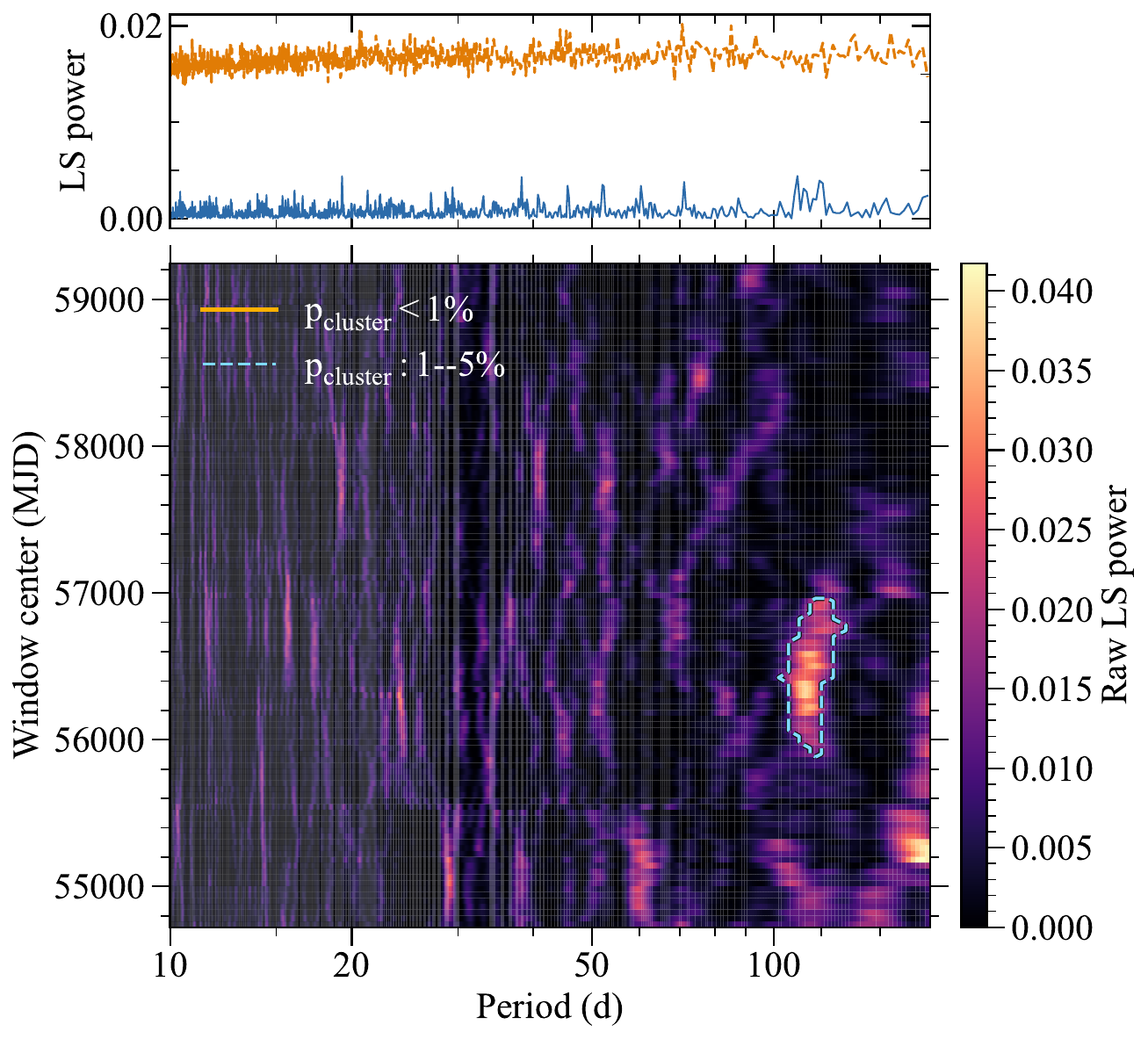}
    \caption{\textit{Swift}/BAT 15--50\,keV}
    \label{fig:lmc_x3_dynamic_bat}
\end{subfigure}

\vspace{0.6em}

\begin{subfigure}[t]{0.485\textwidth}
    \centering
    \includegraphics[width=\linewidth]
    {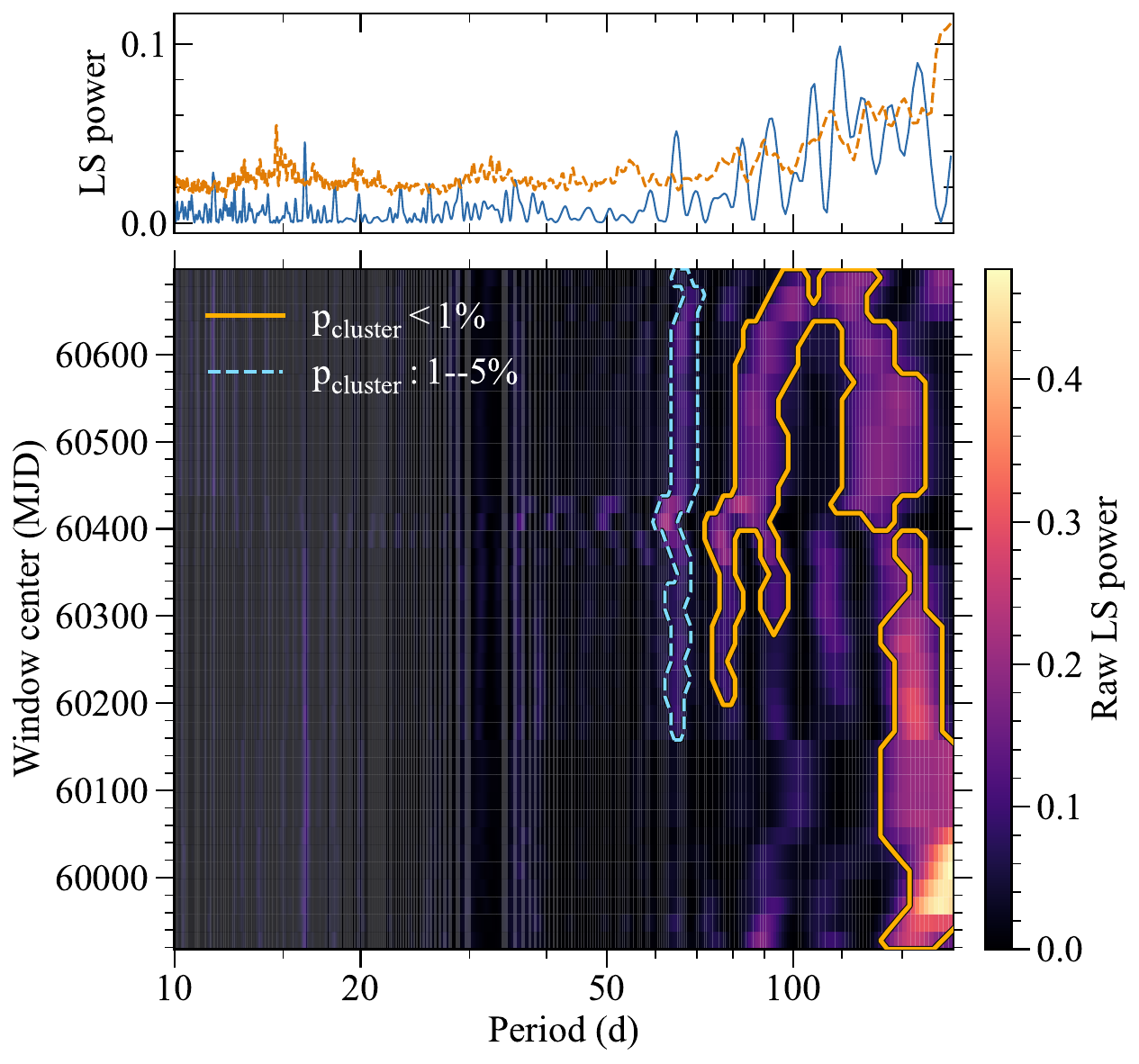}
    \caption{ATLAS $o$-band}
    \label{fig:lmc_x3_dynamic_atlas}
\end{subfigure}
\hfill
\begin{subfigure}[t]{0.485\textwidth}
    \centering
    \includegraphics[width=\linewidth]
    {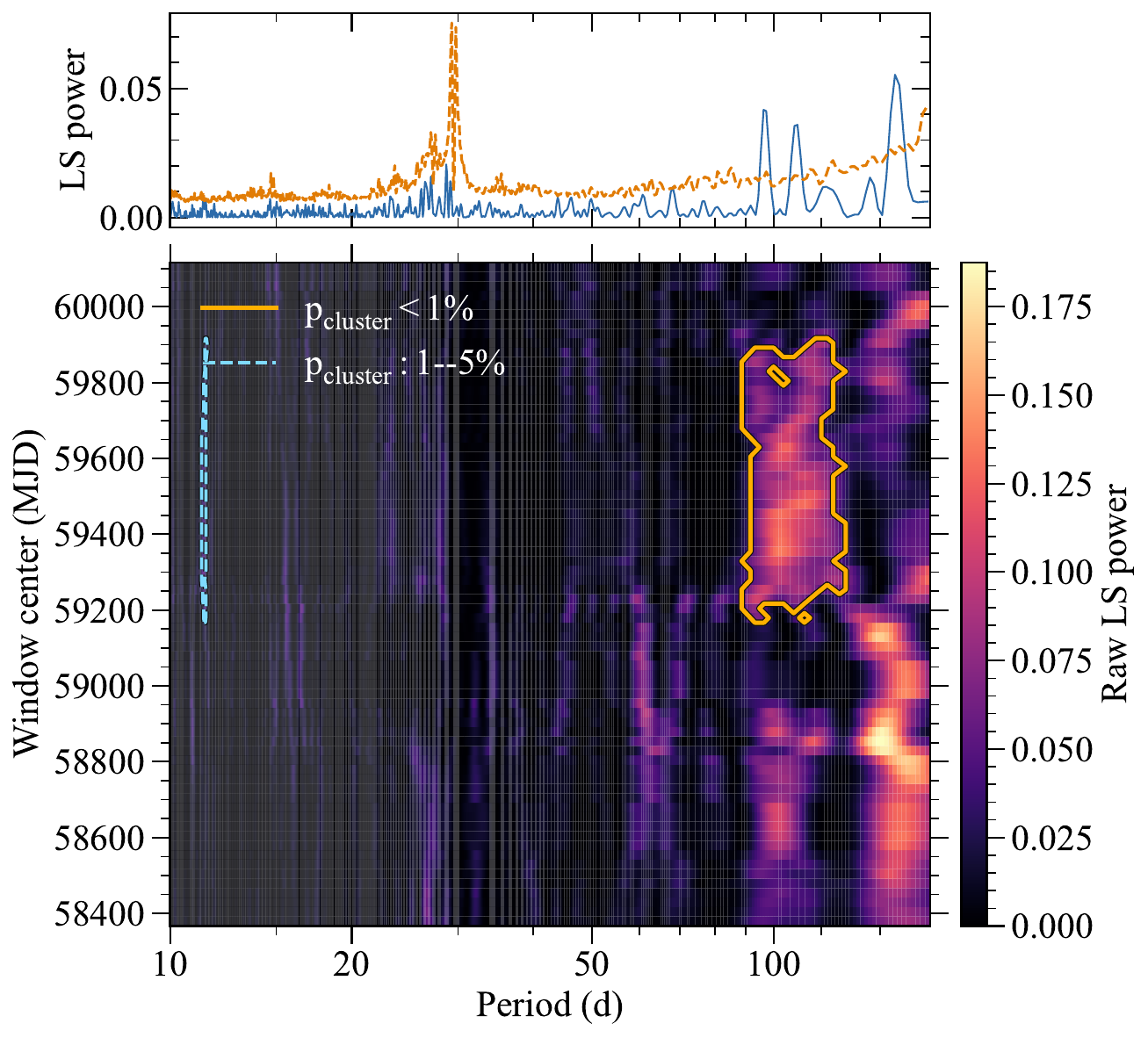}
    \caption{ASAS-SN $g$-band}
    \label{fig:lmc_x3_dynamic_asassn}
\end{subfigure}

\caption{
\change{
Full-span and dynamic LS periodograms of LMC X-3 obtained from (a) \textit{MAXI} 2--20\,keV, (b) \textit{Swift}/BAT 15--50\,keV, (c) ATLAS $o$-band, and (d) ASAS-SN $g$-band data. In the upper part of each panel, the solid blue curve shows the full-span LS power, while the dashed orange curve gives the 99.73\% reference level derived from 5000 simulated light curves. The lower part of each panel shows the LS power calculated in sliding time windows. Solid orange contours mark clusters with $p_{\rm cluster}<0.01$. Dashed cyan contours mark clusters with $0.01\leq p_{\rm cluster}<0.05$. These cluster probabilities were obtained using an independent set of 5000 simulations and account for the search over the complete time--period plane shown in each panel. Only the \textit{MAXI} data contain a marginal historical cluster at 35.5--37.5\,d, whereas \textit{Swift}/BAT, ATLAS, and ASAS-SN show no significant counterpart to the $\sim$35-d feature.
}
}
\label{fig:lmc_x3_other_dynamic_spectra}
\end{figure*}

\change{For the new candidate $\sim$35-d modulation of LMC~X-3, the \textit{MAXI} and \textit{Swift}/BAT searches do not show a significant counterpart within the LEIA and EP/WXT interval. However, \textit{MAXI} contains a marginal historical 35.5--37.5 cluster over MJD 58095--59375 with $p_{\rm cluster}=0.037$. We also checked the archival \textit{Swift}/BAT, ATLAS and ASAS-SN data, which are shown in Figure~\ref{fig:lmc_x3_other_dynamic_spectra}. No significant $\sim$35-d structure was detected in the archival optical data. 
}

\renewcommand\thefigure{D\arabic{figure}} 
\setcounter{figure}{0} 

\section{Posterior distributions of the LMC~X-3 lag model}
\label{app:lmc_x3_lag_posterior}

\begin{figure*}[ht!]
\centering
\includegraphics[width=\textwidth]{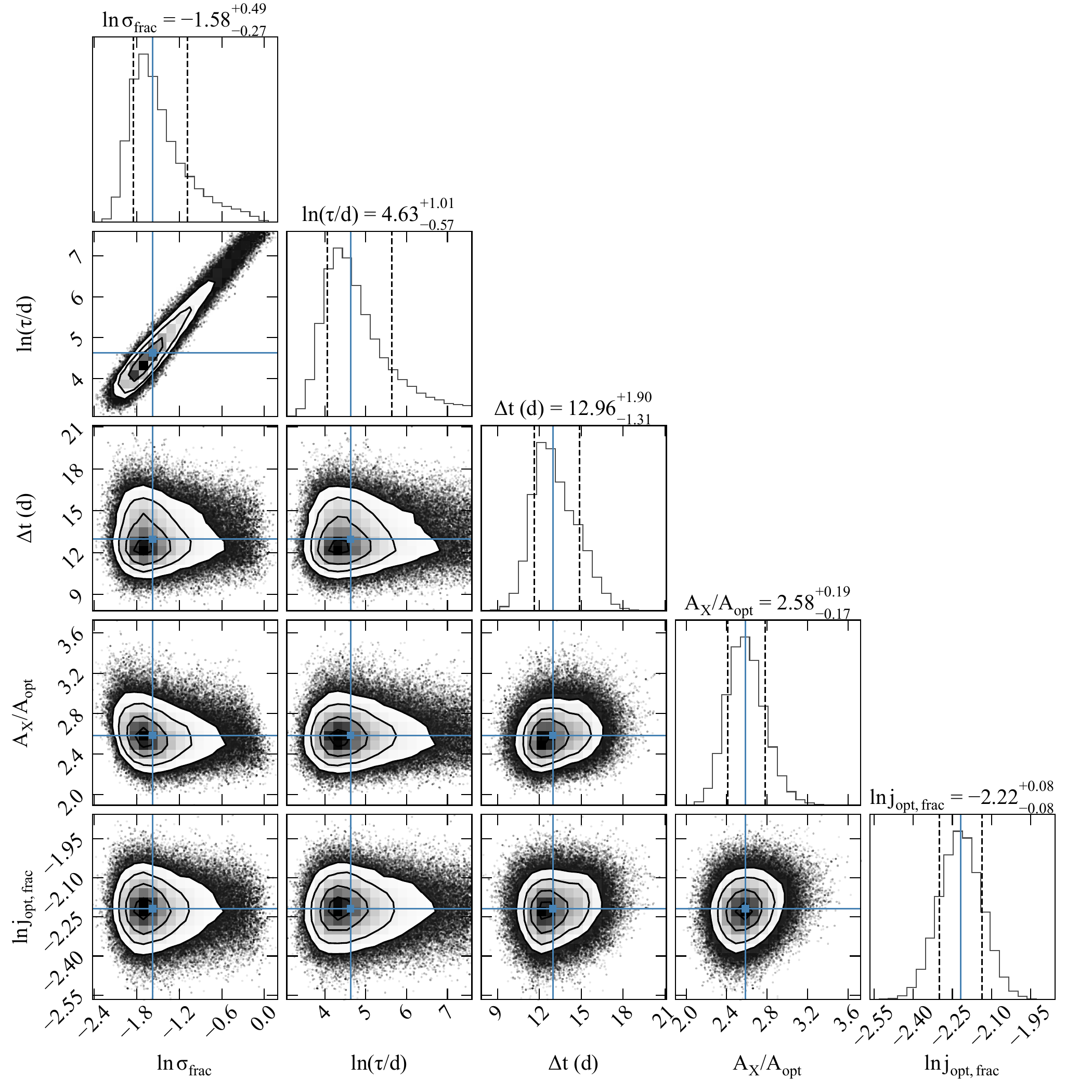}
\caption{Posterior distributions of the parameters in the LMC X-3 optical/X-ray lag model, obtained from the 3-d-binned light curves after MJD\,60500. The fitted parameters are the logarithm of the fractional DRW amplitude $\ln\sigma_{\rm frac}$, the logarithm of the DRW timescale $\ln(\tau/\mathrm{d})$, the optical-to-X-ray delay $\Delta t$, the X-ray/optical amplitude ratio $A_{\rm X}/A_{\rm opt}$, and the logarithm of the fractional optical jitter $\ln j_{\rm opt,frac}$. The diagonal panels show the marginalized posterior distributions with the median and 68\% interval.}
\label{fig:corner_lmc_x3}
\end{figure*}

Figure~\ref{fig:corner_lmc_x3} shows the posterior distributions of the five parameters in the optical/X-ray lag model. The lag posterior corresponds to the result reported in Section~\ref{sec:lmc_x3_results}, with positive lag defined as the X-ray variations following the optical variations.

% Appendices can be broken into separate sections just like in the main text.
% The only difference is that each appendix section is indexed by a letter
% (A, B, C, etc.) instead of a number.  Likewise numbered equations have
% the section letter appended.  Here is an equation as an example.
% \begin{equation}
% I = \frac{1}{1 + d_{1}^{P (1 + d_{2} )}}
% \end{equation}
% Appendix tables and figures should not be numbered like equations. Instead
% they should continue the sequence from the main article body.

% \section{Author publication charges} \label{sec:pubcharge}

% In April 2011 the traditional way of calculating author charges based on 
% the number of printed pages was changed.  The reason for the change
% was due to a recognition of the growing number of article items that could not 
% be represented in print. Now author charges are determined by a number of
% digital ``quanta''.  A single quantum is defined as 350 words, one figure, one table,
% and one digital asset.  For the latter this includes machine readable
% tables, data behind a figure, figure sets, animations, and interactive figures.  The current cost
% for the different quanta types is available at 
% \url{https://journals.aas.org/article-charges-and-copyright/#author_publication_charges}. 
% Authors may use the ApJL length calculator to get a {\tt rough} estimate of 
% the number of word and float quanta in their manuscript. The calculator 
% is located at \url{https://authortools.aas.org/ApJL/betacountwords.html}.


\begin{thebibliography}{}
\expandafter\ifx\csname natexlab\endcsname\relax\def\natexlab#1{#1}\fi
\providecommand{\url}[1]{\href{#1}{#1}}
\providecommand{\dodoi}[1]{doi:~\href{http://doi.org/#1}{\nolinkurl{#1}}}
\providecommand{\doeprint}[1]{\href{http://ascl.net/#1}{\nolinkurl{http://ascl.net/#1}}}
\providecommand{\doarXiv}[1]{\href{https://arxiv.org/abs/#1}{\nolinkurl{https://arxiv.org/abs/#1}}}

% type= article
\bibitem[{R. {Abbott} {et~al.}(2024){Abbott}, {Abe}, {Acernese}, {Ackley},
  {Adhikari}, {Adhikari}, {Adkins}, {Adya}, {Affeldt}, {Agarwal}, {Agathos},
  {Agatsuma}, {Aggarwal}, {Aguiar}, {Aiello}, {Ain}, {Ajith}, {Akutsu},
  {Albanesi}, {Alfaidi}, {Allocca}, {Altin}, {Amato}, {Anand}, {Anand},
  {Ananyeva}, {Anderson}, {Anderson}, {Ando}, {Andrade}, {Andres},
  {Andr{\'e}s-Carcasona}, {Andri{\'c}}, {Angelova}, {Ansoldi}, {Antelis},
  {Antier}, {Apostolatos}, {Appavuravther}, {Appert}, {Apple}, {Arai}, {Araya},
  {Araya}, {Areeda}, {Ar{\`e}ne}, {Aritomi}, {Arnaud}, {Arogeti}, {Aronson},
  {Asada}, {Asali}, {Ashton}, {Aso}, {Assiduo}, {Assis de Souza Melo}, {Aston},
  {Astone}, {Aubin}, {Aultoneal}, {Austin}, {Babak}, {Badaracco}, {Bader},
  {Badger}, {Bae}, {Bae}, {Baer}, {Bagnasco}, {Bai}, {Baird}, {Bajpai}, {Baka},
  {Ball}, {Ballardin}, {Ballmer}, {Balsamo}, {Baltus}, {Banagiri}, {Banerjee},
  {Bankar}, {Barayoga}, {Barbieri}, {Barish}, {Barker}, {Barneo}, {Barone},
  {Barr}, {Barsotti}, {Barsuglia}, {Barta}, {Bartlett}, {Barton}, {Bartos},
  {Basak}, {Bassiri}, {Basti}, {Bawaj}, {Bayley}, {Bazzan}, {Becher},
  {B{\'e}csy}, {Bedakihale}, {Beirnaert}, {Bejger}, {Belahcene}, {Benedetto},
  {Beniwal}, {Benjamin}, {Bennett}, {Bentley}, {Benyaala}, {Bera}, {Berbel},
  {Bergamin}, {Berger}, {Bernuzzi}, {Bersanetti}, {Bertolini}, {Betzwieser},
  {Beveridge}, {Bhandare}, {Bhandari}, {Bhardwaj}, {Bhatt}, {Bhattacharjee},
  {Bhaumik}, {Bianchi}, {Bilenko}, {Billingsley}, {Bini}, {Birney},
  {Birnholtz}, {Biscans}, {Bischi}, {Biscoveanu}, {Bisht}, {Biswas}, {Bitossi},
  {Bizouard}, {Blackburn}, {Blair}, {Blair}, {Blair}, {Bobba}, {Bode},
  {Bo{\"e}r}, {Bogaert}, {Boldrini}, {Bolingbroke}, {Bonavena}, {Bondu},
  {Bonilla}, {Bonnand}, {Booker}, {Boom}, {Bork}, {Boschi}, {Bose}, {Bose},
  {Bossilkov}, {Boudart}, {Bouffanais}, {Bozzi}, {Bradaschia}, {Brady},
  {Bramley}, {Branch}, {Branchesi}, {Brau}, {Breschi}, {Briant}, {Briggs},
  {Brillet}, {Brinkmann}, {Brockill}, {Brooks}, {Brooks}, {Brown}, {Brunett},
  {Bruno}, {Bruntz}, {Bryant}, {Bucci}, {Bulik}, {Bulten}, {Buonanno},
  {Burtnyk}, {Buscicchio}, {Buskulic}, {Buy}, {Byer}, {Cabourn Davies},
  {Cabras}, {Cabrita}, {Cadonati}, {Caesar}, {Cagnoli}, {Cahillane}, \&
  {Calder{\'o}n Bustillo}}]{2024ApJ...966..137A}
{Abbott}, R., {Abe}, H., {Acernese}, F., {et~al.} 2024, \bibinfo{title}{{Search
  for Gravitational-wave Transients Associated with Magnetar Bursts in Advanced
  LIGO and Advanced Virgo Data from the Third Observing Run},} \apj, 966, 137,
  \dodoi{10.3847/1538-4357/ad27d3}

% type= article
\bibitem[{E. {Ambrosi} {et~al.}(2022){Ambrosi}, {D'A{\`\i}}, {Del Santo},
  {Segreto}, {Ferrigno}, {Amato}, \& {Cusumano}}]{2022MNRAS.512.3422A}
{Ambrosi}, E., {D'A{\`\i}}, A., {Del Santo}, M., {et~al.} 2022,
  \bibinfo{title}{{Disc precession to explain the superorbital modulation of
  LMC X-4: results from the Swift monitoring campaign},} \mnras, 512, 3422,
  \dodoi{10.1093/mnras/stac450}

% type= article
\bibitem[{V. {Antoniou} \& A. {Zezas}(2016){Antoniou} \&
  {Zezas}}]{2016MNRAS.459..528A}
{Antoniou}, V., \& {Zezas}, A. 2016, \bibinfo{title}{{Star formation history
  and X-ray binary populations: the case of the Large Magellanic Cloud},}
  \mnras, 459, 528, \dodoi{10.1093/mnras/stw167}

% type= inproceedings
\bibitem[{K.~A. {Arnaud}(1996){Arnaud}}]{1996ASPC..101...17A}
{Arnaud}, K.~A. 1996, \bibinfo{title}{{XSPEC: The First Ten Years},} in
  Astronomical Society of the Pacific Conference Series, Vol. 101, Astronomical
  Data Analysis Software and Systems V, ed. G.~H. {Jacoby} \& J.~{Barnes}, 17

% type= article
\bibitem[{ {Astropy Collaboration} {et~al.}(2013){Astropy Collaboration},
  {Robitaille}, {Tollerud}, {Greenfield}, {Droettboom}, {Bray}, {Aldcroft},
  {Davis}, {Ginsburg}, {Price-Whelan}, {Kerzendorf}, {Conley}, {Crighton},
  {Barbary}, {Muna}, {Ferguson}, {Grollier}, {Parikh}, {Nair}, {Unther},
  {Deil}, {Woillez}, {Conseil}, {Kramer}, {Turner}, {Singer}, {Fox}, {Weaver},
  {Zabalza}, {Edwards}, {Azalee Bostroem}, {Burke}, {Casey}, {Crawford},
  {Dencheva}, {Ely}, {Jenness}, {Labrie}, {Lim}, {Pierfederici}, {Pontzen},
  {Ptak}, {Refsdal}, {Servillat}, \& {Streicher}}]{2013A&A...558A..33A}
{Astropy Collaboration}, {Robitaille}, T.~P., {Tollerud}, E.~J., {et~al.} 2013,
  \bibinfo{title}{{Astropy: A community Python package for astronomy},} \aap,
  558, A33, \dodoi{10.1051/0004-6361/201322068}

% type= article
\bibitem[{ {Astropy Collaboration} {et~al.}(2018){Astropy Collaboration},
  {Price-Whelan}, {Sip{\H{o}}cz}, {G{\"u}nther}, {Lim}, {Crawford}, {Conseil},
  {Shupe}, {Craig}, {Dencheva}, {Ginsburg}, {VanderPlas}, {Bradley},
  {P{\'e}rez-Su{\'a}rez}, {de Val-Borro}, {Aldcroft}, {Cruz}, {Robitaille},
  {Tollerud}, {Ardelean}, {Babej}, {Bach}, {Bachetti}, {Bakanov}, {Bamford},
  {Barentsen}, {Barmby}, {Baumbach}, {Berry}, {Biscani}, {Boquien}, {Bostroem},
  {Bouma}, {Brammer}, {Bray}, {Breytenbach}, {Buddelmeijer}, {Burke},
  {Calderone}, {Cano Rodr{\'\i}guez}, {Cara}, {Cardoso}, {Cheedella}, {Copin},
  {Corrales}, {Crichton}, {D'Avella}, {Deil}, {Depagne}, {Dietrich}, {Donath},
  {Droettboom}, {Earl}, {Erben}, {Fabbro}, {Ferreira}, {Finethy}, {Fox},
  {Garrison}, {Gibbons}, {Goldstein}, {Gommers}, {Greco}, {Greenfield},
  {Groener}, {Grollier}, {Hagen}, {Hirst}, {Homeier}, {Horton}, {Hosseinzadeh},
  {Hu}, {Hunkeler}, {Ivezi{\'c}}, {Jain}, {Jenness}, {Kanarek}, {Kendrew},
  {Kern}, {Kerzendorf}, {Khvalko}, {King}, {Kirkby}, {Kulkarni}, {Kumar},
  {Lee}, {Lenz}, {Littlefair}, {Ma}, {Macleod}, {Mastropietro}, {McCully},
  {Montagnac}, {Morris}, {Mueller}, {Mumford}, {Muna}, {Murphy}, {Nelson},
  {Nguyen}, {Ninan}, {N{\"o}the}, {Ogaz}, {Oh}, {Parejko}, {Parley}, {Pascual},
  {Patil}, {Patil}, {Plunkett}, {Prochaska}, {Rastogi}, {Reddy Janga},
  {Sabater}, {Sakurikar}, {Seifert}, {Sherbert}, {Sherwood-Taylor}, {Shih},
  {Sick}, {Silbiger}, {Singanamalla}, {Singer}, {Sladen}, {Sooley},
  {Sornarajah}, {Streicher}, {Teuben}, {Thomas}, {Tremblay}, {Turner},
  {Terr{\'o}n}, {van Kerkwijk}, {de la Vega}, {Watkins}, {Weaver}, {Whitmore},
  {Woillez}, {Zabalza}, \& {Astropy Contributors}}]{2018AJ....156..123A}
{Astropy Collaboration}, {Price-Whelan}, A.~M., {Sip{\H{o}}cz}, B.~M., {et~al.}
  2018, \bibinfo{title}{{The Astropy Project: Building an Open-science Project
  and Status of the v2.0 Core Package},} \aj, 156, 123,
  \dodoi{10.3847/1538-3881/aabc4f}

% type= article
\bibitem[{ {Astropy Collaboration} {et~al.}(2022){Astropy Collaboration},
  {Price-Whelan}, {Lim}, {Earl}, {Starkman}, {Bradley}, {Shupe}, {Patil},
  {Corrales}, {Brasseur}, {N{\"o}the}, {Donath}, {Tollerud}, {Morris},
  {Ginsburg}, {Vaher}, {Weaver}, {Tocknell}, {Jamieson}, {van Kerkwijk},
  {Robitaille}, {Merry}, {Bachetti}, {G{\"u}nther}, {Aldcroft},
  {Alvarado-Montes}, {Archibald}, {B{\'o}di}, {Bapat}, {Barentsen},
  {Baz{\'a}n}, {Biswas}, {Boquien}, {Burke}, {Cara}, {Cara}, {Conroy},
  {Conseil}, {Craig}, {Cross}, {Cruz}, {D'Eugenio}, {Dencheva}, {Devillepoix},
  {Dietrich}, {Eigenbrot}, {Erben}, {Ferreira}, {Foreman-Mackey}, {Fox},
  {Freij}, {Garg}, {Geda}, {Glattly}, {Gondhalekar}, {Gordon}, {Grant},
  {Greenfield}, {Groener}, {Guest}, {Gurovich}, {Handberg}, {Hart},
  {Hatfield-Dodds}, {Homeier}, {Hosseinzadeh}, {Jenness}, {Jones}, {Joseph},
  {Kalmbach}, {Karamehmetoglu}, {Ka{\l}uszy{\'n}ski}, {Kelley}, {Kern},
  {Kerzendorf}, {Koch}, {Kulumani}, {Lee}, {Ly}, {Ma}, {MacBride}, {Maljaars},
  {Muna}, {Murphy}, {Norman}, {O'Steen}, {Oman}, {Pacifici}, {Pascual},
  {Pascual-Granado}, {Patil}, {Perren}, {Pickering}, {Rastogi}, {Roulston},
  {Ryan}, {Rykoff}, {Sabater}, {Sakurikar}, {Salgado}, {Sanghi}, {Saunders},
  {Savchenko}, {Schwardt}, {Seifert-Eckert}, {Shih}, {Jain}, {Shukla}, {Sick},
  {Simpson}, {Singanamalla}, {Singer}, {Singhal}, {Sinha}, {Sip{\H{o}}cz},
  {Spitler}, {Stansby}, {Streicher}, {{\v{S}}umak}, {Swinbank}, {Taranu},
  {Tewary}, {Tremblay}, {de Val-Borro}, {Van Kooten}, {Vasovi{\'c}}, {Verma},
  {de Miranda Cardoso}, {Williams}, {Wilson}, {Winkel}, {Wood-Vasey}, {Xue},
  {Yoachim}, {Zhang}, {Zonca}, \& {Astropy Project
  Contributors}}]{2022ApJ...935..167A}
{Astropy Collaboration}, {Price-Whelan}, A.~M., {Lim}, P.~L., {et~al.} 2022,
  \bibinfo{title}{{The Astropy Project: Sustaining and Growing a
  Community-oriented Open-source Project and the Latest Major Release (v5.0) of
  the Core Package},} \apj, 935, 167, \dodoi{10.3847/1538-4357/ac7c74}

% type= article
\bibitem[{F. {Auch{\`e}re} {et~al.}(2016){Auch{\`e}re}, {Froment},
  {Bocchialini}, {Buchlin}, \& {Solomon}}]{2016ApJ...825..110A}
{Auch{\`e}re}, F., {Froment}, C., {Bocchialini}, K., {Buchlin}, E., \&
  {Solomon}, J. 2016, \bibinfo{title}{{On the Fourier and Wavelet Analysis of
  Coronal Time Series},} \apj, 825, 110, \dodoi{10.3847/0004-637X/825/2/110}

% type= article
\bibitem[{T. {Belloni} {et~al.}(2002){Belloni}, {Psaltis}, \& {van der
  Klis}}]{2002ApJ...572..392B}
{Belloni}, T., {Psaltis}, D., \& {van der Klis}, M. 2002, \bibinfo{title}{{A
  Unified Description of the Timing Features of Accreting X-Ray Binaries},}
  \apj, 572, 392, \dodoi{10.1086/340290}

% type= article
\bibitem[{T.~M. {Belloni} \& L. {Stella}(2014){Belloni} \&
  {Stella}}]{2014SSRv..183...43B}
{Belloni}, T.~M., \& {Stella}, L. 2014, \bibinfo{title}{{Fast Variability from
  Black-Hole Binaries},} \ssr, 183, 43, \dodoi{10.1007/s11214-014-0076-0}

% type= article
\bibitem[{C. {Brocksopp} {et~al.}(2001){Brocksopp}, {Groot}, \&
  {Wilms}}]{2001MNRAS.328..139B}
{Brocksopp}, C., {Groot}, P.~J., \& {Wilms}, J. 2001, \bibinfo{title}{{The
  optical long `period' of LMC X-3},} \mnras, 328, 139,
  \dodoi{10.1046/j.1365-8711.2001.04849.x}

% type= article
\bibitem[{M.~C. {Brumback} {et~al.}(2020){Brumback}, {Hickox}, {F{\"u}rst},
  {Pottschmidt}, {Tomsick}, \& {Wilms}}]{2020ApJ...888..125B}
{Brumback}, M.~C., {Hickox}, R.~C., {F{\"u}rst}, F.~S., {et~al.} 2020,
  \bibinfo{title}{{Modeling the Precession of the Warped Inner Accretion Disk
  in the Pulsars LMC X-4 and SMC X-1 with NuSTAR and XMM-Newton},} \apj, 888,
  125, \dodoi{10.3847/1538-4357/ab5b04}

% type= incollection
\bibitem[{J. {Buchner} \& P. {Boorman}(2023){Buchner} \&
  {Boorman}}]{2023hxga.book..150B}
{Buchner}, J., \& {Boorman}, P. 2023, \bibinfo{title}{{Statistical Aspects of
  X-ray Spectral Analysis},} in Handbook of X-ray and Gamma-ray Astrophysics,
  150, \dodoi{10.1007/978-981-16-4544-0_175-1}

% type= article
\bibitem[{H. {Cheng} {et~al.}(2024){Cheng}, {Ling}, {Zhang}, {Sun}, {Sun},
  {Liu}, {Dai}, {Jia}, {Pan}, {Wang}, {Zhao}, {Chen}, {Cheng}, {Fu}, {Han},
  {Li}, {Li}, {Ma}, {Xue}, {Yan}, {Zhang}, {Wang}, {Yang}, {Zhao}, \&
  {Yuan}}]{2024ChengLEIAgroundcalib}
{Cheng}, H., {Ling}, Z., {Zhang}, C., {et~al.} 2024, \bibinfo{title}{{Ground
  calibration result of the Lobster Eye Imager for Astronomy},} Experimental
  Astronomy, 57, 10, \dodoi{10.1007/s10686-024-09932-0}

% type= article
\bibitem[{H. {Cheng} {et~al.}(2025){Cheng}, {Zhang}, {Ling}, {Sun}, {Sun},
  {Liu}, {Dai}, {Jia}, {Pan}, {Wang}, {Zhao}, {Chen}, {Cheng}, {Fu}, {Han},
  {Li}, {Li}, {Ma}, {Xue}, {Yan}, {Zhang}, {Wang}, {Yang}, {Zhao}, {Li}, {Jin},
  \& {Yuan}}]{2025ChengWXTgroundcalib}
{Cheng}, H., {Zhang}, C., {Ling}, Z., {et~al.} 2025, \bibinfo{title}{{Ground
  calibration result of the wide-field X-ray telescope (WXT) onboard the
  Einstein probe},} Experimental Astronomy, 60, 15,
  \dodoi{10.1007/s10686-025-10025-9}

% type= article
\bibitem[{H. {Cheng} {et~al.}(2026{\natexlab{a}}){Cheng}, {Pan}, {Liu}, {Hu},
  {Yang}, {Zhao}, {Ling}, {Chen}, {Sun}, {Li}, {Jin}, {Wang}, {Yang}, {Liu},
  {Zhang}, {Zhang}, \& {Yuan}}]{2026ChengWXTinorbitcalib}
{Cheng}, H., {Pan}, H.-W., {Liu}, Y., {et~al.} 2026{\natexlab{a}},
  \bibinfo{title}{{In-flight calibration of the Wide-field X-ray Telescope on
  board the Einstein Probe},} arXiv e-prints, arXiv:2606.28101,
  \dodoi{10.48550/arXiv.2606.28101}

% type= article
\bibitem[{H. {Cheng} {et~al.}(2026{\natexlab{b}}){Cheng}, {Pan}, {Liu}, {Hu},
  {Yang}, {Zhao}, {Ling}, {Liu}, {Chen}, {Sun}, {Li}, {Jin}, {Zhang}, {Zhang},
  \& {Yuan}}]{2026ChengLEIAinorbitcalib}
{Cheng}, H., {Pan}, H.-W., {Liu}, Y., {et~al.} 2026{\natexlab{b}},
  \bibinfo{title}{{In-flight calibration of the Lobster Eye Imager for
  Astronomy},} \aap, 710, A208, \dodoi{10.1051/0004-6361/202556050}

% type= article
\bibitem[{H. {Cheng} {et~al.}(2026{\natexlab{c}}){Cheng}, {Pan}, {Liu}, {Zhao},
  {Wang}, {Liu}, {Zhang}, {Ling}, \& {Yuan}}]{2026ChengCALDB}
{Cheng}, H., {Pan}, H.-W., {Liu}, Y., {et~al.} 2026{\natexlab{c}},
  \bibinfo{title}{{Calibration database design for the wide-field X-ray
  telescope on board the Einstein Probe},} arXiv e-prints, arXiv:2607.17312,
  \dodoi{10.48550/arXiv.2607.17312}

% type= article
\bibitem[{Y. {Chou}(2026){Chou}}]{2026ApJ..1000...23C}
{Chou}, Y. 2026, \bibinfo{title}{{Superorbital Phase Evolution and a
  Soft─Hard X-Ray Phase Shift in LMC X-4},} \apj, 1000, 23,
  \dodoi{10.3847/1538-4357/ae4691}

% type= article
\bibitem[{R.~H.~D. {Corbet} \& H.~A. {Krimm}(2013){Corbet} \&
  {Krimm}}]{2013ApJ...778...45C}
{Corbet}, R. H.~D., \& {Krimm}, H.~A. 2013, \bibinfo{title}{{Superorbital
  Periodic Modulation in Wind-accretion High-mass X-Ray Binaries from Swift
  Burst Alert Telescope Observations},} \apj, 778, 45,
  \dodoi{10.1088/0004-637X/778/1/45}

% type= article
\bibitem[{A.~P. {Cowley} {et~al.}(1983){Cowley}, {Crampton}, {Hutchings},
  {Remillard}, \& {Penfold}}]{1983ApJ...272..118C}
{Cowley}, A.~P., {Crampton}, D., {Hutchings}, J.~B., {Remillard}, R., \&
  {Penfold}, J.~E. 1983, \bibinfo{title}{{Discovery of a massive unseen star in
  LMC X-3.},} \apj, 272, 118, \dodoi{10.1086/161267}

% type= article
\bibitem[{A.~P. {Cowley} {et~al.}(1991){Cowley}, {Schmidtke}, {Ebisawa},
  {Makino}, {Remillard}, {Crampton}, {Hutchings}, {Kitamoto}, \&
  {Treves}}]{1991ApJ...381..526C}
{Cowley}, A.~P., {Schmidtke}, P.~C., {Ebisawa}, K., {et~al.} 1991,
  \bibinfo{title}{{Discovery of a Long-Term Periodic Variation in LMC X-3},}
  \apj, 381, 526, \dodoi{10.1086/170676}

% type= article
\bibitem[{J.~M. {Dickey} \& F.~J. {Lockman}(1990){Dickey} \&
  {Lockman}}]{1990ARA&A..28..215D}
{Dickey}, J.~M., \& {Lockman}, F.~J. 1990, \bibinfo{title}{{H I in the
  galaxy.},} \araa, 28, 215, \dodoi{10.1146/annurev.aa.28.090190.001243}

% type= incollection
\bibitem[{L. {Ducci} \& C. {Malacaria}(2023){Ducci} \&
  {Malacaria}}]{2023hxga.book..148D}
{Ducci}, L., \& {Malacaria}, C. 2023, \bibinfo{title}{{Modeling and Simulating
  X-ray Spectra},} in Handbook of X-ray and Gamma-ray Astrophysics, 148,
  \dodoi{10.1007/978-981-16-4544-0_174-1}

% type= article
\bibitem[{L. {Ducci} {et~al.}(2022){Ducci}, {Mereghetti}, {Santangelo}, {Ji},
  {Carpano}, {Covino}, {Doroshenko}, {Haberl}, {Maitra}, {Kreykenbohm}, \&
  et~al.}]{2022A&A...661A..22D}
{Ducci}, L., {Mereghetti}, S., {Santangelo}, A., {et~al.} 2022,
  \bibinfo{title}{{eROSITA detection of flares from the Be/X-ray binary
  A0538-66},} \aap, 661, A22, \dodoi{10.1051/0004-6361/202140867}

% type= article
\bibitem[{D. {Emmanoulopoulos} {et~al.}(2013){Emmanoulopoulos}, {McHardy}, \&
  {Papadakis}}]{2013MNRAS.433..907E}
{Emmanoulopoulos}, D., {McHardy}, I.~M., \& {Papadakis}, I.~E. 2013,
  \bibinfo{title}{{Generating artificial light curves: revisited and updated},}
  \mnras, 433, 907, \dodoi{10.1093/mnras/stt764}

% type= article
\bibitem[{S.~A. {Farrell} {et~al.}(2005){Farrell}, {O'Neill}, \&
  {Sood}}]{2005PASA...22..267F}
{Farrell}, S.~A., {O'Neill}, P.~M., \& {Sood}, R.~K. 2005,
  \bibinfo{title}{{Recurrent \raisebox{-0.5ex}\textasciitilde24h Periods in
  RXTE ASM Data},} \pasa, 22, 267, \dodoi{10.1071/AS04081}

% type= article
\bibitem[{D. {Foreman-Mackey}(2016){Foreman-Mackey}}]{2016JOSS....1...24F}
{Foreman-Mackey}, D. 2016, \bibinfo{title}{{corner.py: Scatterplot matrices in
  Python},} The Journal of Open Source Software, 1, 24,
  \dodoi{10.21105/joss.00024}

% type= article
\bibitem[{D. {Foreman-Mackey} {et~al.}(2013){Foreman-Mackey}, {Hogg}, {Lang},
  \& {Goodman}}]{2013PASP..125..306F}
{Foreman-Mackey}, D., {Hogg}, D.~W., {Lang}, D., \& {Goodman}, J. 2013,
  \bibinfo{title}{{emcee: The MCMC Hammer},} \pasp, 125, 306,
  \dodoi{10.1086/670067}

% type= article
\bibitem[{A. {Ghosh} {et~al.}(2023){Ghosh}, {Gallo}, \&
  {Gonzalez}}]{2023MNRAS.524.1478G}
{Ghosh}, A., {Gallo}, L.~C., \& {Gonzalez}, A.~G. 2023,
  \bibinfo{title}{{Applying wavelet analysis to the X-ray light curves of
  active galactic nuclei and quasi-periodic eruptions},} \mnras, 524, 1478,
  \dodoi{10.1093/mnras/stad1955}

% type= article
\bibitem[{R. {Giacconi} {et~al.}(1972){Giacconi}, {Murray}, {Gursky},
  {Kellogg}, {Schreier}, \& {Tananbaum}}]{1972ApJ...178..281G}
{Giacconi}, R., {Murray}, S., {Gursky}, H., {et~al.} 1972, \bibinfo{title}{{The
  Uhuru catalog of X-ray sources.},} \apj, 178, 281, \dodoi{10.1086/151790}

% type= article
\bibitem[{M. {Hanke} {et~al.}(2010){Hanke}, {Wilms}, {Nowak}, {Barrag{\'a}n},
  \& {Schulz}}]{2010A&A...509L...8H}
{Hanke}, M., {Wilms}, J., {Nowak}, M.~A., {Barrag{\'a}n}, L., \& {Schulz},
  N.~S. 2010, \bibinfo{title}{{The column density towards LMC X-1},} \aap, 509,
  L8, \dodoi{10.1051/0004-6361/200913583}

% type= article
\bibitem[{C.~R. {Harris} {et~al.}(2020){Harris}, {Millman}, {van der Walt},
  {Gommers}, {Virtanen}, {Cournapeau}, {Wieser}, {Taylor}, {Berg}, {Smith},
  {Kern}, {Picus}, {Hoyer}, {van Kerkwijk}, {Brett}, {Haldane}, {del R{\'\i}o},
  {Wiebe}, {Peterson}, {G{\'e}rard-Marchant}, {Sheppard}, {Reddy}, {Weckesser},
  {Abbasi}, {Gohlke}, \& {Oliphant}}]{2020Natur.585..357H}
{Harris}, C.~R., {Millman}, K.~J., {van der Walt}, S.~J., {et~al.} 2020,
  \bibinfo{title}{{Array programming with NumPy},} \nat, 585, 357,
  \dodoi{10.1038/s41586-020-2649-2}

% type= article
\bibitem[{R.~C. {Hickox} {et~al.}(2004){Hickox}, {Narayan}, \&
  {Kallman}}]{2004ApJ...614..881H}
{Hickox}, R.~C., {Narayan}, R., \& {Kallman}, T.~R. 2004,
  \bibinfo{title}{{Origin of the Soft Excess in X-Ray Pulsars},} \apj, 614,
  881, \dodoi{10.1086/423928}

% type= article
\bibitem[{L.-W. {Hung} {et~al.}(2010){Hung}, {Hickox}, {Boroson}, \&
  {Vrtilek}}]{2010ApJ...720.1202H}
{Hung}, L.-W., {Hickox}, R.~C., {Boroson}, B.~S., \& {Vrtilek}, S.~D. 2010,
  \bibinfo{title}{{Suzaku X-ray Spectra and Pulse Profile Variations During the
  Superorbital Cycle of LMC X-4},} \apj, 720, 1202,
  \dodoi{10.1088/0004-637X/720/2/1202}

% type= article
\bibitem[{J.~D. {Hunter}(2007){Hunter}}]{2007CSE.....9...90H}
{Hunter}, J.~D. 2007, \bibinfo{title}{{Matplotlib: A 2D Graphics Environment},}
  Computing in Science and Engineering, 9, 90, \dodoi{10.1109/MCSE.2007.55}

% type= article
\bibitem[{C. {Jain} {et~al.}(2024){Jain}, {Sharma}, \&
  {Paul}}]{2024MNRAS.529.4056J}
{Jain}, C., {Sharma}, R., \& {Paul}, B. 2024, \bibinfo{title}{{A comprehensive
  study of orbital evolution of LMC X-4: existence of a second derivative of
  the orbital period},} \mnras, 529, 4056, \dodoi{10.1093/mnras/stae784}

% type= article
\bibitem[{D. {Kaltenbrunner} {et~al.}(2026){Kaltenbrunner}, {Maitra}, {Haberl},
  {Bodensteiner}, {Bogensberger}, {Buckley}, {Cioni}, {Greiner}, {Monageng},
  {Udalski}, \& et~al.}]{2026A&A...707A.225K}
{Kaltenbrunner}, D., {Maitra}, C., {Haberl}, F., {et~al.} 2026,
  \bibinfo{title}{{A comprehensive catalogue of high-mass X-ray binaries in the
  Large Magellanic Cloud detected during the first eROSITA all-sky survey},}
  \aap, 707, A225, \dodoi{10.1051/0004-6361/202555693}

% type= article
\bibitem[{R.~L. {Kelley} {et~al.}(1983){Kelley}, {Jernigan}, {Levine}, {Petro},
  \& {Rappaport}}]{1983ApJ...264..568K}
{Kelley}, R.~L., {Jernigan}, J.~G., {Levine}, A., {Petro}, L.~D., \&
  {Rappaport}, S. 1983, \bibinfo{title}{{Discovery of 13.5 S X-ray pulsations
  from LMC X-4 and an orbital determination.},} \apj, 264, 568,
  \dodoi{10.1086/160626}

% type= incollection
\bibitem[{T. {Kluyver} {et~al.}(2016){Kluyver}, {Ragan-Kelley}, {P{\'e}rez},
  {Granger}, {Bussonnier}, {Frederic}, {Kelley}, {Hamrick}, {Grout}, {Corlay},
  {Ivanov}, {Avila}, {Abdalla}, {Willing}, \& {Jupyter Development
  Team}}]{2016ppap.book...87K}
{Kluyver}, T., {Ragan-Kelley}, B., {P{\'e}rez}, F., {et~al.} 2016,
  \bibinfo{title}{{Jupyter Notebooks{\textemdash}a publishing format for
  reproducible computational workflows},} in IOS Press, 87--90,
  \dodoi{10.3233/978-1-61499-649-1-87}

% type= article
\bibitem[{C.~S. {Kochanek} {et~al.}(2017){Kochanek}, {Shappee}, {Stanek},
  {Holoien}, {Thompson}, {Prieto}, {Dong}, {Shields}, {Will}, {Britt},
  {Perzanowski}, \& {Pojma{\'n}ski}}]{2017PASP..129j4502K}
{Kochanek}, C.~S., {Shappee}, B.~J., {Stanek}, K.~Z., {et~al.} 2017,
  \bibinfo{title}{{The All-Sky Automated Survey for Supernovae (ASAS-SN) Light
  Curve Server v1.0},} \pasp, 129, 104502, \dodoi{10.1088/1538-3873/aa80d9}

% type= article
\bibitem[{M.~M. {Kotze} \& P.~A. {Charles}(2012){Kotze} \&
  {Charles}}]{2012MNRAS.420.1575K}
{Kotze}, M.~M., \& {Charles}, P.~A. 2012, \bibinfo{title}{{Characterizing X-ray
  binary long-term variability},} \mnras, 420, 1575,
  \dodoi{10.1111/j.1365-2966.2011.20146.x}

% type= article
\bibitem[{H.~A. {Krimm} {et~al.}(2013){Krimm}, {Holland}, {Corbet}, {Pearlman},
  {Romano}, {Kennea}, {Bloom}, {Barthelmy}, {Baumgartner}, {Cummings},
  {Gehrels}, {Lien}, {Markwardt}, {Palmer}, {Sakamoto}, {Stamatikos}, \&
  {Ukwatta}}]{2013ApJS..209...14K}
{Krimm}, H.~A., {Holland}, S.~T., {Corbet}, R.~H.~D., {et~al.} 2013,
  \bibinfo{title}{{The Swift/BAT Hard X-Ray Transient Monitor},} \apjs, 209,
  14, \dodoi{10.1088/0067-0049/209/1/14}

% type= article
\bibitem[{H.~R. K{\"u}nsch(1989)K{\"u}nsch}]{Kunsch1989}
K{\"u}nsch, H.~R. 1989, \bibinfo{title}{The Jackknife and the Bootstrap for
  General Stationary Observations,} The Annals of Statistics, 17, 1217,
  \dodoi{10.1214/aos/1176347265}

% type= article
\bibitem[{F.~L. {Lang} {et~al.}(1981){Lang}, {Levine}, {Bautz}, {Hauskins},
  {Howe}, {Primini}, {Lewin}, {Baity}, {Knight}, {Rotschild}, \&
  {Petterson}}]{1981ApJ...246L..21L}
{Lang}, F.~L., {Levine}, A.~M., {Bautz}, M., {et~al.} 1981,
  \bibinfo{title}{{Discovery of a 30.5 day periodicity in LMC X-4.},} \apjl,
  246, L21, \dodoi{10.1086/183545}

% type= article
\bibitem[{C. {Leong} {et~al.}(1971){Leong}, {Kellogg}, {Gursky}, {Tananbaum},
  \& {Giacconi}}]{1971ApJ...170L..67L}
{Leong}, C., {Kellogg}, E., {Gursky}, H., {Tananbaum}, H., \& {Giacconi}, R.
  1971, \bibinfo{title}{{X-Ray Emission from the Magellanic Clouds Observed by
  UHURU},} \apjl, 170, L67, \dodoi{10.1086/180842}

% type= article
\bibitem[{A.~M. {Levine} {et~al.}(1996){Levine}, {Bradt}, {Cui}, {Jernigan},
  {Morgan}, {Remillard}, {Shirey}, \& {Smith}}]{1996ApJ...469L..33L}
{Levine}, A.~M., {Bradt}, H., {Cui}, W., {et~al.} 1996, \bibinfo{title}{{First
  Results from the All-Sky Monitor on the Rossi X-Ray Timing Explorer},} \apjl,
  469, L33, \dodoi{10.1086/310260}

% type= article
\bibitem[{Z.~X. {Ling} {et~al.}(2023){Ling}, {Sun}, {Zhang}, {Sun}, {Jin},
  {Zhang}, {Zhang}, {Chang}, {Chen}, {Chen}, {Cheng}, {Fu}, {Han}, {Li}, {Li},
  {Li}, {Li}, {Liu}, {Lv}, {Ma}, {Tang}, {Wang}, {Xie}, {Xue}, {Yan}, {Zhang},
  {Bao}, {Cai}, {Cheng}, {Cui}, {Dai}, {Fan}, {Hu}, {Hu}, {Huang}, {Jia},
  {Jin}, {Li}, {Li}, {Liu}, {Liu}, {Liu}, {Pan}, {Qiu}, {Sugizaki}, {Sun},
  {Wang}, {Wang}, {Wu}, {Xu}, {Xu}, {Yang}, {Yang}, {Zhang}, {Zhang}, {Zhang},
  {Zhang}, {Zhao}, {Cong}, {Jiang}, {Li}, {Qiu}, {Sun}, {Su}, {Wang}, {Wu},
  {Xu}, {Yang}, {Zhang}, {Zhang}, {Zhang}, {Zhu}, {Ban}, {Bi}, {Cai}, {Chen},
  {Chen}, {Chen}, {Cui}, {Duan}, {Feng}, {Gao}, {He}, {He}, {Huang}, {Li},
  {Li}, {Li}, {Li}, {Liu}, {Liu}, {Liu}, {Liu}, {Meng}, {Shi}, {Sun}, {Wang},
  {Wang}, {Wu}, {Xu}, {Yang}, {Yang}, {Yu}, {Zhang}, {Zhang}, {Zhang}, {Zhang},
  {Zhou}, {Zhu}, {Cheng}, {Qin}, {Wang}, {Wang}, {Bai}, {Gao}, {Ji}, {Liu},
  {Ma}, {Shi}, {Su}, {Tan}, {Tong}, {Xu}, {Xue}, {Xue}, \& {Yuan}}]{LingLEIA}
{Ling}, Z.~X., {Sun}, X.~J., {Zhang}, C., {et~al.} 2023, \bibinfo{title}{{The
  Lobster Eye Imager for Astronomy Onboard the SATech-01 Satellite},} Research
  in Astronomy and Astrophysics, 23, 095007, \dodoi{10.1088/1674-4527/acd593}

% type= article
\bibitem[{N.~R. {Lomb}(1976){Lomb}}]{1976Ap&SS..39..447L}
{Lomb}, N.~R. 1976, \bibinfo{title}{{Least-Squares Frequency Analysis of
  Unequally Spaced Data},} \apss, 39, 447, \dodoi{10.1007/BF00648343}

% type= article
\bibitem[{C. {Maitra} {et~al.}(2024){Maitra}, {Haberl}, {Vasilopoulos}, {Rau},
  {Schwope}, {Friedrich}, {Buckley}, {Valdes}, {Lang}, \&
  {Macfarlane}}]{2024A&A...683A..21M}
{Maitra}, C., {Haberl}, F., {Vasilopoulos}, G., {et~al.} 2024,
  \bibinfo{title}{{eRASSU J060839.5-704014: A double degenerate ultra-compact
  binary in the direction of the LMC},} \aap, 683, A21,
  \dodoi{10.1051/0004-6361/202347811}

% type= article
\bibitem[{M. {Matsuoka} {et~al.}(2009){Matsuoka}, {Kawasaki}, {Ueno}, {Tomida},
  {Kohama}, {Suzuki}, {Adachi}, {Ishikawa}, {Mihara}, {Sugizaki}, {Isobe},
  {Nakagawa}, {Tsunemi}, {Miyata}, {Kawai}, {Kataoka}, {Morii}, {Yoshida},
  {Negoro}, {Nakajima}, {Ueda}, {Chujo}, {Yamaoka}, {Yamazaki}, {Nakahira},
  {You}, {Ishiwata}, {Miyoshi}, {Eguchi}, {Hiroi}, {Katayama}, \&
  {Ebisawa}}]{2009PASJ...61..999M}
{Matsuoka}, M., {Kawasaki}, K., {Ueno}, S., {et~al.} 2009, \bibinfo{title}{{The
  MAXI Mission on the ISS: Science and Instruments for Monitoring All-Sky X-Ray
  Images},} \pasj, 61, 999, \dodoi{10.1093/pasj/61.5.999}

% type= inproceedings
\bibitem[{W. {McKinney}(2010){McKinney}}]{2010scpy.soft.....M}
{McKinney}, W. 2010, \bibinfo{title}{Data Structures for Statistical Computing
  in Python,} in Proceedings of the 9th Python in Science Conference, ed.
  S.~{van der Walt} \& J.~{Millman}, 56--61,
  \dodoi{10.25080/Majora-92bf1922-00a}

% type= article
\bibitem[{T. {Mihara} {et~al.}(2011){Mihara}, {Nakajima}, {Sugizaki}, {Serino},
  {Matsuoka}, {Kohama}, {Kawasaki}, {Tomida}, {Ueno}, {Kawai}, {Kataoka},
  {Morii}, {Yoshida}, {Yamaoka}, {Nakahira}, {Negoro}, {Isobe}, {Yamauchi}, \&
  {Sakurai}}]{2011PASJ...63S.623M}
{Mihara}, T., {Nakajima}, M., {Sugizaki}, M., {et~al.} 2011,
  \bibinfo{title}{{Gas Slit Camera (GSC) onboard MAXI on ISS},} \pasj, 63,
  S623, \dodoi{10.1093/pasj/63.sp3.S623}

% type= article
\bibitem[{D.-S. {Moon} {et~al.}(2003){Moon}, {Eikenberry}, \&
  {Wasserman}}]{2003ApJ...586.1280M}
{Moon}, D.-S., {Eikenberry}, S.~S., \& {Wasserman}, I.~M. 2003,
  \bibinfo{title}{{The Evolution of LMC X-4 Flares: Evidence for
  Super-Eddington Radiation Oozing through Inhomogeneous Polar Cap Accretion
  Flows?},} \apj, 586, 1280, \dodoi{10.1086/367826}

% type= article
\bibitem[{M.~A. {Nowak} {et~al.}(2001){Nowak}, {Wilms}, {Heindl},
  {Pottschmidt}, {Dove}, \& {Begelman}}]{2001MNRAS.320..316N}
{Nowak}, M.~A., {Wilms}, J., {Heindl}, W.~A., {et~al.} 2001, \bibinfo{title}{{A
  good long look at the black hole candidates LMC X-1 and LMC X-3},} \mnras,
  320, 316, \dodoi{10.1046/j.1365-8711.2001.03984.x}

% type= article
\bibitem[{G.~I. {Ogilvie} \& G. {Dubus}(2001){Ogilvie} \&
  {Dubus}}]{2001MNRAS.320..485O}
{Ogilvie}, G.~I., \& {Dubus}, G. 2001, \bibinfo{title}{{Precessing warped
  accretion discs in X-ray binaries},} \mnras, 320, 485,
  \dodoi{10.1046/j.1365-8711.2001.04011.x}

% type= article
\bibitem[{J.~A. {Orosz} {et~al.}(2009){Orosz}, {Steeghs}, {McClintock},
  {Torres}, {Bochkov}, {Gou}, {Narayan}, {Blaschak}, {Levine}, {Remillard},
  {Bailyn}, {Dwyer}, \& {Buxton}}]{2009ApJ...697..573O}
{Orosz}, J.~A., {Steeghs}, D., {McClintock}, J.~E., {et~al.} 2009,
  \bibinfo{title}{{A New Dynamical Model for the Black Hole Binary LMC X-1},}
  \apj, 697, 573, \dodoi{10.1088/0004-637X/697/1/573}

% type= article
\bibitem[{M.~J. {Page} {et~al.}(2003){Page}, {Soria}, {Wu}, {Mason}, {Cordova},
  \& {Priedhorsky}}]{2003MNRAS.345..639P}
{Page}, M.~J., {Soria}, R., {Wu}, K., {et~al.} 2003,
  \bibinfo{title}{{XMM-Newton RGS spectroscopy of LMC X-3},} \mnras, 345, 639,
  \dodoi{10.1046/j.1365-8711.2003.06967.x}

% type= article
\bibitem[{B. {Paul} {et~al.}(2000){Paul}, {Kitamoto}, \&
  {Makino}}]{2000ApJ...528..410P}
{Paul}, B., {Kitamoto}, S., \& {Makino}, F. 2000, \bibinfo{title}{{Changes in
  the Long-Term Intensity Variations in Cygnus X-2 and LMC X-3},} \apj, 528,
  410, \dodoi{10.1086/308149}

% type= article
\bibitem[{G. {Pietrzy{\'n}ski} {et~al.}(2019){Pietrzy{\'n}ski}, {Graczyk},
  {Gallenne}, {Gieren}, {Thompson}, {Pilecki}, {Karczmarek}, {G{\'o}rski},
  {Suchomska}, {Taormina}, {Zgirski}, {Wielg{\'o}rski}, {Ko{\l}aczkowski},
  {Konorski}, {Villanova}, {Nardetto}, {Kervella}, {Bresolin}, {Kudritzki},
  {Storm}, {Smolec}, \& {Narloch}}]{2019Natur.567..200P}
{Pietrzy{\'n}ski}, G., {Graczyk}, D., {Gallenne}, A., {et~al.} 2019,
  \bibinfo{title}{{A distance to the Large Magellanic Cloud that is precise to
  one per cent},} \nat, 567, 200, \dodoi{10.1038/s41586-019-0999-4}

% type= article
\bibitem[{P. {Predehl} {et~al.}(2021){Predehl}, {Andritschke}, {Arefiev},
  {Babyshkin}, {Batanov}, {Becker}, {B{\"o}hringer}, {Bogomolov}, {Boller},
  {Borm}, {Bornemann}, {Br{\"a}uninger}, {Br{\"u}ggen}, {Brunner}, {Brusa},
  {Bulbul}, {Buntov}, {Burwitz}, {Burkert}, {Clerc}, {Churazov}, {Coutinho},
  {Dauser}, {Dennerl}, {Doroshenko}, {Eder}, {Emberger}, {Eraerds},
  {Finoguenov}, {Freyberg}, {Friedrich}, {Friedrich}, {F{\"u}rmetz},
  {Georgakakis}, {Gilfanov}, {Granato}, {Grossberger}, {Gueguen}, {Gureev},
  {Haberl}, {H{\"a}lker}, {Hartner}, {Hasinger}, {Huber}, {Ji}, {Kienlin},
  {Kink}, {Korotkov}, {Kreykenbohm}, {Lamer}, {Lomakin}, {Lapshov}, {Liu},
  {Maitra}, {Meidinger}, {Menz}, {Merloni}, {Mernik}, {Mican}, {Mohr},
  {M{\"u}ller}, {Nandra}, {Nazarov}, {Pacaud}, {Pavlinsky}, {Perinati},
  {Pfeffermann}, {Pietschner}, {Ramos-Ceja}, {Rau}, {Reiffers}, {Reiprich},
  {Robrade}, {Salvato}, {Sanders}, {Santangelo}, {Sasaki}, {Scheuerle},
  {Schmid}, {Schmitt}, {Schwope}, {Shirshakov}, {Steinmetz}, {Stewart},
  {Str{\"u}der}, {Sunyaev}, {Tenzer}, {Tiedemann}, {Tr{\"u}mper}, {Voron},
  {Weber}, {Wilms}, \& {Yaroshenko}}]{2021A&A...647A...1P}
{Predehl}, P., {Andritschke}, R., {Arefiev}, V., {et~al.} 2021,
  \bibinfo{title}{{The eROSITA X-ray telescope on SRG},} \aap, 647, A1,
  \dodoi{10.1051/0004-6361/202039313}

% type= article
\bibitem[{L. {Ruhlen} {et~al.}(2011){Ruhlen}, {Smith}, \&
  {Swank}}]{2011ApJ...742...75R}
{Ruhlen}, L., {Smith}, D.~M., \& {Swank}, J.~H. 2011, \bibinfo{title}{{The
  Nature and Cause of Spectral Variability in LMC X-1},} \apj, 742, 75,
  \dodoi{10.1088/0004-637X/742/2/75}

% type= article
\bibitem[{J.~D. {Scargle}(1982){Scargle}}]{1982ApJ...263..835S}
{Scargle}, J.~D. 1982, \bibinfo{title}{{Studies in astronomical time series
  analysis. II. Statistical aspects of spectral analysis of unevenly spaced
  data.},} \apj, 263, 835, \dodoi{10.1086/160554}

% type= article
\bibitem[{G.~A. {Shields} {et~al.}(1986){Shields}, {McKee}, {Lin}, \&
  {Begelman}}]{1986ApJ...306...90S}
{Shields}, G.~A., {McKee}, C.~F., {Lin}, D.~N.~C., \& {Begelman}, M.~C. 1986,
  \bibinfo{title}{{Compton-heated Winds and Coronae above Accretion Disks. III.
  Instability and Oscillations},} \apj, 306, 90, \dodoi{10.1086/164322}

% type= article
\bibitem[{A.~P. {Smale} \& P.~T. {Boyd}(2012){Smale} \&
  {Boyd}}]{2012ApJ...756..146S}
{Smale}, A.~P., \& {Boyd}, P.~T. 2012, \bibinfo{title}{{Anomalous Low States
  and Long-term Variability in the Black Hole Binary LMC X-3},} \apj, 756, 146,
  \dodoi{10.1088/0004-637X/756/2/146}

% type= article
\bibitem[{A.~P. {Smale} \& E. {Kuulkers}(2000){Smale} \&
  {Kuulkers}}]{2000ApJ...528..702S}
{Smale}, A.~P., \& {Kuulkers}, E. 2000, \bibinfo{title}{{LMC X-2: The First
  Extragalactic Z Source?},} \apj, 528, 702, \dodoi{10.1086/308193}

% type= article
\bibitem[{A.~P. {Smale} {et~al.}(1992){Smale}, {Mukai}, {Williams}, {Jones}, \&
  {Corbet}}]{1992ApJ...400..330S}
{Smale}, A.~P., {Mukai}, K., {Williams}, O.~R., {Jones}, M.~H., \& {Corbet}, R.
  H.~D. 1992, \bibinfo{title}{{GINGA Observations of the Dipping Low-Mass X-Ray
  Binaries XB 1916-053 and EXO 0748-676},} \apj, 400, 330,
  \dodoi{10.1086/171999}

% type= article
\bibitem[{K.~W. {Smith} {et~al.}(2020){Smith}, {Smartt}, {Young}, {Tonry},
  {Denneau}, {Flewelling}, {Heinze}, {Weiland}, {Stalder}, {Rest}, {Stubbs},
  {Anderson}, {Chen}, {Clark}, {Do}, {F{\"o}rster}, {Fulton}, {Gillanders},
  {McBrien}, {O'Neill}, {Srivastav}, \& {Wright}}]{2020PASP..132h5002S}
{Smith}, K.~W., {Smartt}, S.~J., {Young}, D.~R., {et~al.} 2020,
  \bibinfo{title}{{Design and Operation of the ATLAS Transient Science
  Server},} \pasp, 132, 085002, \dodoi{10.1088/1538-3873/ab936e}

% type= article
\bibitem[{J.~F. {Steiner} {et~al.}(2014){Steiner}, {McClintock}, {Orosz},
  {Buxton}, {Bailyn}, {Remillard}, \& {Kara}}]{2014ApJ...783..101S}
{Steiner}, J.~F., {McClintock}, J.~E., {Orosz}, J.~A., {et~al.} 2014,
  \bibinfo{title}{{Modeling the Optical-X-Ray Accretion Lag in LMC X-3:
  Insights into Black-hole Accretion Physics},} \apj, 783, 101,
  \dodoi{10.1088/0004-637X/783/2/101}

% type= article
\bibitem[{M. {Sugizaki} {et~al.}(2011){Sugizaki}, {Mihara}, {Serino},
  {Yamamoto}, {Matsuoka}, {Kohama}, {Tomida}, {Ueno}, {Kawai}, {Morii}, \&
  et~al.}]{2011PASJ...63S.635S}
{Sugizaki}, M., {Mihara}, T., {Serino}, M., {et~al.} 2011,
  \bibinfo{title}{{In-Orbit Performance of MAXI Gas Slit Camera (GSC) on ISS},}
  \pasj, 63, S635, \dodoi{10.1093/pasj/63.sp3.S635}

% type= article
\bibitem[{P.~J. {Sutton} {et~al.}(2010){Sutton}, {Jones}, {Chatterji},
  {Kalmus}, {Leonor}, {Poprocki}, {Rollins}, {Searle}, {Stein}, {Tinto}, \&
  {Was}}]{2010NJPh...12e3034S}
{Sutton}, P.~J., {Jones}, G., {Chatterji}, S., {et~al.} 2010,
  \bibinfo{title}{{X-Pipeline: an analysis package for autonomous
  gravitational-wave burst searches},} New Journal of Physics, 12, 053034,
  \dodoi{10.1088/1367-2630/12/5/053034}

% type= article
\bibitem[{J. {Sylvestre}(2002){Sylvestre}}]{2002PhRvD..66j2004S}
{Sylvestre}, J. 2002, \bibinfo{title}{{Time-frequency detection algorithm for
  gravitational wave bursts},} \prd, 66, 102004,
  \dodoi{10.1103/PhysRevD.66.102004}

% type= article
\bibitem[{J. {Timmer} \& M. {K{\"o}nig}(1995){Timmer} \&
  {K{\"o}nig}}]{1995A&A...300..707T}
{Timmer}, J., \& {K{\"o}nig}, M. 1995, \bibinfo{title}{{On generating power law
  noise.},} \aap, 300, 707

% type= article
\bibitem[{J.~L. {Tonry} {et~al.}(2018){Tonry}, {Denneau}, {Heinze}, {Stalder},
  {Smith}, {Smartt}, {Stubbs}, {Weiland}, \& {Rest}}]{2018PASP..130f4505T}
{Tonry}, J.~L., {Denneau}, L., {Heinze}, A.~N., {et~al.} 2018,
  \bibinfo{title}{{ATLAS: A High-cadence All-sky Survey System},} \pasp, 130,
  064505, \dodoi{10.1088/1538-3873/aabadf}

% type= article
\bibitem[{T.~J. {Torpin} {et~al.}(2017){Torpin}, {Boyd}, {Smale}, \&
  {Valencic}}]{2017ApJ...849...32T}
{Torpin}, T.~J., {Boyd}, P.~T., {Smale}, A.~P., \& {Valencic}, L.~A. 2017,
  \bibinfo{title}{{Unusual Black Hole Binary LMC X-3: A Transient High-mass
  X-Ray Binary That Is Almost Always On?},} \apj, 849, 32,
  \dodoi{10.3847/1538-4357/aa8f96}

% type= article
\bibitem[{A. {Udalski} {et~al.}(2015){Udalski}, {Szyma{\'n}ski}, \&
  {Szyma{\'n}ski}}]{2015AcA....65....1U}
{Udalski}, A., {Szyma{\'n}ski}, M.~K., \& {Szyma{\'n}ski}, G. 2015,
  \bibinfo{title}{{OGLE-IV: Fourth Phase of the Optical Gravitational Lensing
  Experiment},} \actaa, 65, 1, \dodoi{10.48550/arXiv.1504.05966}

% type= article
\bibitem[{P. {Uttley} {et~al.}(2002){Uttley}, {McHardy}, \&
  {Papadakis}}]{2002MNRAS.332..231U}
{Uttley}, P., {McHardy}, I.~M., \& {Papadakis}, I.~E. 2002,
  \bibinfo{title}{{Measuring the broad-band power spectra of active galactic
  nuclei with RXTE},} \mnras, 332, 231,
  \dodoi{10.1046/j.1365-8711.2002.05298.x}

% type= article
\bibitem[{J.~T. {VanderPlas}(2018){VanderPlas}}]{2018ApJS..236...16V}
{VanderPlas}, J.~T. 2018, \bibinfo{title}{{Understanding the Lomb-Scargle
  Periodogram},} \apjs, 236, 16, \dodoi{10.3847/1538-4365/aab766}

% type= article
\bibitem[{D.~A. {Verner} {et~al.}(1996){Verner}, {Ferland}, {Korista}, \&
  {Yakovlev}}]{1996ApJ...465..487V}
{Verner}, D.~A., {Ferland}, G.~J., {Korista}, K.~T., \& {Yakovlev}, D.~G. 1996,
  \bibinfo{title}{{Atomic Data for Astrophysics. II. New Analytic Fits for
  Photoionization Cross Sections of Atoms and Ions},} \apj, 465, 487,
  \dodoi{10.1086/177435}

% type= article
\bibitem[{P. {Virtanen} {et~al.}(2020){Virtanen}, {Gommers}, {Oliphant},
  {Haberland}, {Reddy}, {Cournapeau}, {Burovski}, {Peterson}, {Weckesser},
  {Bright}, {van der Walt}, {Brett}, {Wilson}, {Millman}, {Mayorov}, {Nelson},
  {Jones}, {Kern}, {Larson}, {Carey}, {Polat}, {Feng}, {Moore}, {VanderPlas},
  {Laxalde}, {Perktold}, {Cimrman}, {Henriksen}, {Quintero}, {Harris},
  {Archibald}, {Ribeiro}, {Pedregosa}, {van Mulbregt}, \& {SciPy 1. 0
  Contributors}}]{2020NaMet..17..261V}
{Virtanen}, P., {Gommers}, R., {Oliphant}, T.~E., {et~al.} 2020,
  \bibinfo{title}{{SciPy 1.0: fundamental algorithms for scientific computing
  in Python},} Nature Methods, 17, 261, \dodoi{10.1038/s41592-019-0686-2}

% type= article
\bibitem[{W. {Voges} {et~al.}(1999){Voges}, {Aschenbach}, {Boller},
  {Br{\"a}uninger}, {Briel}, {Burkert}, {Dennerl}, {Englhauser}, {Gruber},
  {Haberl}, {Hartner}, {Hasinger}, {K{\"u}rster}, {Pfeffermann}, {Pietsch},
  {Predehl}, {Rosso}, {Schmitt}, {Tr{\"u}mper}, \&
  {Zimmermann}}]{1999A&A...349..389V}
{Voges}, W., {Aschenbach}, B., {Boller}, T., {et~al.} 1999,
  \bibinfo{title}{{The ROSAT all-sky survey bright source catalogue},} \aap,
  349, 389, \dodoi{10.48550/arXiv.astro-ph/9909315}

% type= article
\bibitem[{L. {Wen} {et~al.}(2006){Wen}, {Levine}, {Corbet}, \&
  {Bradt}}]{2006ApJS..163..372W}
{Wen}, L., {Levine}, A.~M., {Corbet}, R. H.~D., \& {Bradt}, H.~V. 2006,
  \bibinfo{title}{{A Systematic Search for Periodicities in RXTE ASM Data},}
  \apjs, 163, 372, \dodoi{10.1086/500648}

% type= article
\bibitem[{N.~E. {White}(1978){White}}]{1978Natur.271...38W}
{White}, N.~E. 1978, \bibinfo{title}{{Discovery of eclipsing nature of LMC
  X-4},} \nat, 271, 38, \dodoi{10.1038/271038a0}

% type= article
\bibitem[{R. {Wijnands} \& M. {van der Klis}(1999){Wijnands} \& {van der
  Klis}}]{1999ApJ...514..939W}
{Wijnands}, R., \& {van der Klis}, M. 1999, \bibinfo{title}{{The Broadband
  Power Spectra of X-Ray Binaries},} \apj, 514, 939, \dodoi{10.1086/306993}

% type= article
\bibitem[{R. {Willingale} {et~al.}(2013){Willingale}, {Starling}, {Beardmore},
  {Tanvir}, \& {O'Brien}}]{2013MNRAS.431..394W}
{Willingale}, R., {Starling}, R.~L.~C., {Beardmore}, A.~P., {Tanvir}, N.~R., \&
  {O'Brien}, P.~T. 2013, \bibinfo{title}{{Calibration of X-ray absorption in
  our Galaxy},} \mnras, 431, 394, \dodoi{10.1093/mnras/stt175}

% type= article
\bibitem[{J. {Wilms} {et~al.}(2000){Wilms}, {Allen}, \&
  {McCray}}]{2000ApJ...542..914W}
{Wilms}, J., {Allen}, A., \& {McCray}, R. 2000, \bibinfo{title}{{On the
  Absorption of X-Rays in the Interstellar Medium},} \apj, 542, 914,
  \dodoi{10.1086/317016}

% type= article
\bibitem[{J. {Wilms} {et~al.}(2001){Wilms}, {Nowak}, {Pottschmidt}, {Heindl},
  {Dove}, \& {Begelman}}]{2001MNRAS.320..327W}
{Wilms}, J., {Nowak}, M.~A., {Pottschmidt}, K., {et~al.} 2001,
  \bibinfo{title}{{Discovery of recurring soft-to-hard state transitions in LMC
  X-3},} \mnras, 320, 327, \dodoi{10.1046/j.1365-8711.2001.03983.x}

% type= article
\bibitem[{H.~N. {Yang} {et~al.}(2025){Yang}, {Maitra}, {Vasilopoulos},
  {Haberl}, {Jenke}, {Karaferias}, {Sharma}, {Beri}, {Ji}, {Jin}, \&
  et~al.}]{2025MNRAS.536.1357Y}
{Yang}, H.~N., {Maitra}, C., {Vasilopoulos}, G., {et~al.} 2025,
  \bibinfo{title}{{Broad-band study of the Be X-ray binary RX J0520.5-6932
  during its outburst in 2024},} \mnras, 536, 1357,
  \dodoi{10.1093/mnras/stae2676}

% type= article
\bibitem[{Y. {Yao} {et~al.}(2021){Yao}, {Kulkarni}, {Gendreau}, {Jaisawal},
  {Enoto}, {Grefenstette}, {Marshall}, {Garc{\'\i}a}, {Ludlam}, {Pike}, {Ng},
  {Zhang}, {Altamirano}, {Jaodand}, {Cenko}, {Remillard}, {Steiner}, {Negoro},
  {Brightman}, {Lien}, {Wolff}, {Ray}, {Mukai}, {Wadiasingh}, {Arzoumanian},
  {Kawai}, {Mihara}, \& {Strohmayer}}]{2021ApJ...920..121Y}
{Yao}, Y., {Kulkarni}, S.~R., {Gendreau}, K.~C., {et~al.} 2021,
  \bibinfo{title}{{A Comprehensive X-Ray Report on AT2019wey},} \apj, 920, 121,
  \dodoi{10.3847/1538-4357/ac15f8}

% type= incollection
\bibitem[{W. {Yuan} {et~al.}(2022){Yuan}, {Zhang}, {Chen}, \&
  {Ling}}]{2022hxga.book...86Y}
{Yuan}, W., {Zhang}, C., {Chen}, Y., \& {Ling}, Z. 2022, \bibinfo{title}{{The
  Einstein Probe Mission},} in Handbook of X-ray and Gamma-ray Astrophysics,
  ed. C.~{Bambi} \& A.~{Santangelo}, 86,
  \dodoi{10.1007/978-981-16-4544-0_151-1}

% type= article
\bibitem[{W. {Yuan} {et~al.}(2025){Yuan}, {Dai}, {Feng}, {Jin}, {Jonker},
  {Kuulkers}, {Liu}, {Nandra}, {O'Brien}, {Piro}, {Rau}, {Rea}, {Sanders},
  {Tao}, {Wang}, {Wu}, {Zhang}, {Zhang}, {Ai}, {Buchner}, {Bulbul}, {Chen},
  {Chen}, {Chen}, {Chen}, {Coleiro}, {Coti Zelati}, {Dai}, {Fan}, {Fan},
  {Friedrich}, {Gao}, {Ge}, {Ge}, {Geng}, {Ghirlanda}, {Gianfagna}, {Gou},
  {Guillot}, {Hou}, {Hu}, {Huang}, {Ji}, {Jia}, {Komossa}, {Kong}, {Lan}, {Li},
  {Li}, {Li}, {Li}, {Li}, {Li}, {Ling}, {Liu}, {Liu}, {Liu}, {Liu}, {Luo},
  {Ma}, {Maggi}, {Maitra}, {Marino}, {Ng}, {Pan}, {Rukdee}, {Soria}, {Sun},
  {Tam}, {Thakur}, {Tian}, {Troja}, {Wang}, {Wang}, {Wang}, {Wei}, {Wen}, {Wu},
  {Wu}, {Xiao}, {Xu}, {Xu}, {Xu}, {Xu}, {Yang}, {You}, {Yu}, {Yu}, {Zhang},
  {Zhang}, {Zhang}, {Zhang}, {Zhang}, {Zhang}, {Zhou}, \&
  {Zou}}]{2025SCPMA..6839501Y}
{Yuan}, W., {Dai}, L., {Feng}, H., {et~al.} 2025, \bibinfo{title}{{Science
  objectives of the Einstein Probe mission},} Science China Physics, Mechanics,
  and Astronomy, 68, 239501, \dodoi{10.1007/s11433-024-2600-3}

% type= article
\bibitem[{C. {Zhang} {et~al.}(2022){Zhang}, {Ling}, {Sun}, {Sun}, {Liu}, {Li},
  {Xue}, {Chen}, {Dai}, {Jia}, {Liu}, {Zhang}, {Zhang}, {Zhang}, {Chen},
  {Cheng}, {Fu}, {Han}, {Li}, {Li}, {Li}, {Liu}, {Ma}, {Tang}, {Wang}, {Xie},
  {Yan}, {Zhang}, {Jiang}, {Jin}, {Li}, {Qiu}, {Su}, {Sun}, {Xu}, {Zhang},
  {Zhang}, {Zhang}, {Bi}, {Cai}, {He}, {Liu}, {Zhu}, {Cheng}, {Cui}, {Fan},
  {Hu}, {Huang}, {Jin}, {Li}, {Pan}, {Wang}, {Xu}, {Yang}, {Zhang}, {Zhang},
  {Zhang}, {Zhao}, {Bai}, {Ji}, {Liu}, {Ma}, {Su}, {Tong}, {Wang}, {Zhao},
  {Feldman}, {O'Brien}, {Osborne}, {Willingale}, {Burwitz}, {Hartner},
  {Langmeier}, {M{\"u}ller}, {Rukdee}, {Schmidt}, {Kuulkers}, \&
  {Yuan}}]{2022ApJ...941L...2Z}
{Zhang}, C., {Ling}, Z.~X., {Sun}, X.~J., {et~al.} 2022, \bibinfo{title}{{First
  Wide Field-of-view X-Ray Observations by a Lobster-eye Focusing Telescope in
  Orbit},} \apjl, 941, L2, \dodoi{10.3847/2041-8213/aca32f}

% type= article
\bibitem[{Y. {Zu} {et~al.}(2013){Zu}, {Kochanek}, {Koz{\l}owski}, \&
  {Udalski}}]{2013ApJ...765..106Z}
{Zu}, Y., {Kochanek}, C.~S., {Koz{\l}owski}, S., \& {Udalski}, A. 2013,
  \bibinfo{title}{{Is Quasar Optical Variability a Damped Random Walk?},} \apj,
  765, 106, \dodoi{10.1088/0004-637X/765/2/106}

% type= article
\bibitem[{Y. {Zu} {et~al.}(2011){Zu}, {Kochanek}, \&
  {Peterson}}]{2011ApJ...735...80Z}
{Zu}, Y., {Kochanek}, C.~S., \& {Peterson}, B.~M. 2011, \bibinfo{title}{{An
  Alternative Approach to Measuring Reverberation Lags in Active Galactic
  Nuclei},} \apj, 735, 80, \dodoi{10.1088/0004-637X/735/2/80}

\end{thebibliography}
\end{document}